\documentclass[longauth]{aa} 

\usepackage{graphicx}
\usepackage{txfonts}
\usepackage{amsmath,bm}
\usepackage{graphicx}
\usepackage{float}
\usepackage[caption = false]{subfig}
\usepackage{lscape}
\usepackage{hyperref}
\usepackage{pdflscape}
\usepackage{subcaption}
\usepackage{footnote}
\usepackage{lscape}
\usepackage{xcolor}

\makeatletter
\renewcommand*\andlastname{, }

\renewcommand*\aa@longauthname{Full author list and affiliations can be found after the references}
\makeatother

\newcommand{\orcit}[1]{%
  \href{https://orcid.org/#1}{%
    \includegraphics[width=8pt]{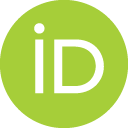}%
  }%
}
\newcommand{\teff}{\ifmmode T_{\rm eff} \else $T_{\mathrm{eff}}$\fi}
\newcommand{\logg}{\ifmmode \log g \else $\log g$\fi}
\newcommand{\lL}{\ifmmode \log \frac{L}{L_{\odot}} \else $\log \frac{L}{L_{\odot}}$\fi}

\newcommand{\vsini}{\ifmmode v \sin\,i \else $v \sin\,i$\fi}
\newcommand{\vinf}{\ifmmode v_{\infty} \else $v_{\infty}$\fi}

\newcommand{\vmac}{\ifmmode v_{\rm mac} \else $v_{\rm mac}$\fi}
\newcommand{\vesc}{\ifmmode  v_{\rm esc} \else $v_{\rm esc}$ \fi}

\newcommand{\msun}{\ifmmode M_{\odot} \else $M_{\odot}$\fi}
\newcommand{\zsun}{\ifmmode Z_{\odot} \else $Z_{\odot}$\fi}
\newcommand{\lsun}{\ifmmode L_{\odot} \else $L_{\odot}$\fi}
\newcommand{\rsun}{\ifmmode R_{\odot} \else $R_{\odot}$\fi}
\newcommand{\qh}{\ifmmode Q_{\rm H} \else $Q_{\rm H}$\fi}
\newcommand{\qhei}{\ifmmode Q_{\ion{He}{i}} \else $Q_{\ion{He}{i}}$\fi}

\begin{document}

   \title{\textsl{Gaia} Data Release 4: The multiplicity of massive and intermediate-mass stars}

\author{
{\it Gaia} Collaboration
\and L.~Mahy\orcit{0000-0003-0688-7987}\inst{\ref{inst:0001}}
\and E.~Gosset\inst{\ref{inst:0002}}
\and A.~Lobel\orcit{0000-0001-5030-019X}\inst{\ref{inst:0001}}
\and K.~Dsilva\orcit{0000-0002-1476-9772}\inst{\ref{inst:0004},\ref{inst:0005}}
\and Y.~Damerdji\orcit{0000-0002-3107-4024}\inst{\ref{inst:0006},\ref{inst:0002},\ref{inst:0008}}
\and Y.~Fr\'{e}mat\orcit{0000-0002-4645-6017}\inst{\ref{inst:0001}}
\and L.~Delchambre\orcit{0000-0003-2559-408X}\inst{\ref{inst:0002}}
\and \etalname
}

   \date{Received [date to be confirmed]; accepted [date to be confirmed]}

 
  \abstract
  {Massive and intermediate-mass stars predominantly form and evolve in binary or higher-order multiple systems. Their orbital-parameter distributions have historically relied on small, technique-biased samples. \textsl{Gaia}~DR4, with its 66-month baseline and homogeneous multi-epoch astrometry, photometry, and spectroscopy, offers an unprecedented opportunity to revisit multiplicity across the upper Hertzsprung–Russell diagram.}
   {We investigate multiplicity, and orbital parameter distributions across spectral types and evolutionary stages using a Galactic sample of O-, B-, and A-type stars, Be stars, WR stars, LBV, and RSG candidates, cross-matched with the \textsl{Gaia}~DR4 Non-Single-Star (NSS) tables.}
   {The sample combines literature compilations with \textsl{Gaia}~DR4 astrophysical parameters, complemented by additional candidate identification and selection criteria to minimise contamination from unreliable classifications. We analyse radial-velocity time-series statistics and NSS orbital solutions to assess multiplicity and orbital properties.}
   {The cleaned catalogue contains 7.27 million sources, including 1.63 million OBA stars with a measured robust RV amplitude, making it one of the largest homogeneous samples of dynamically characterised OBA stars to date. Of the 300,099 NSS orbital-solution entries retained for these stars, 72.6~\% are astrometric, 19.7~\% eclipsing, 6.5~\% spectroscopic, and 1.2~\% combined astrometric–spectroscopic solutions, probing complementary orbital-separation regimes. We identify 3,735 candidate hierarchical triple or higher-order systems satisfying a stability criterion based on their period ratios.}
   {\textsl{Gaia}~DR4 provides a statistically rich empirical benchmark for massive and intermediate-mass stellar multiplicity. However, RV reliability for astrophysically hot stars remains a concern, particularly when template parameters differ substantially from astrophysical parameters or RVS spectra contain emission and blended features.}
   {}


   \maketitle

   \titlerunning{The Gaia Mission}
   \authorrunning{Gaia Collaboration}

%

\section{Introduction}
The \textsl{Gaia} mission has fundamentally transformed our ability to characterise stars across the Milky Way. Its combination of high-precision astrometry, all-sky photometric and spectroscopic observations, and repeated measurements over a multi-year baseline provides a unique opportunity to study stellar populations homogeneously and to probe stellar multiplicity through several complementary observational channels \citep{gaia2016, EDR3-DPACP-130}. With \textsl{Gaia} Data Release (DR) 3, the mission began delivering not only astrometric and photometric time series, but also low-resolution BP/RP spectra and, for a substantial subset of sources, radial velocities (RVs) and astrophysical parameters derived by dedicated processing modules such as \texttt{GSP-Phot} and \texttt{ESP-HS} \citep{DR3-DPACP-185,DR3-DPACP-186,DR3-DPACP-149}, together with the first \textsl{Gaia} Non-Single-Star (NSS) catalogue of orbital solutions \citep{DR3-DPACP-100,DR3-DPACP-163, Gosset2025}. We emphasise that a glossary is given in Appendix~\ref{sec:glossary} to help readers navigate \textsl{Gaia} terminology without having to refer back and forth between the different \textsl{Gaia}~DR4~papers.

\textsl{Gaia}~DR4 represents a major step forward in this respect, with an observational baseline extended to 66 months. It provides, for the first time, a combination of multi-epoch products including refined epoch photometry, epoch astrometry, RV time series, and epoch spectroscopy, substantially expanding the temporal and observational information available for the stars observed by the mission. This is particularly important for massive and intermediate-mass stars, which were only sparsely represented in several of the relevant \textsl{Gaia} DR3 products. The longer time baseline and combination of complementary observing techniques open new possibilities for identifying and characterising binary and higher-order multiple systems, while simultaneously providing homogeneous stellar parameters across a much larger fraction of the Galactic population.

Massive stars ($M_{\rm init} > 8 M_{\odot}$) are cosmic engines of galaxies and play a central role in a wide range of astrophysical processes. Through their winds, ionising radiation, and supernova explosions, they contribute to the chemical enrichment, energy budget, and structure of the interstellar medium. They are also the progenitors of neutron stars and black holes, and of the compact-object mergers now routinely detected as gravitational-wave sources \citep{langer12}. Understanding their formation, evolution, and ultimate fate therefore has consequences that extend well beyond stellar astrophysics, connecting the physics of individual stars to galactic evolution and multi-messenger astronomy.

Although massive O- and early B-type stars dominate the feedback budget of galaxies, intermediate-mass stars extending down to late B- and A-type stars provide a critical link between massive-star astrophysics and the broader stellar population. These stars are sufficiently numerous to provide statistically significant laboratories for studying stellar structure, rotation, magnetic activity, and binary evolution, while still retaining evolutionary pathways connected to the high-mass regime. They exhibit a rich diversity of phenomena, including chemically peculiar stars, rapidly rotating objects, blue stragglers, mass-transfer products, and merger remnants, many of which bear the signatures of past binary interaction \citep{zahn77,abt76,moe2017}. Their longer main-sequence lifetimes compared with O stars allow binary-evolution processes to be observed over a broader range of evolutionary states, while their higher space density enables statistically robust population studies. Extending multiplicity surveys to A-type stars therefore provides an important bridge between the well-studied massive-star population and the general stellar population, allowing the transition between isolated evolution, rotational mixing, and interaction-driven evolution to be characterised over a substantially broader mass range.

A defining property of massive stars is their exceptionally high multiplicity. Spectroscopic and interferometric surveys of Galactic and Magellanic Cloud O- and early B-type stars have consistently found that the majority belong to binary or higher-order multiple systems with companions close enough to interact at some stage of their evolution \citep{Sana2012, Sana2013, Sana2025, Almeida2017, Mahy2020, Britavskiy2025, Villasenor2025,moe2017}. Binary interaction through mass transfer, common-envelope evolution, tidal spin-up, or merger can reshape the evolutionary pathways of both components, producing stripped helium stars, rapidly rotating Be stars, blue stragglers, and progenitor systems of stripped-envelope supernovae and compact-object binaries \citep{langer12, demink13,marchant2024}. A robust description of stellar evolution and of the population of massive-star endpoints therefore requires not only accurate stellar parameters, but also a statistically meaningful characterisation of orbital periods, mass ratios, and eccentricities across a broad range of spectral types and evolutionary stages.

Assembling such a census has historically been observationally expensive. RV monitoring campaigns capable of detecting spectroscopic binaries require repeated high-resolution spectroscopy over timescales ranging from days to years and are most sensitive to systems with short periods and favourable orbital inclinations. Eclipsing binaries are restricted to systems viewed close to edge-on, while wide and long-period systems are more readily accessible through direct imaging or astrometric techniques. Consequently, even the best-studied massive-star populations provide only partial and technique-dependent views of the underlying multiplicity and orbital-parameter distributions, and are generally limited to the relatively small sky areas or magnitude ranges accessible to pointed observing programmes.

The extended \textsl{Gaia}~DR4 baseline, homogeneous all-sky coverage, and complementary astrometric, photometric, and spectroscopic information offer an unprecedented opportunity to investigate massive and intermediate-mass stars across the upper Hertzsprung--Russell diagram (HRD), from the main sequence to the classical Be, Wolf--Rayet (WR), luminous blue variable (LBV), yellow hypergiant (YHG) and red supergiant (RSG) phases. We compile a Galactic catalogue of O-, B-, and A-type stars, Be stars, WR stars, LBV, YHG, and RSG candidates by combining literature compilations with \textsl{Gaia}~DR4 data. We examine the astrophysical parameters within the selected populations (Sect.~\ref{sec:Catalog}), and use Gaia RV measurements and Non-Single-Star orbital solutions to investigate stellar multiplicity, orbital-period distributions, and dynamical masses (Sect.~\ref{sec:multiplicity}). We also identify candidate higher-order multiple systems and highlight individual objects of particular interest (Sect.~\ref{sec:validation}). The results are discussed in Sect.~\ref{sec:discussion}, followed by our conclusions in Sect.~\ref{sec:conclusion}.

\section{Catalogues}
\label{sec:Catalog}
We compiled a Galactic catalogue of O-, B-, and A-type stars, Be stars, WR stars, LBV candidates, and RSG candidates by merging literature catalogues. The main-sequence OB sample combines the ALMA OB-star catalogue of \citet[][20,389 objects]{ALSIIICat}, the LAMOST OB catalogues of \citet{Liu2019,Liu2024}, and the samples of \citet{Ijspeert2021,Zari2021,Quintana2025}, including the OBA census within 3~kpc and the OB census within 1~kpc. Since OB-star definitions vary between these compilations, some inconsistencies may arise; these are discussed in \citet{ALSIIICat}. We also included \citet{Khalatyan2024}, retaining sources with effective temperatures above 3,000~K and masses above $1.4~M_{\odot}$ to include A-type stars and red supergiants. Additional A-type stars were drawn from \citet{royer2007,renson2009,zorec2012,Chen2017,Yang2024}, while Be stars were selected from \citet{Bodensteiner2020,Labadie-Bartz2022,Sigut2023}. Spectral classifications were cross-checked against the literature (e.g. \citealt{Ge2024}) and SIMBAD. The evolved populations comprise the WR catalogue of \citet{Crowther2005}, the LBV catalogue of \citet{Richardson2018}, and the RSG candidates of \citet{Healy2024}. This literature compilation contains 9,534,343 unique sources.

To extend the census beyond previously catalogued objects, we supplemented it with \textsl{Gaia}~DR4 astrophysical parameters. We selected sources with effective temperatures between 7,500 and 100,000~K in either \texttt{teff\_gspphot} or \texttt{teff\_esphs}, both available in the \texttt{all\_source\_astrometry} table. The lower threshold limits contamination from cooler stars, while the literature compilation provides a separate selection of RSG candidates. The two temperature estimates are complementary, although their reliability and applicable temperature ranges differ, particularly at the highest temperatures. All input tables were cross-matched using \texttt{source\_id}. The resulting 43,913,066 entries included 7,083,289 duplicates, yielding 36,829,777 unique sources: 17,780,305 in the 7,500--10,000~K interval, 9,515,129 in the 10,000--100,000~K interval, and 9,534,343 from the literature compilation.

Each source was subsequently assigned a spectral type and subjected to selection criteria designed to remove objects unlikely to be massive stars or with uncertain classifications. Be stars, WR stars, LBV candidates, RSG candidates, and YHG candidates were treated separately, preserving these rare, short-lived populations from the subsequent selection cuts.

\subsection{Distances}
\begin{figure}[htbp]
    \centering
    \includegraphics[width=0.9\linewidth, trim={5 5 5 5}, clip]{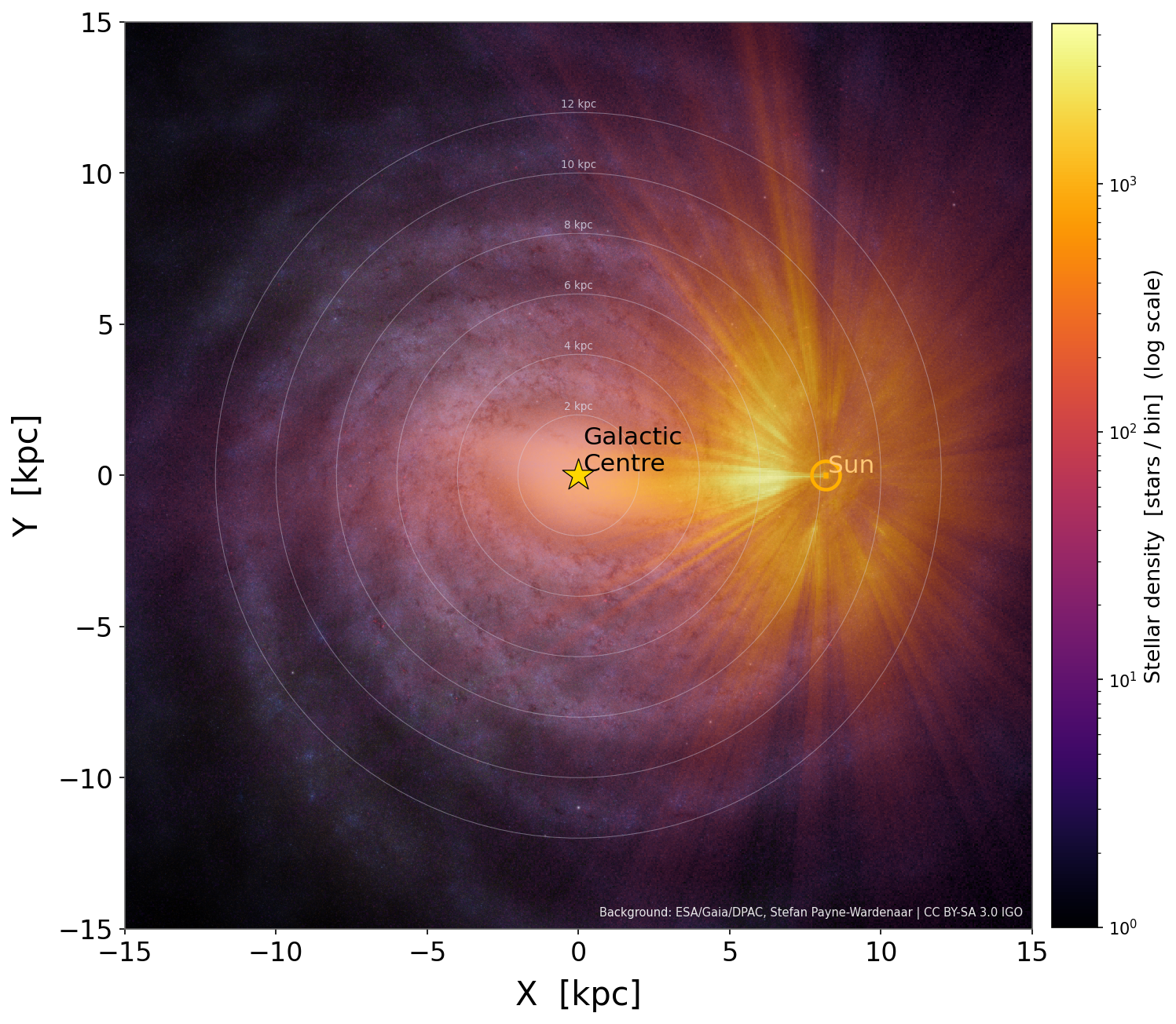}
    \caption{Stellar density map of the 36.7 million high- and intermediate-mass sources in our catalogue projected onto the Galactic plane. Coordinates are Galactocentric Cartesian with (0,0)~kpc being the centre of the Galaxy, and (X,Y) = (8.178, 0)~kpc being the location of the Sun. Galactic rotation proceeds clockwise as plotted. The Galactic Centre is marked by the dark gold star symbol at the origin; the orange $\odot$ symbol marks the position of the Sun.}
    \label{fig:GalacticPlane}
\end{figure}

For every source we computed a new distance from its parallax. The parallax was first corrected for the known small systematic offset of \textsl{Gaia} parallaxes by subtracting a per-star bias estimate (given by \texttt{tentative\_parallax\_bias} parameter, see \citealt{DR4-DPACP-207}). Parallax uncertainties were then inflated to account for the fact that the \textsl{Gaia} formal errors are underestimated, following \citet{maiz2021}. Because inverting a noisy parallax gives biased distances, we derived the distance from a Bayesian posterior. The prior is the distribution of OB stars above and below the Galactic plane of \citet{maiz2001} and \citet{maiz2008}: a thin disc with a scale height of 31.8~pc plus a small halo component (3.9~\% of stars, width 490~pc) representing runaway stars, with the Sun placed 20~pc above the plane. Close to the Galactic plane ($|b| < 1^{\circ}$) the halo is switched off and the latitude is fixed at $1^{\circ}$ so that the posterior remains well behaved. We adopt the posterior median as the distance and half of the 16th to 84th percentile range, divided by the median, as its relative uncertainty. This could be done for 36,472,589 sources (99.0~\% of the input sample). For a further 287,174 sources, we adopted the \texttt{distance\_gspphot} when available. For 70,014 sources, no parallax-bias estimate and no \texttt{distance\_gspphot} was available. These sources therefore had no usable distance estimate. The median relative uncertainty of the adopted Bayesian distances is 0.35, indicating that individual distance estimates, particularly for faint sources, should be treated with caution. Fig.~\ref{fig:GalacticPlane} illustrates the position of the 36.7 million sources in the Galactic plane.

\subsection{Absolute magnitude}
From the distance and the \textsl{Gaia} $G$ magnitude we computed the absolute magnitude $M_G = G - 5 \log_{10} (d) + 5$. The extinction in the $G$ band, $A_G$, was taken from the astrophysical pipeline (\texttt{ag\_esphs}, when available or \texttt{ag\_gspphot}, otherwise). Subtracting it gives $M_{G,0} = M_G - A_G$. Sources for which either $M_G$ or $M_{G,0}$ could not be computed, owing to a missing distance or extinction estimate, were excluded from the subsequent analysis. This removed 890,586 sources from the initial sample.

\subsection{Spectral type}
Spectral types were assigned following a fixed order of priority, ensuring that a more specific classification was not overwritten by a less specific one. The classification procedure considered Be and, WR stars, LBV, YHG, and RSG candidates separately from the other spectral classes.

We first used the \texttt{classlabel\_espels} parameter to identify Be and WR stars from their emission-line properties, yielding 17,558 Be stars and 265 WR stars. We then identified YHG candidates among the remaining unclassified sources using the following criteria: an F or G spectral classification from \texttt{spectraltype\_espels}, $\log g<2$, $4800 \leq T_{\rm eff} \leq 7500$~K, and $M_G<-5$ \citep{dejager1998}. This selection identified 43 YHG candidates. Sources satisfying these criteria were assigned to the YHG class before applying the RSG selection criteria, since F- and G-type hypergiants can also satisfy the criteria adopted for RSG candidates. We subsequently identified RSG candidates among the remaining unclassified sources using $M_{G,0}<-4$, $\log g<1.5$, and $T_{\rm eff}<$~7,500~K. This yielded 92,104 RSG candidates based on their Gaia parameters. We also incorporated known evolved massive stars from the literature catalogues, i.e., 405 WR stars, 27 LBVs, and 634 RSG candidates. These literature classifications were given priority over classifications based solely on the Gaia parameters.

For the remaining sources without an assigned spectral type, we used the spectral classification provided by \texttt{spectraltype\_espels}, following two complementary criteria. First, when \texttt{flags\_espels\_spectraltype} was equal to 0 or 1, the spectral classification was adopted directly. Second, for sources with other flag values or a missing flag, the classification was accepted only when the effective temperatures provided by \texttt{teff\_gspphot} and \texttt{teff\_esphs} agreed within 1,000~K. This additional consistency criterion was introduced to reduce contamination from unreliable spectral classifications and discrepant temperature estimates. The adopted spectral classes were restricted to their conventional effective-temperature ranges: O stars ($T_{\rm eff}>29,000$~K), B stars ($10,000 \leq T_{\rm eff} \leq 29,000$~K), and A stars ($7,500 \leq T_{\rm eff}<10,000$~K). The first criterion yielded 2,680,756 classifications, while the temperature-agreement criterion provided an additional 4,454,456 classifications. In total, 7,135,212 previously unclassified sources received a spectral type through these two procedures. Sources for which \texttt{spectraltype\_espels} was missing or could not be reliably interpreted, including cases where the two temperature estimates disagreed by 1,000~K or more, were not assigned a spectral type and were excluded from the final sample.

\subsection{Final sample}
The final catalogue that will be used in the following contains 7,271,588 sources: 5,946,215 A-type stars, 1,198,654 B-type stars, 15,192 O-type stars, 18,191 Be stars, 92,161 RSG candidates, 42 YHG candidates, 502 WR stars, 29 LBVs, and 602 hot subdwarfs. 

\begin{figure*}[htbp]
    \centering
    \includegraphics[width=0.33\linewidth, trim={5 5 0 7}, clip]{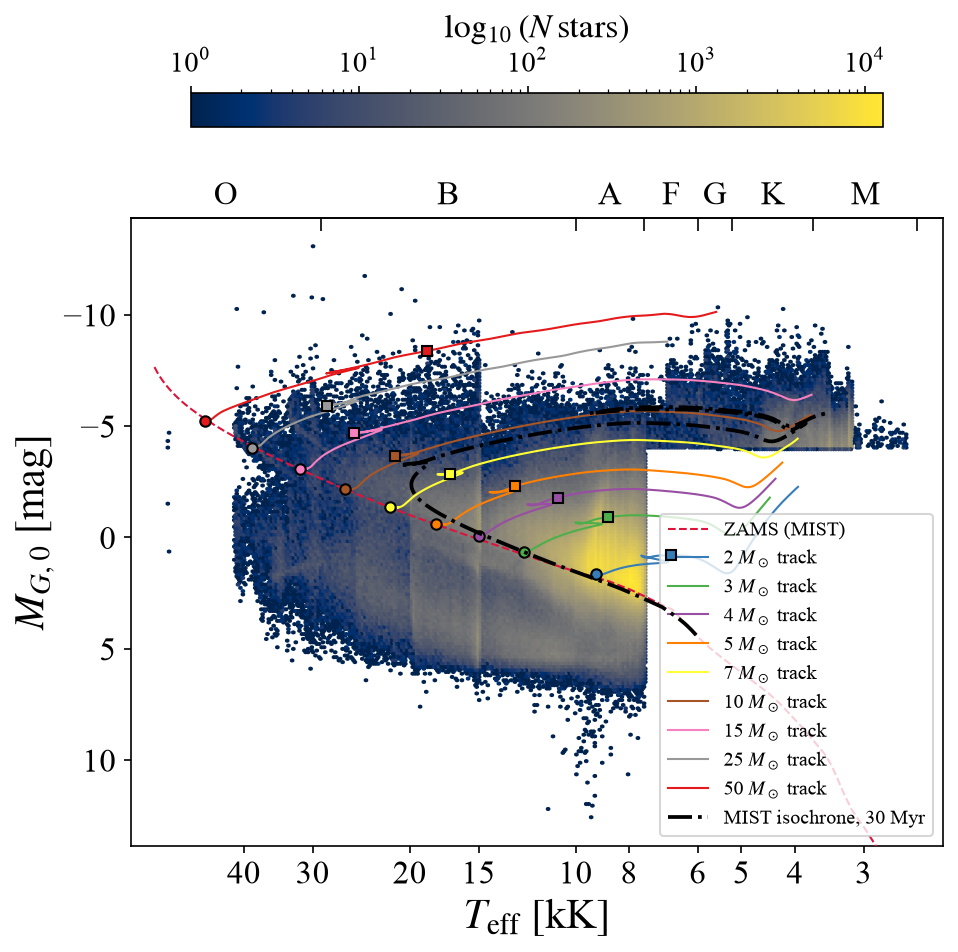}\hfill
    \includegraphics[width=0.33\linewidth, trim={5 5 0 7}, clip]{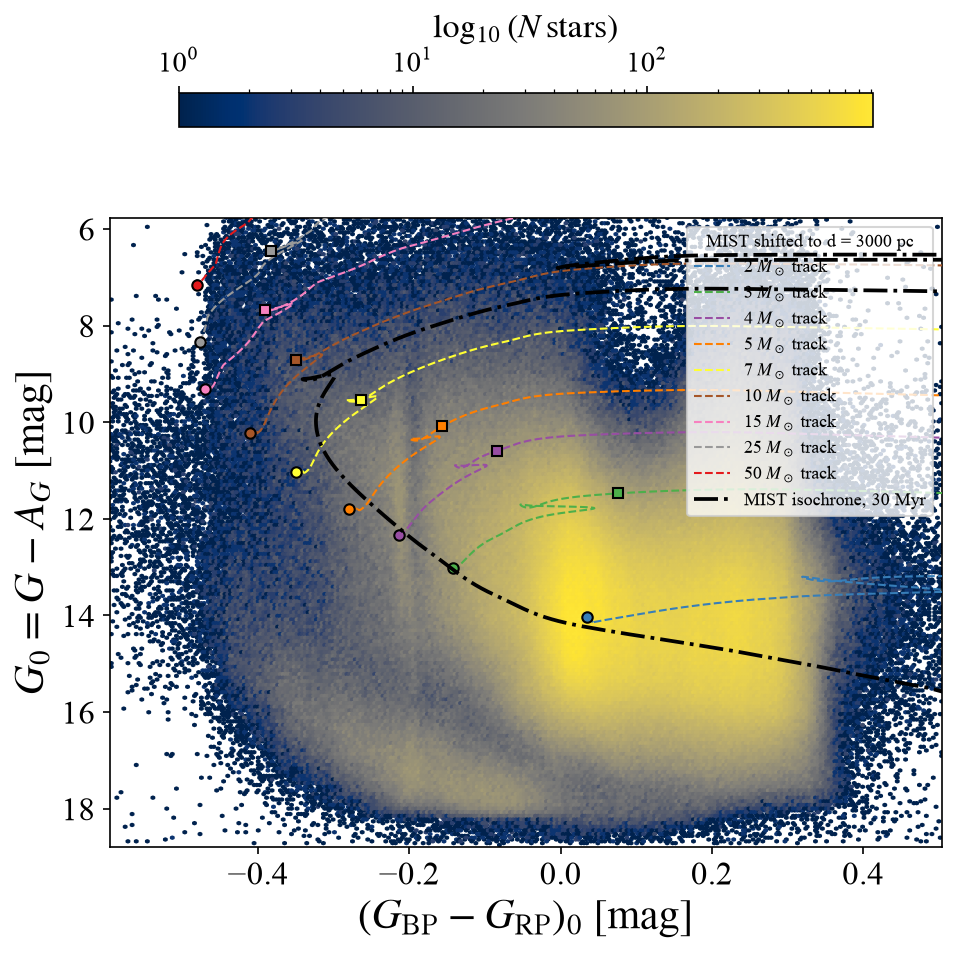}\hfill
    \includegraphics[width=0.33\linewidth, trim={5 5 0 7}, clip]{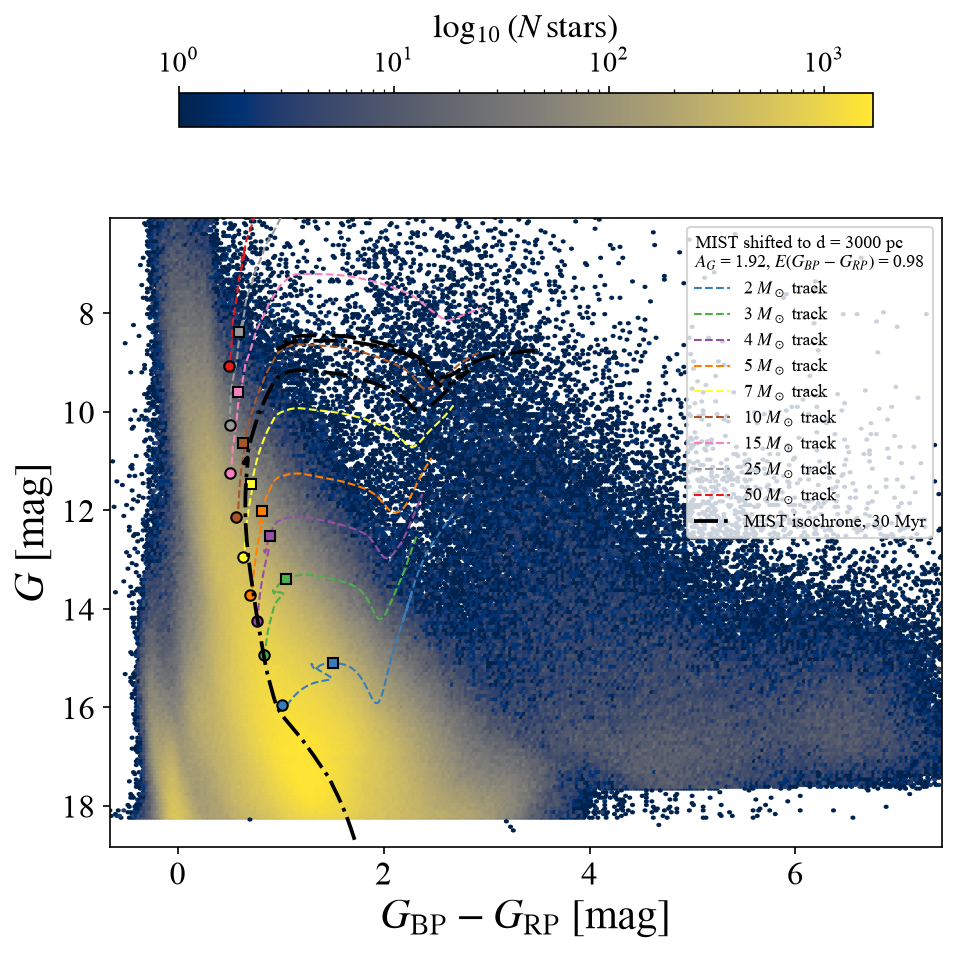}
    \caption{Hertzsprung-Russell diagram and colour-magnitude diagram of all the stars in our sample. The black dashed-dotted line represents the 30-Myr isochrones to illustrate the distinction between high- and intermediate-mass stars. }
    \label{fig:HRD}
\end{figure*}

We further examined the distribution of effective temperatures and extinction-corrected absolute magnitudes for the final sample using the \textsl{Gaia} astrophysical parameters. Although both \texttt{teff\_gspphot} and \texttt{teff\_esphs} are available for a large fraction of sources, their respective temperature ranges and reliability differ. In particular, \texttt{teff\_gspphot} does not extend beyond approximately 40,000~K, whereas \texttt{teff\_esphs} reaches temperatures of up to 55,000~K. Moreover, significant discrepancies between the two estimates are observed in the O-star regime. We therefore preferentially adopted \texttt{teff\_gspphot} to construct the HRD shown in Fig.~\ref{fig:HRD}, ensuring consistency with the effective temperatures used in the extinction-corrected absolute-magnitude analysis. The diagram shows effective temperature as a function of extinction-corrected absolute magnitude in the Gaia $G$ band. We also overplotted the Zero-Age Main Sequence (ZAMS) and selected evolutionary tracks from the MESA Isochrones and Stellar Tracks (MIST) database \citep{Dotter2016,Choi2016,Dotter2026,Bauer2026}. The resulting distribution reveals the expected stellar populations, including the main sequence and evolved massive-star candidates. Most sources occupy the region corresponding to initial stellar masses between approximately 2 and 5~$M_{\odot}$. A population of hot sources is also found below the ZAMS, potentially including hot subdwarfs, Be and stripped stars. However, their nature cannot be established from their position in the HRD alone. 

To provide an approximate distinction between massive and intermediate-mass stars, we compared the positions of the selected sources in the extinction-corrected HRD with a 30-Myr MIST isochrone (solar metallicity, non-rotating). The isochrone, from the point where the initial mass reaches 8~$M_\odot$ onward, is used as a practical boundary between the massive- and intermediate-mass regimes. Of all the sources in the HRD sample, 13,608-17,949 lie on the massive side (massive-star candidates) and 6,903,688-6,911,516 on the intermediate-mass side (intermediate-mass candidates). A further 69,004-73,418 sources lie within 1 $\sigma$ of the boundary ($\sigma$ = 0.5~mag in $M_{G,0}$ and 0.05~dex in $\log T_{\rm eff}$) and are not assigned, and 276,877 hot sources ($T_{\rm eff} > 10$~kK) lie more than 1 mag below the ZAMS. These numbers are indicative: the position of evolved stars can be affected by binary interaction, rotation, extinction uncertainties and the limitations of the adopted stellar parameters. Finally, the effective temperatures provided by \textsl{Gaia}~DR4 should be treated with particular caution for WR stars and LBVs, for which the adopted stellar-atmosphere parameters may not provide a reliable representation of their physical effective temperatures.

\section{Multiplicity}
\label{sec:multiplicity}
\subsection{Radial velocities}
\label{sucsec:rvrobust}

The validity of \textsl{Gaia}~DR4 radial velocities (RVs) is assessed using processing-level criteria that depend on the effective temperature of the synthetic RV template (given by \texttt{rv\_template\_teff} in the \texttt{all\_source\_rvs} table), and on the $G_{\rm RVS}$ magnitude. If the RV template temperature is higher than 14,500~K for $G_{\rm RVS} \leq 12$~mag or 8,500 K for $G_{\rm RVS} > 12$~mag \citep{DR4-DPACP-240}, the RVs are reported as non valid. The RV template temperature must not be confused with the astrophysical effective temperature (given by \texttt{teff\_gspphot} or \texttt{teff\_esphs}). The former describes the synthetic spectrum selected to derive the RVs. This is not necessarily a reliable estimate of the physical temperature of the star. Consequently, an astrophysically hot source may have a template temperature below the hot-template threshold and may therefore be flagged as valid. Conversely, a source with a lower astrophysical temperature may be processed with a hotter template. Emission-line spectra also lead to invalid RV measurements because the standard RV determination does not reliably account for such features. \textsl{Gaia}~DR4 publishes computed RVs whether or not they pass the validity criteria. Therefore, the presence of an RV value does not by itself imply that it is valid.

\begin{figure}[htbp]
\centering
\includegraphics[width=0.9\linewidth]{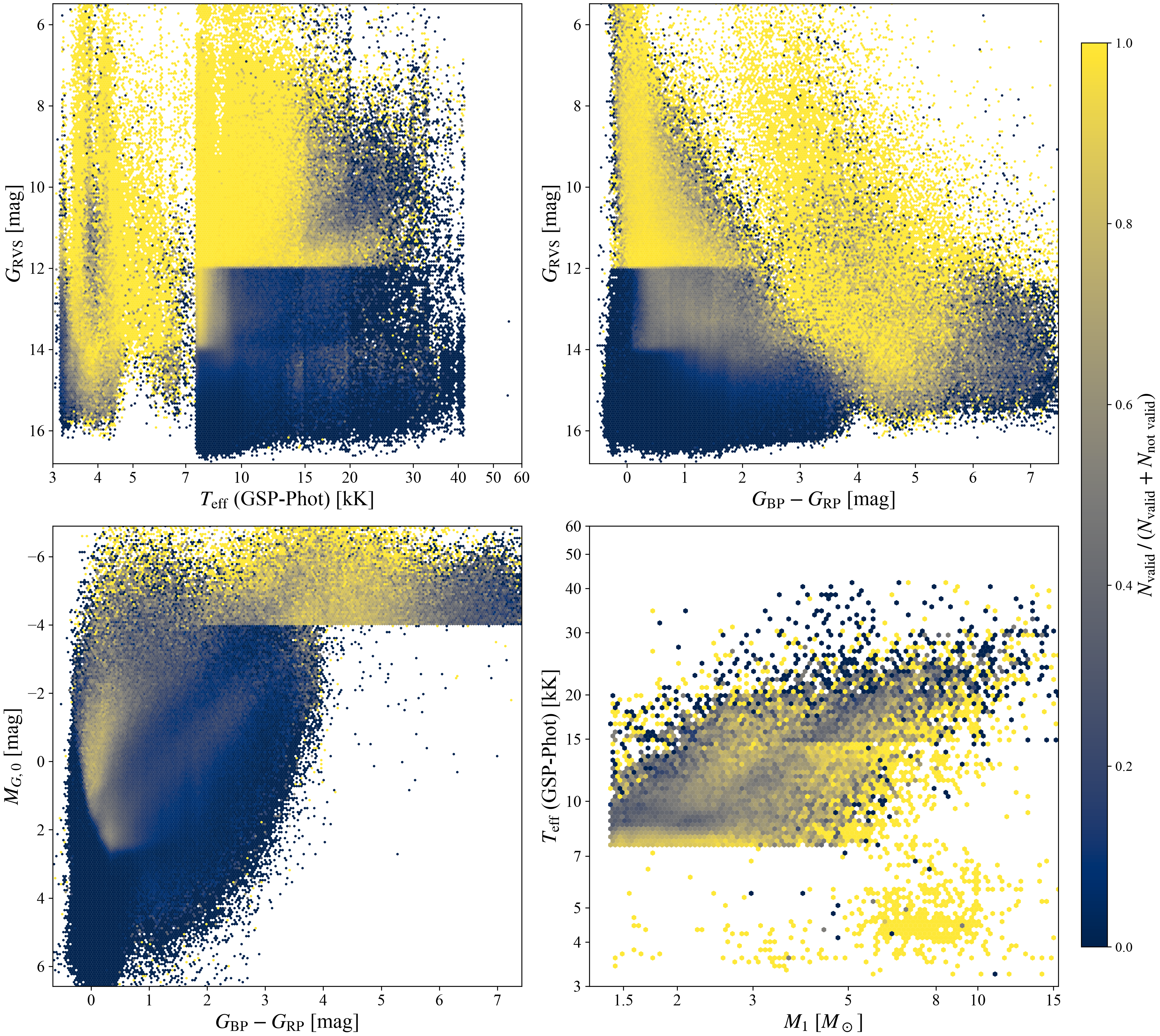}
\caption{Fraction of sources with a valid \textsl{Gaia}~DR4 RV (\texttt{rv\_invalid\_reason}~$= 0$) of (a) $G_{\rm RVS}$ vs $T_{\rm eff}$, (b) $G_{\rm RVS}$ vs $G_{BP}-G_{RP}$, (c) $M_{G,0}$ vs $G_{BP}-G_{RP}$, and (d) $T_{\rm eff}$ vs $M_1$. The colour scale is common to all panels.}
\label{fig:RV_valid}
\end{figure}

The main difficulty in determining accurate RVs for hot stars arises from the limited wavelength coverage of the RVS, which encompasses both the Ca\,{\sc ii} infrared triplet and the hydrogen Paschen lines. In hot-star spectra, the relative strengths and proximity of these features can differ substantially from those predicted by the adopted templates. In particular, a mismatch between the template and the observed spectrum can cause the cross-correlation procedure to incorrectly associate the hydrogen Paschen lines with the neighbouring Ca\,{\sc ii} features, resulting in a systematic offset in the derived RVs \citep{DR4-DPACP-240}. For sources affected by template mismatch, the absolute RV measurements may be systematically biased. In some cases, a nearly constant offset across successive transits may leave the relative epoch-to-epoch variations useful for identifying RV variability. However, this cannot be assumed for every source: changes in spectral-line profiles, emission, or the relative contribution of blended features may also affect the measured RVs. We therefore distinguish between the validity of the absolute RV measurement, the availability of an RV time-series statistic, and the reliability of an orbital solution derived from that time series. The use of RV variability information for sources with invalid absolute RVs is considered on a source-by-source basis and is not treated as an independent validation of their orbital parameters. Several illustrative examples are discussed in Sect.~\ref{sec:validation}. Before examining these individual systems, we first investigate how the available RV measurements are affected by the stellar parameters.

We cross-matched our catalogue of 7,271,588 sources with the \textsl{Gaia}~DR4 \texttt{all\_source\_rvs} table. This gives 6,571,610 entries. 1,214,592 sources (16.7~\% of the catalogue, or 18.5~\% of those present in the \texttt{all\_source\_rvs} table) have a valid RV. 5,357,018 (73.7\% of the catalogue, or 81.5~\% of those present in the \texttt{all\_source\_rvs} table) have a non-zero \texttt{rv\_invalid\_reason} (or non-valid RVs), and 699,978 (9.6~\%) have no entry in the \texttt{all\_source\_rvs} table. A small residual of 915 valid sources (0.08~\%) has $\texttt{rv\_std\_dev} \geq 577$~km s$^{-1}$, a condition for which the RV should be flagged non-valid.

By contrast, \texttt{rv\_amplitude\_robust} is a statistical parameter of the RV time series \citep{DR4-DPACP-243} listed in the \texttt{all\_source\_rvs} table. It is a computed quantity, so a non-null value only shows that the statistic could be calculated for that source. It does not show that the underlying RVs passed the RV validation criteria. A non-null \texttt{rv\_amplitude\_robust} therefore does not imply a valid RV, and a selection based on it can include sources, such as hot stars, whose RVs are flagged as invalid. Consequently, the distribution of robust RV amplitudes is not expected to peak exactly at zero, even for sources without significant orbital motion. Measurement uncertainties, intrinsic stellar variability, and the temporal sampling of the \textsl{Gaia} observations can produce non-zero amplitudes. The observed distribution should therefore not be interpreted as a direct separation between single and binary stars.

\begin{figure}[htbp]
\centering
\includegraphics[width=0.9\linewidth]{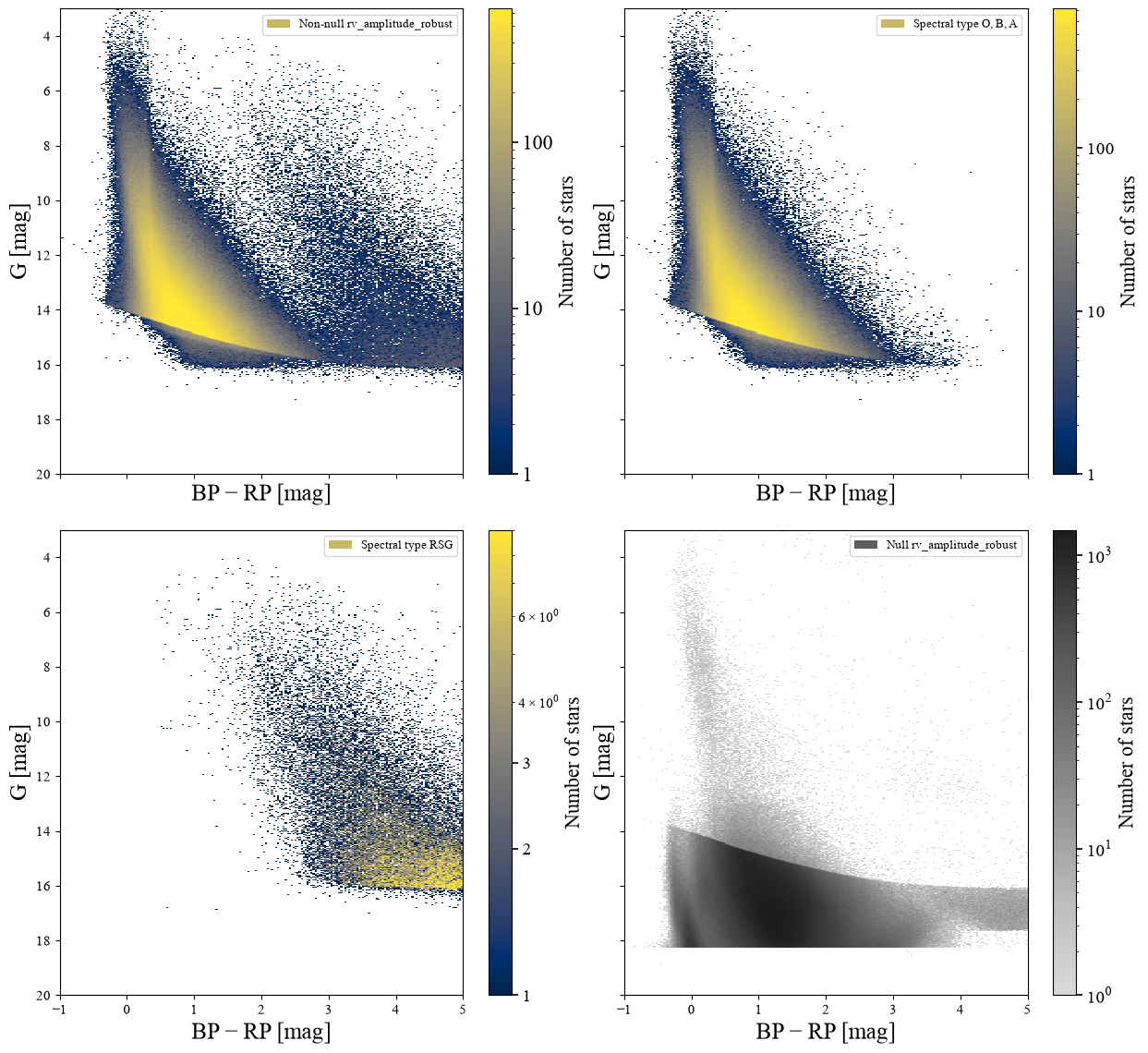}
\caption{Colour--magnitude diagrams of the final sample. The four panels show (top-left) the sources with \texttt{rv\_amplitude\_robust} information, (top-right) the O-, B-, and A-type stars, (bottom-left) the RSG candidates, and (bottom-right) all the sources without \texttt{rv\_amplitude\_robust} information.}
\label{fig.ajl.png}
\end{figure}

We obtain 1,677,001 sources for which a robust peak-to-peak amplitude of the RV time series is available. Of these, 1,628,903 are OBA stars and 47,938 are RSG candidates. Figure~\ref{fig.ajl.png} illustrates the location of different samples in the Colour-Magnitude Diagram (CMD). The top-left panel shows all the sources for which information on \texttt{rv\_amplitude\_robust} is available. The colour scale indicates the source density. The top-right panel isolates the 1,628,903 OBA stars in the selected RV sample, while the bottom-left panel shows the 47,938 RSG candidates. The OBA subset forms the principal sample used below to investigate the distribution of RV amplitudes among upper-main-sequence stars. The sources for which no \texttt{rv\_amplitude\_robust} is provided are shown in the bottom right panel of Fig.~\ref{fig.ajl.png}. We use it as a homogeneous measure of observed RV variability across the large sample. It should not, however, be interpreted directly as an orbital semi-amplitude: in general, \texttt{rv\_amplitude\_robust}$/2$ need not be equal to the orbital semi-amplitude $K_1$, owing to incomplete phase coverage, measurement uncertainties, intrinsic stellar variability, and the treatment of individual RV measurements.

\begin{figure}[htbp]
\centering
\includegraphics[width=0.9\linewidth]{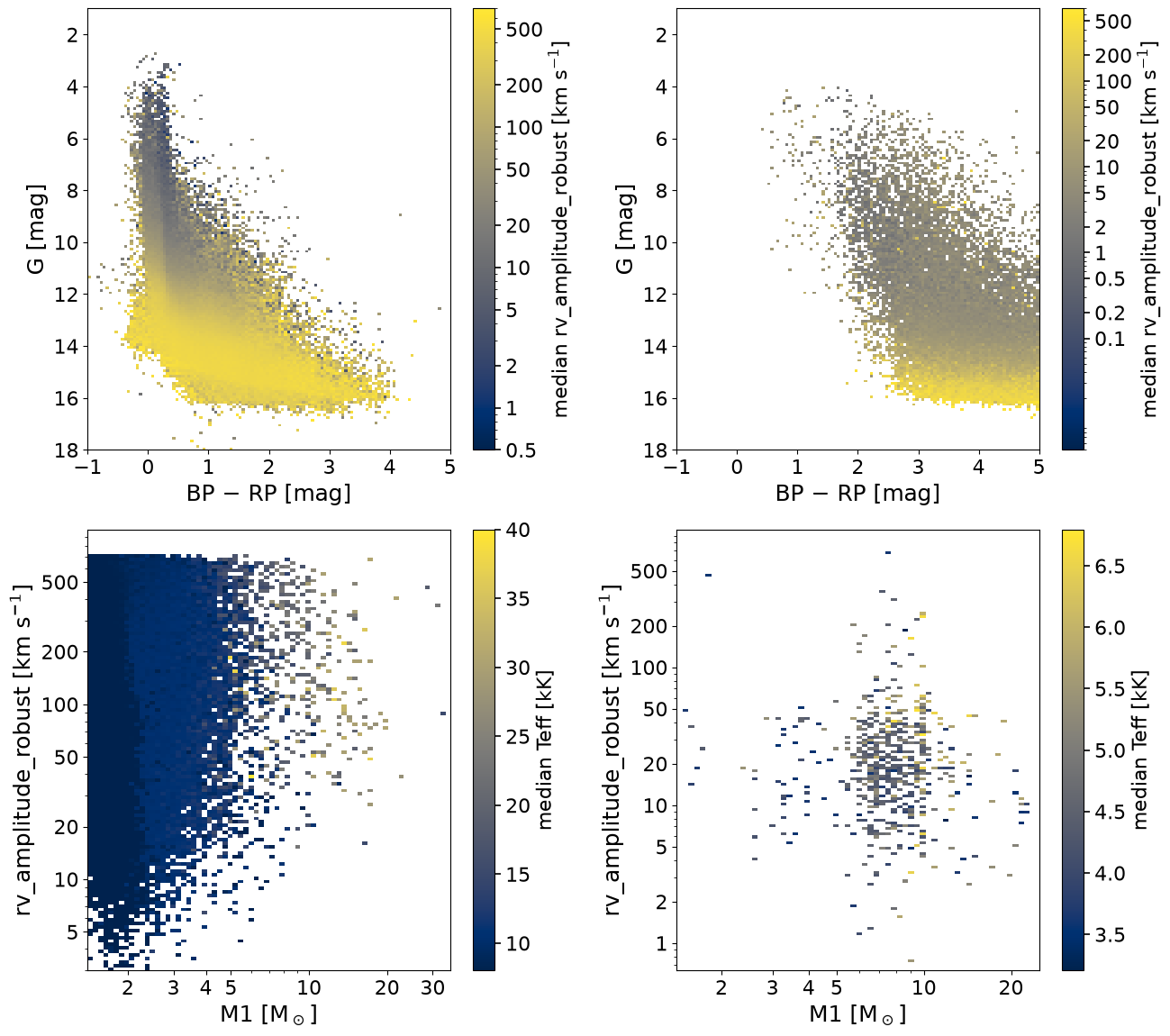}
\caption{Comparison of primary mass and robust RV amplitudes for OBA stars and RSG candidates. The left-hand panels show OBA stars, which cover a broad range of primary masses, while the right-hand panels show that most RSG candidates have $M_{1} \geq 8~M_{\odot}$.}
\label{fig.ajl2.png}
\end{figure}

We cross-match the 1,628,903 OBA stars with the \texttt{all\_source\_rvs} table containing the statistics of their RV time series \citep{DR4-DPACP-243}. Figure~\ref{fig.ajl2.png} shows the resulting distribution of robust RV amplitudes. The top-left panel displays the robust peak-to-peak amplitude, \texttt{rv\_amplitude\_robust}, as a function of position in the CMD, with the colour scale indicating the amplitude. The bottom-left panel shows the robust amplitude as a function of primary mass $M_{1}$, with the colour scale representing the effective temperature. A large fraction of the OBA stars show robust RV amplitudes above $100~\mathrm{km~s^{-1}}$ for $M_{1}<20~M_{\odot}$. These large-amplitude sources are consistent with OBA stars exhibiting substantial RV variability, including binary candidates.

The RSG candidates are considered separately in the CMD shown in Fig.~\ref{fig.ajl2.png}. Bright RSG candidates with $G<11$~mag typically have \texttt{rv\_amplitude\_robust} $<100~\mathrm{km~s^{-1}}$, whereas fainter candidates show systematically larger amplitudes. Because \texttt{teff\_esphs} is not provided below 7,500~K, the corresponding temperature distribution is instead based on the \texttt{teff\_gspphot} estimates. For the majority of RSG candidates, the robust RV amplitudes are $\leq 50~\mathrm{km~s^{-1}}$ for $T_{\rm eff}<$~6,000~K. Figure~\ref{fig.ajl3.png} shows the distribution of robust RV amplitudes in bins of $10~\mathrm{km~s^{-1}}$ for the massive-star samples with $M_{1}\geq1.4~M_{\odot}$ and \texttt{rv\_amplitude\_robust} $<700~\mathrm{km~s^{-1}}$. The distributions contain 1,287,186 A-type stars, 334,543 B-type stars, 47,938 RSG candidates, and 1,610 O-type stars, for the other sources in the sample, $M_1$ is not available. In all four spectral groups, the largest concentration of sources with large RV variability is found below $100~\mathrm{km~s^{-1}}$.

\begin{figure}[htbp]
\centering
\includegraphics[width=0.9\linewidth]{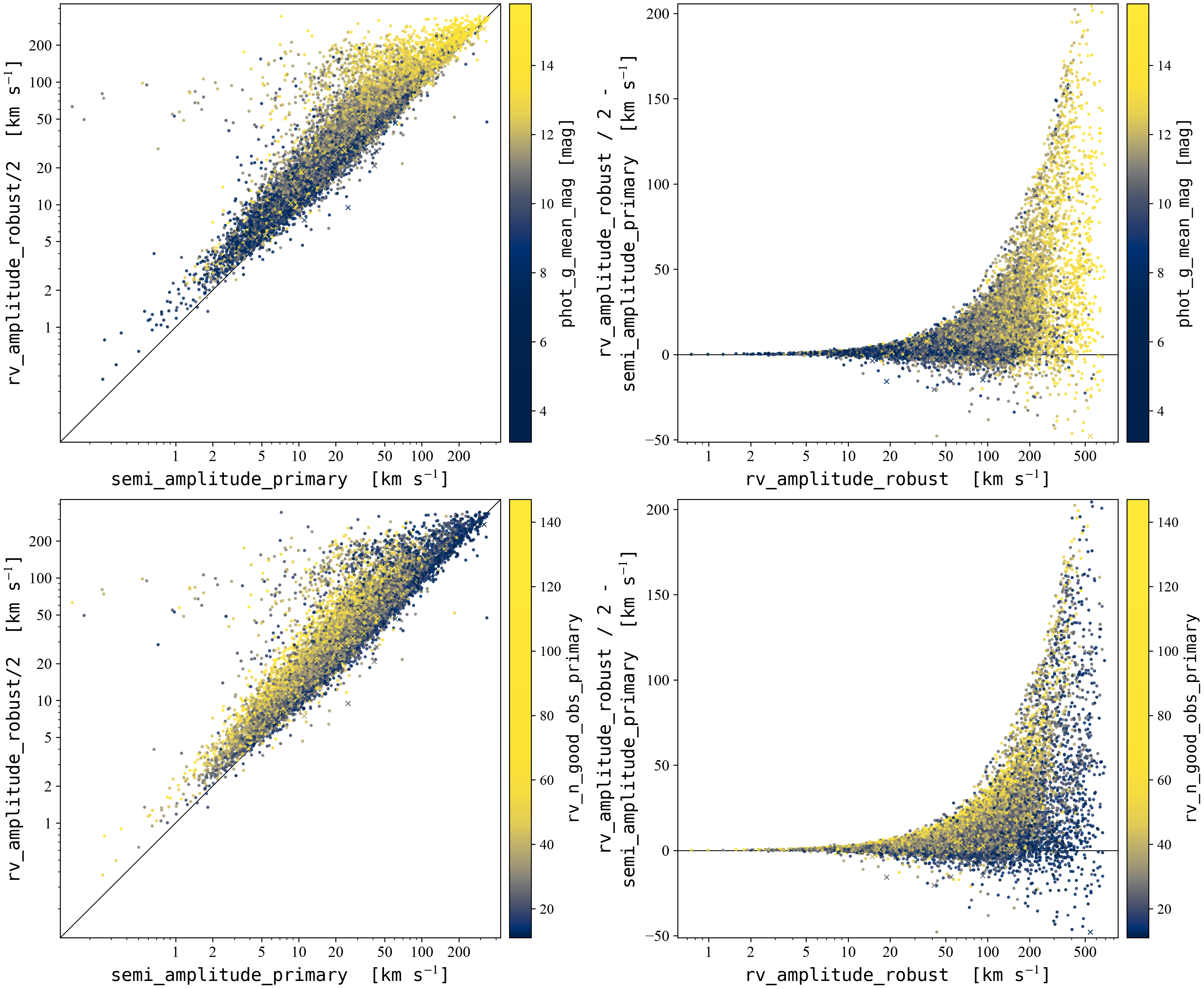}
\caption{Comparison between half the robust peak-to-peak RV amplitude and the orbital semi-amplitude $K_1$ for the OBA stars with SB1 orbital solutions. The left-hand panels show the two quantities against each other, while the right-hand panels show their difference as a function of the robust RV amplitude. The colour scales indicate the mean $G$-band magnitude and the number of transits used in the best orbital fit, respectively.}
\label{fig}
\end{figure}

The robust RV amplitude provides a homogeneous way of identifying sources with substantial RV variability, but it is not by itself an orbital quantity. To investigate the relation between observed RV variability and orbital parameters, we consider the subset of hot binaries in \textsl{Gaia}~DR4 that have an SB1 orbital solution (\texttt{solution\_type} = SB1), a spectral type O, B, or A, and available RV time-series statistics in the \texttt{all\_source\_rvs} table. This represents 18,568 sources. All 18,568 have a non-null value of \texttt{rv\_amplitude\_robust}. The sample is dominated by A-type stars (14,040; 75.6\%) and B-type stars (4,492; 24.2\%), with only 36 O-type stars. For these binary systems, we compare the orbital semi-amplitude $K_1$, or \texttt{semi\_amplitude\_primary}, with half the robust peak-to-peak amplitude \texttt{rv\_amplitude\_robust} of the RV time series available in the \texttt{all\_source\_rvs} table. The top-left panel of Fig.~\ref{fig} compares half the robust RV amplitude with $K_1$, using the mean $G$-band magnitude as the colour scale. The bottom-left panel shows the same comparison, using \texttt{rv\_n\_good\_obs\_primary} as the colour scale.

Most stars lie on or close to the diagonal, indicating broad agreement between half the robust peak-to-peak RV amplitude and the orbital semi-amplitude. The agreement is better for solutions based on fewer transits; the blue points correspond to sources with fewer than approximately 25 transits. This effect is mainly due to the fact that \texttt{rv\_amplitude\_robust} is a range-type statistic characterised by weak but marked divergence with the sample size. The scatter increases towards fainter sources, represented by the blue points with mean $G>12$~mag. These sources mainly correspond to hot binaries with approximately $K_1 > 50~\mathrm{km~s^{-1}}$.

The right-hand panels of Fig.~\ref{fig} show, for the same colour scales, the difference between half the robust RV amplitude and $K_1$ as a function of the robust RV amplitude, which is displayed on a logarithmic scale. The differences increase approximately linearly towards larger robust amplitudes. For sources with mean $G>12$~mag and robust RV amplitudes above $100~\mathrm{km s^{-1}}$, the differences reach approximately $\pm30~\mathrm{km~s^{-1}}$.

This behaviour is associated with the increasing internal scatter in the RV time series towards fainter sources. \citet{DR4-DPACP-243} discuss the detection of RV outlier transits used in the calculation of statistical parameters for the \textsl{Gaia} DR4 RV, $G_{\rm RVS}$, and $V_{\rm broad}$ time series. The robust RV amplitude excludes these outlier transits from the time series. Towards the faintest stars, however, the outliers become more difficult to identify, and a relatively larger fraction can remain in the RV time series used for calculating the SB1 orbital parameters. Consequently, the robust RV amplitude can overestimate the $K_1$ values for sources with mean $G>12$~mag. Conversely, the fitted $K_1$ values can also underestimate the true orbital semi-amplitudes of these hot binary stars.

The comparison therefore illustrates that \texttt{rv\_amplitude\_robust} and $K_1$ trace related, but distinct, properties of the RV time series. The former is a robust measure of the observed peak-to-peak variability, whereas the latter is a model-dependent orbital parameter. Large values of \texttt{rv\_amplitude\_robust} are consequently useful for identifying candidate binaries and characterising the observed RV variability, but they should not be interpreted as a direct measurement of the binary orbital semi-amplitude.

\subsection{Orbital solutions and binary status}
\label{subsec:orbital}
The \textsl{Gaia} NSS catalogues further extend this observational parameter space by providing orbital solutions and dynamical mass estimates. The epoch RVs are determined as mentioned by \citet{DR4-DPACP-240}, and the analyses of the photometric, spectroscopic, and astrometric data have been performed as mentioned by \citet{DR4-DPACP-300}, \citet{DR4-DPACP-270} and \citet{DR4-DPACP-216,DR4-DPACP-299}, respectively.

For the NSS analysis, we cross-matched our 7,271,588-source sample with the \texttt{nss\_two\_body\_orbit} and \texttt{nss\_two\_body\_orbit\_supp} tables and obtained 300,099 entries. These comprise 243,525 A-type stars, 54,930 B-type stars, 252 O-type stars, 517 Be stars, 812 RSG candidates, 5 WR stars, and 2 LBVs candidates, and 56 additional entries. We stress that these numbers refer to orbital-solution entries rather than unique sources, as a same source can have multiple entries depending on whether several orbital solutions or hierarchical configurations are available.

\begin{figure}[htbp]
    \centering
    \includegraphics[width=0.9\linewidth]{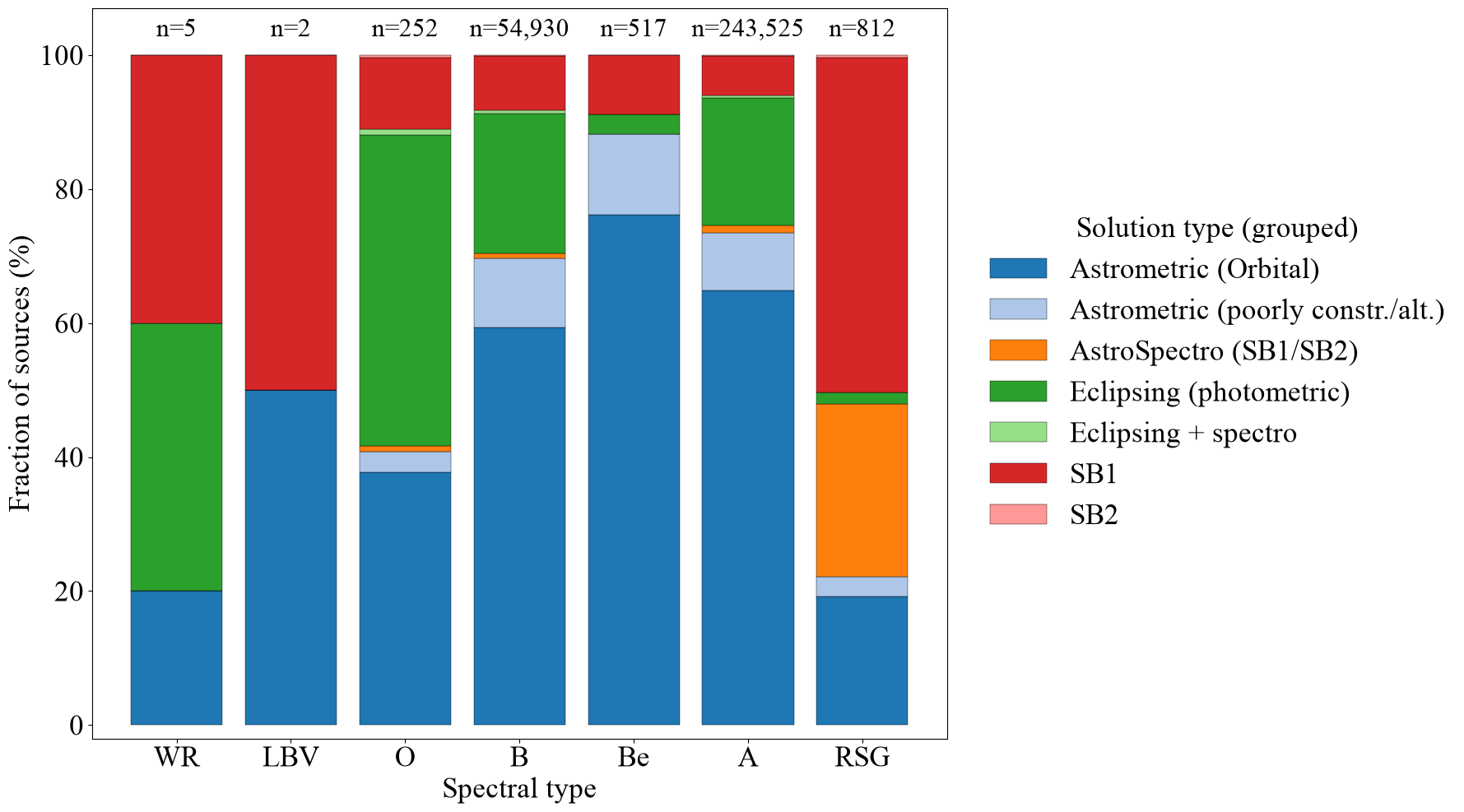}
    \caption{Distribution of the \texttt{solution\_type} provided by the \texttt{nss\_two\_body\_orbit} and \texttt{nss\_two\_body\_orbit\_supp} tables with respect to the spectral classifications of the sources. The same source can appear multiple times in a given column when several orbital solutions, for example with different derived periods, are available.}
    \label{fig:RepartitionOrbitalSolution}
\end{figure}

Figure~\ref{fig:RepartitionOrbitalSolution} shows the fraction of \textsl{Gaia} DR4 NSS orbital solutions of each \texttt{solution\_type} (astrometric, spectroscopic SB1/SB2, eclipsing, and combined types) broken down by spectral class (WR, LBV, O, B, Be, A, RSG) from the \texttt{nss\_two\_body\_orbit} tables. Main-sequence O-, B-, and A-type stars show a distribution dominated by astrometric \texttt{Orbital} solutions, representing 40.9\%, 69.7\%, and 73.4\% of the entries, respectively. For O-type stars, however, eclipsing-binary solutions constitute the largest contribution (47.2\%), followed by astrometric solutions and SB1 solutions (11.1\%). B- and A-type stars show a larger relative contribution from astrometric solutions, while eclipsing-binary solutions account for approximately 20\% of the entries in both classes. The relative scarcity of spectroscopic NSS solutions among massive and intermediate-mass stars should be interpreted in light of the RV processing and validation criteria. These criteria depend on the RV template parameters and the $G_{\rm RVS}$ magnitude, rather than directly on the astrophysical effective-temperature estimates. We therefore compared the astrophysical temperatures with \texttt{rv\_template\_teff} and \texttt{rv\_invalid\_reason} for the sources with NSS orbital solutions. The number of spectroscopic solutions should not be interpreted directly as an intrinsic spectroscopic-binary fraction, because the availability and validity of the RV measurements depend on the adopted template, the spectral features present in the $G_{\rm RVS}$ range, and the observational conditions.

Finally, Be stars stand out for their large fraction of astrometric orbital solutions (76.2\%), with poorly constrained and alternative solutions accounting for another 12\%, likely reflecting the additional complexity introduced by their circumstellar disks. RSG candidates are markedly different, with spectroscopic SB1 solutions making up roughly half of the sample (50.4\%) and a notable combined astrometric-spectroscopic SB1 fraction (25.7\%), consistent with the importance of spectroscopic variability for these evolved, large-radius stars. The WR and LBV subsamples, based on only 5 and 2 entries, respectively, are too small to be statistically meaningful.

\subsection{Orbital-period and eccentricity distributions}
We compare the distributions of period, eccentricity and semi-amplitude of the primary stars provided by the NSS tables with those provided by LIA \citep{DR4-DPACP-236}. $5,331$ sources are in common with an SB1 solution. While most of the solutions agree with each others, we can spot a significant number of systems showing long orbital periods within the LIA solutions, while the orbital periods are short within the NSS solutions (Fig.~\ref{fig:NSSLIA}). There is also a large discrepancy between the primary RV semi-amplitudes where large RV semi-amplitudes are detected within the NSS solutions while their values are small within LIA.

We note that this comparison must be interpreted with care given the methodological differences between the two approaches. The LIA pipeline fits the individual cross-correlation functions while holding the orbital period, eccentricity, argument of the periastron and epoch of periastron fixed at the values derived from the astrometric solution. LIA only focusses on systems with orbital periods longer than 10 days for this reason. It also treats only binary systems and, for its recommended sample, retains solely those sources for which the spectroscopically and astrometrically derived periods and eccentricities agree. By construction, LIA therefore cannot identify or accommodate hierarchical triple (or higher-order) systems. This suggests that at least part of the observed period discrepancy may arise from genuine hierarchical multiplicity rather than measurement error. In an unresolved triple, the astrometric photocentre motion preferentially traces the wider, outer orbit, while the spectroscopic RV variations are dominated by the shorter-period inner orbit. A mismatch between the NSS and LIA periods for a given source may thus constitute a useful diagnostic for identifying such hierarchical systems (Sect.~\ref{sec:highorder}). 

\begin{figure}[htbp]
    \centering
    \includegraphics[width=0.9\linewidth]{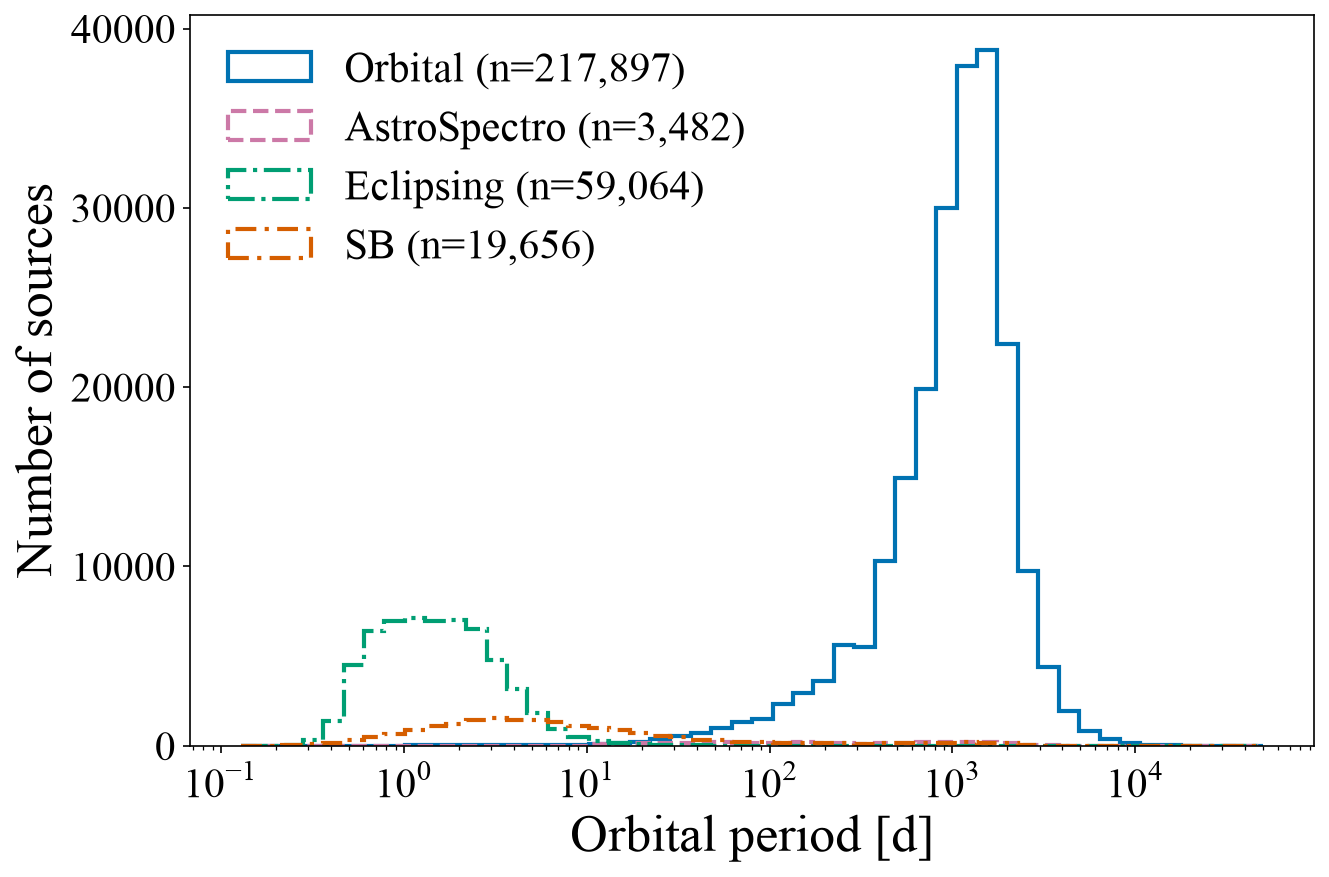}
    \caption{Distribution of orbital periods for the \textsl{Gaia} DR4 NSS binary solutions in the Galactic massive- and intermediate-mass-star sample. The different NSS solution types are shown separately, illustrating their complementary sensitivity to different regions of orbital-parameter space.}
    \label{fig:period1}
\end{figure}

Considering only systems possessing reliable orbital periods and recognised NSS solution types yields a sample of 300,099 entries. Of these, 217,897 sources ($72.6$\%) possess astrometric orbital solutions, compared with 19,656 spectroscopic binaries ($6.5$\%), 59,064 eclipsing binaries ($19.7$\%), and 3,482 combined astrometric--spectroscopic solutions ($1.2$\%). Figure~\ref{fig:period1} shows the global distribution over the massive and intermediate-mass stars, while Figure~\ref{fig:period2} shows the repartition through different spectral types. Sources belonging to multiple systems can contribute more than once to the orbital-solution distributions when separate orbital solutions are available for the different components or subsystems.

The four solution types (Eclipsing, SB, Orbital, and AstroSpectro) trace different, complementary regions of the orbital-parameter space rather than distinct physical populations: eclipsing binaries favour short periods and near-edge-on inclinations; spectroscopic binaries are most sensitive to systems with large, well-sampled RV variations; astrometric solutions become increasingly important for wider systems whose photocentre motion \textsl{Gaia} can spatially resolve. This complementarity is what allows \textsl{Gaia} to bridge the gap between classical short-period spectroscopic binaries and wide, resolved visual binaries, extending homogeneous binary detection across a period range that ground-based surveys individually struggle to cover.

\begin{figure}[htbp]
    \centering
    \includegraphics[width=0.9\linewidth]{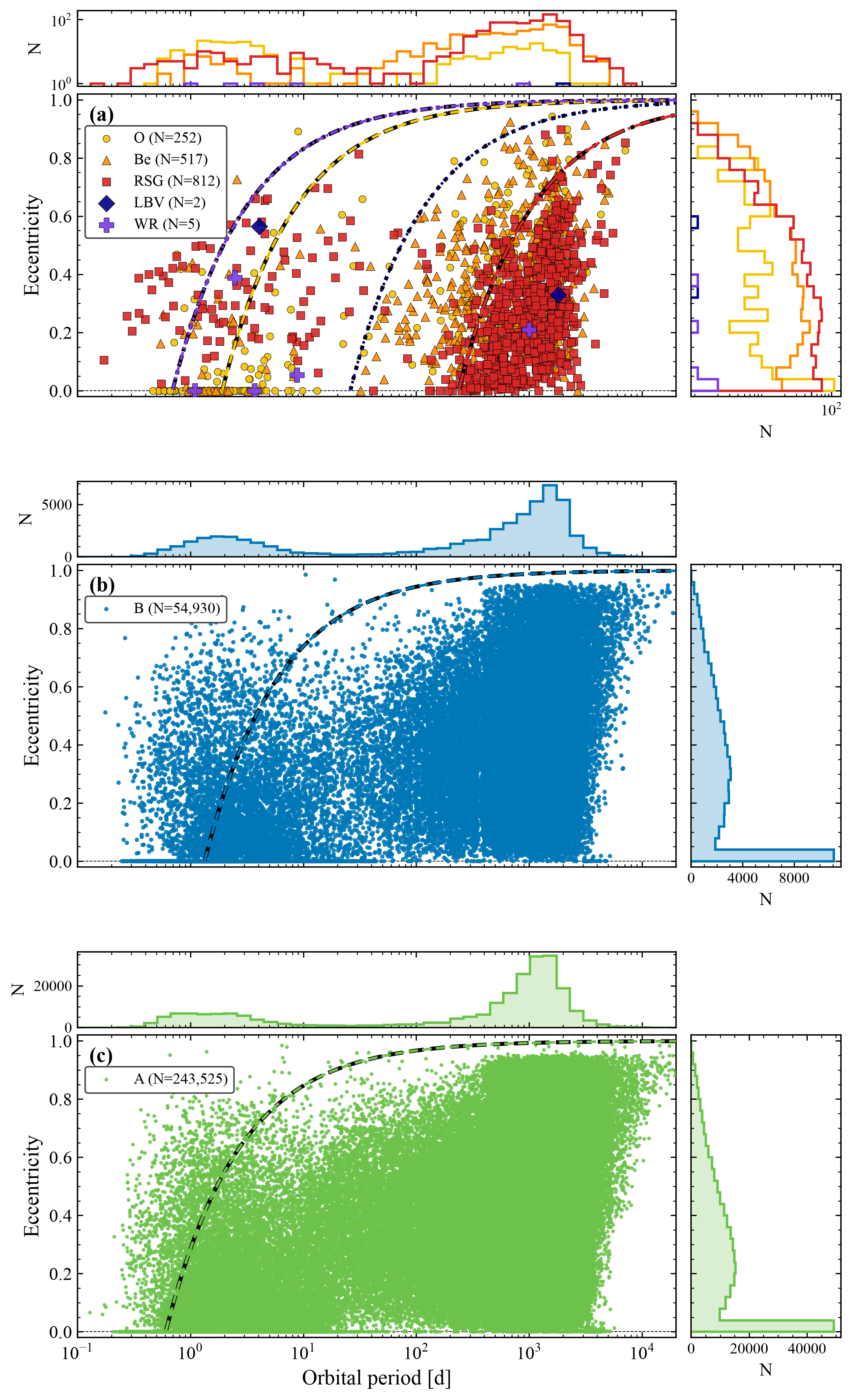}
    \caption{Period-eccentricity diagram of all the sources with an NSS solution. The colour-code indicates the spectral classification of the stars. The lines correspond to representative Roche-lobe-filling loci at periastron, calculated for representative stellar parameters. For a given eccentricity, systems with periods shorter than the corresponding curve would, under the adopted stellar parameters, have a primary that overfills its Roche lobe at periastron and would therefore be expected to undergo Roche-lobe overflow. }
    \label{fig:periodeccentricity}
\end{figure}

The period distributions also differ systematically between populations (Fig.~\ref{fig:period2}). The O-, B-, and A-type samples are dominated by orbital periods of the order of 1,000 days, indicating that \textsl{Gaia} efficiently recovers binaries among upper main-sequence stars in this regime. The RSG population instead shows a much larger contribution from combined astrometric–spectroscopic solutions, consistent with both the intrinsic variability of evolved cool stars and the larger physical separations required to accommodate their enormous radii.

The orbital-period distribution provides insight into the evolutionary history of these systems. Short-period binaries can undergo tidal synchronisation and Roche-lobe overflow while both components are still on the main sequence (Case A mass transfer), potentially producing stripped helium stars and rapidly rotating mass gainers such as Be stars. At longer periods, interaction may occur when the primary expands beyond the main sequence, while the widest systems are more likely to evolve largely independently. The curves in Fig.~\ref{fig:periodeccentricity} indicate the approximate conditions for Roche-lobe filling at periastron, based on Kepler's third law and the Eggleton approximation. They should be regarded as qualitative limits, since they depend on the adopted stellar radii, masses and mass ratios, and do not account fully for the time-dependent geometry of eccentric systems. In particular, OBA systems with periods shorter than approximately one day and a few RSG candidates with periods shorter than approximately ten days may be incompatible with detached configurations under the adopted stellar parameters. These solutions may reflect incorrect stellar classifications, uncertain orbital solutions or systems undergoing interaction, and therefore require individual validation before being interpreted as representative of the intrinsic period distribution. More generally, the observed distributions differ between spectral types: OBA systems extend to shorter periods and a broad range of eccentricities, whereas RSG systems are concentrated at longer periods and lower eccentricities. Be systems span a broad period range but are particularly prominent among short-period systems. The small numbers of WR and LBV systems prevent a meaningful statistical interpretation. These trends must be considered in the context of selection effects, detectability and the different evolutionary timescales of the stellar populations.

\subsection{Higher-order systems}
\label{sec:highorder}
\begin{figure}[htbp]
    \centering
    \includegraphics[width=0.9\linewidth,trim={0 0 0 0},clip]{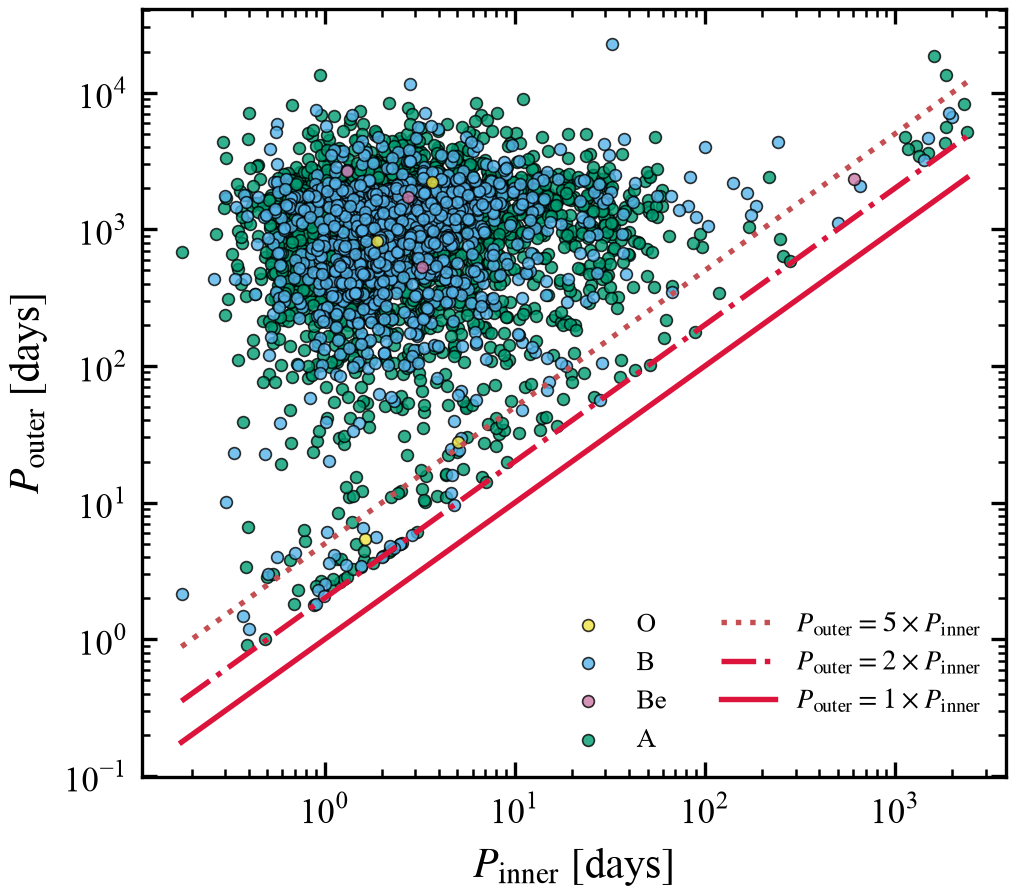}
    \caption{Inner-versus-outer period distributions. The colour code corresponds to different spectral classifications. We note that all the systems below $P_{\rm outer} = 5 \times P_{\rm inner}$ are not stable.}
    \label{fig:tripleperiodeccentricity}
\end{figure}

We search for hierarchical high-order systems among the NSS orbital solutions. Specifically, we use entries in the two \texttt{nss\_two\_body\_orbit} and in the \texttt{nss\_multiple\_orbit} tables. We identify systems either through multiple orbital entries associated with the same \texttt{source\_id} or through different periods found during the analysis process. We reject systems whose two orbital periods differ by less than a factor of two, retaining only pairs satisfying $P_{\rm outer} > 2 P_{\rm inner}$. We identify 3,735 hierarchical triple-or-higher-order systems. The confirmed sample is dominated by A-type (2,710) and B-type (1,011) primaries, with a much smaller population among O-type stars (4) and a single Be system that might be a spurious detection. No hierarchical triples were found among the WR, LBV, and only 9 in the RSG candidate subsamples. Because the underlying parent samples differ substantially in size across these spectral classes, these raw counts should not be read as a direct measure of the intrinsic triple fraction. 

As a first-order stability criterion, we require the outer orbital period to exceed five times the inner orbital period. This simplified threshold is used to identify candidate hierarchical systems and should not be interpreted as a complete dynamical stability criterion, which also depends on the orbital eccentricities, mass ratios, and mutual inclination \citep{Mardling2001,toonen2016,kummer2023}. The inner-versus-outer period distribution (Fig.~\ref{fig:tripleperiodeccentricity}) shows the bulk of the confirmed sample concentrated in a locus with inner periods of order 1–10 d and outer periods of several hundred to a few thousand days. This same locus coincides with the region where the LIA and NSS orbital solutions show the largest discrepancies, supporting the interpretation that unresolved triple systems in the LIA solutions are mostly responsible for much of this difference. The period-ratio distribution is strongly skewed toward large values, with a median $P_{\rm outer}/P_{\rm inner} = 375.4$ and a pronounced peak in the several-hundred range, indicating that most confirmed triples in our sample are dynamically well-separated hierarchies rather than marginally stable configurations. The eccentricity distributions of the inner and outer orbits differ markedly: inner orbits are strongly concentrated toward low eccentricities, with roughly 40\% of the sample below $e = 0.05$, while outer orbits follow a broader, roughly unimodal distribution peaking near $e = 0.25-0.40$, with comparatively few circular outer orbits. This contrast is qualitatively consistent with the expectation that short-period inner binaries are preferentially circularised by tidal dissipation on time scales much shorter than those governing the wider outer orbit, a pattern broadly consistent with previous studies of hierarchical multiple-star populations.

Looking at even wider orbits, \textsl{Gaia} DR4 provides the first attempt of fitting of astrometric parameters for two resolved stars. In principle, this involves fitting a common parallax to a resolved pair while the components have their own proper motion. Since the orbital periods of resolved binaries are much longer than the timespan of the observations, the relative motion of resolved binaries across \textsl{Gaia} DR4 are mostly expected to be either linear or fixed in time. However, binaries that are spatially close to each other will exhibit signs of curvature in their astrometric motion. While this is far from enough to fit orbital parameters such as the period, eccentricity and mass-ratio, their motion can be parameterised by single star models with the addition of a time-dependent acceleration and jerk motion. However, unresolved binaries also exhibit significant acceleration and jerk terms, making it challenging to discern if the measured acceleration and/or jerk arises from the resolved pair. An attempt is made to distinguish between ``resolved'' and ``unresolved'' binaries through the labels \texttt{ResolvedPairAcceleration} and \texttt{DiverseAcceleration} respectively (and the appropriate counterparts for jerk solutions). The reader is referred to \citet{DR4-DPACP-299} for more details on the nomenclature and mathematics of these models. The distribution of solutions for the cleaned sample of massive stars in the \texttt{nss\_resolved\_pair} table is found in Table~\ref{tab:resolved_stats}.

\begin{table*}[]
\caption{Distribution of solutions of massive stars in the \texttt{nss\_resolved\_pair} and \texttt{nss\_resolved\_pair\_supp} tables where the primary is a massive or intermediate-mass star.}
\label{tab:resolved_stats}
\begin{tabular}{lrl}
\hline
Solution             & Number of  & Comment   \\ 
type                 & solutions  &           \\
\hline
ResolvedPairFixed        & 203,193             & Constant relative motion in time                             \\
ResolvedPairLinear       & 28,405              & Linear relative motion in time                               \\
ResolvedPairAcceleration & 29                  & Acceleration from a candidate resolved binary                \\
DiverseAcceleration      & 23,556              & Acceleration from one or more unresolved components          \\
ResolvedPairJerk         & 20                  & Acceleration and jerk from a candidate resolved binary       \\
DiverseJerk              & 21,855              & Acceleration and jerk from one or more unresolved components \\ \hline
\end{tabular}
\end{table*}

While there are only a handful of acceleration and jerk solutions thought to be part of a resolved binary, the number of unresolved binaries that are potentially triple and quadruple systems are $\sim$45,000. While some of these systems are potentially part of the \texttt{nss\_two\_body\_orbit} and \texttt{nss\_multiple\_orbit} tables, the large majority of them do not have any orbital parameter fit. These candidates are definitely worth performing system-by-system analyses by combining the astrometric data from \textsl{Gaia}~DR4 with other ground- and space-based data. Figure~\ref{fig:Resolved} shows examples of these resolved and unresolved pairs.

\section{Validation}
\label{sec:validation}

\subsection{Gaia DR4 RVs of hot stars}
\label{subsec:RV_BSG}

\textsl{Gaia} DR4 RVs can be problematic for hot stars because the RVS range contains the \ion{Ca}{ii} triplet, which lies close to the hydrogen Paschen lines. In these stars the blending can introduce systematic offsets when an inappropriate template is used. Although a nearly constant template-induced offset may leave the relative epoch-to-epoch variations useful, this cannot be assumed for every source, since changes in line profiles, emission, and blended spectral features can also affect the measured RVs. \textsl{Gaia}~DR4 includes a dedicated treatment for hot stars \citep{DR3-DPACP-151,DR4-DPACP-240}. However, The RV validity criteria are based on the effective temperature of the synthetic RV template (\texttt{rv\_template\_teff}), not the astrophysical effective temperature. Measurements are flagged as invalid for template temperatures above 14,500~K when $G_{\rm RVS} \leq 12$~mag, or above 8,500~K when $G_{\rm RVS} > 12$ mag (see Sect.~\ref{sucsec:rvrobust}). This flag is generally applied to epoch RVs, except for some single-lined epochs of sources treated as assumed SB2 systems \citep{DR4-DPACP-240}.

\begin{figure}
  \centering
  \includegraphics[width=0.9\linewidth,trim={0 0 0 0},clip]{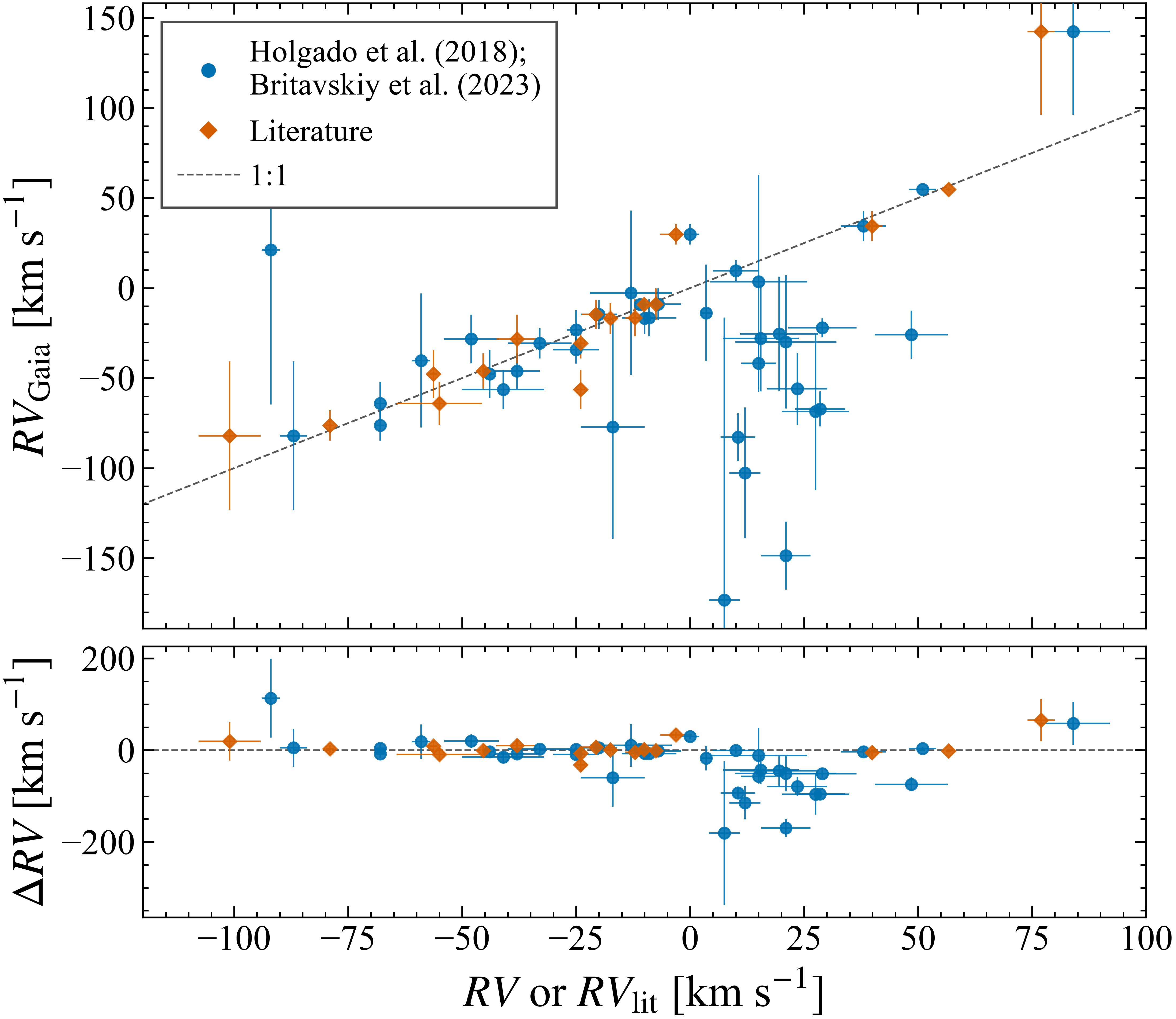}
  \caption{\textsl{Gaia} DR4 RVs compared with those of \citet{Holgado2018}, and \citet{Britavskiy2023} (blue circles) and with literature values (orange diamonds) for the O stars. The dashed lines show the one-to-one relation (top) and zero difference (bottom). Stars deviating by more than $3\sigma$ are labelled. All \textsl{Gaia} RVs shown are flagged as invalid.}
  \label{fig:Ostars}
\end{figure}

To test whether these invalid RVs can be useful, we compared the source RVs (\texttt{radial\_velocity\_single}, not the epoch RVs) with the RVs of \citet{Holgado2018}, \citet{Britavskiy2023} and with literature values for the O stars of our sample (Fig.~\ref{fig:Ostars}). \textsl{Gaia} DR4 provides an RV (\texttt{radial\_velocity\_single}) for only 39 of the 126 stars, and none has a systemic RV. For the 17 stars in common with the literature values, the agreement is good: the median difference is $+0.7$~km\,s$^{-1}$ with a robust dispersion of 9.2~km\,s$^{-1}$. The comparison with \citet{Holgado2018} and \citet{Britavskiy2023} (39 stars) is less favourable, with a median difference of $-8.1$~km\,s$^{-1}$ and a robust dispersion of 27.3~km\,s$^{-1}$. Most stars with $RV\lesssim10$~km\,s$^{-1}$ follow the one-to-one relation within the uncertainties, over a range from about $-100$ to $+140$~km\,s$^{-1}$. In contrast, a group of stars with $10\lesssim RV\lesssim50$~km\,s$^{-1}$ in \citet{Britavskiy2023} (e.g. HD~13268 and HD~93521) have \textsl{Gaia} RVs lower by 50 to 180~km\,s$^{-1}$, often with large uncertainties, and dominate the dispersion. We did not investigate the origin of these differences, which may include binarity, rapid rotation, or template mismatch. The invalid \textsl{Gaia} RVs are thus consistent with independent measurements for a majority of the stars, but individual absolute values should be treated with caution.

The comparison with independent measurements must also be interpreted in terms of the RV template parameters. As discussed by \citet{DR3-DPACP-151}, \texttt{rv\_template\_teff} records the effective temperature of the synthetic template selected for the RV determination and is not intended to represent the astrophysical effective temperature of the source. A source classified as O-type by its astrophysical parameters may therefore have been processed with a substantially cooler template. In such cases, the absence of a hot-template validity flag does not establish that the absolute RV is reliable. We consequently distinguish the validity flag from the physical reliability of the measurement and examine the template parameters, astrophysical temperatures, and spectral properties when interpreting individual hot-star systems.

\subsection{Individual class of objects}
\subsubsection{Orbital period of the LBV HR~Car}
The LBV in Fig.~\ref{fig:periodeccentricity} with a long period is HR~Car. A decade ago, HR~Car (\textsl{Gaia}~DR4~5255045082580350080) was suspected to be a binary system with a wide orbit, with an orbital period of 2,330 days, an eccentricity of $e \sim 0.11$ and an inclination of $i = 119$~deg \citep{boffin2016,mehner2021}. The NSS astrometric solution confirms the binarity of that LBV star and provides us with a period of about $1,809 \pm 89$ days (i.e., $4.95 \pm 0.24$ yr), an eccentricity equal to $0.33 \pm 0.10$, and an inclination of $68.0 \pm 3.2$ degrees. The \textsl{Gaia}~DR4 RVs of HR Car are flagged as invalid mainly due to the presence of emission lines in the spectra.

\begin{figure}[htbp]
    \centering
    \includegraphics[width=0.9\linewidth]{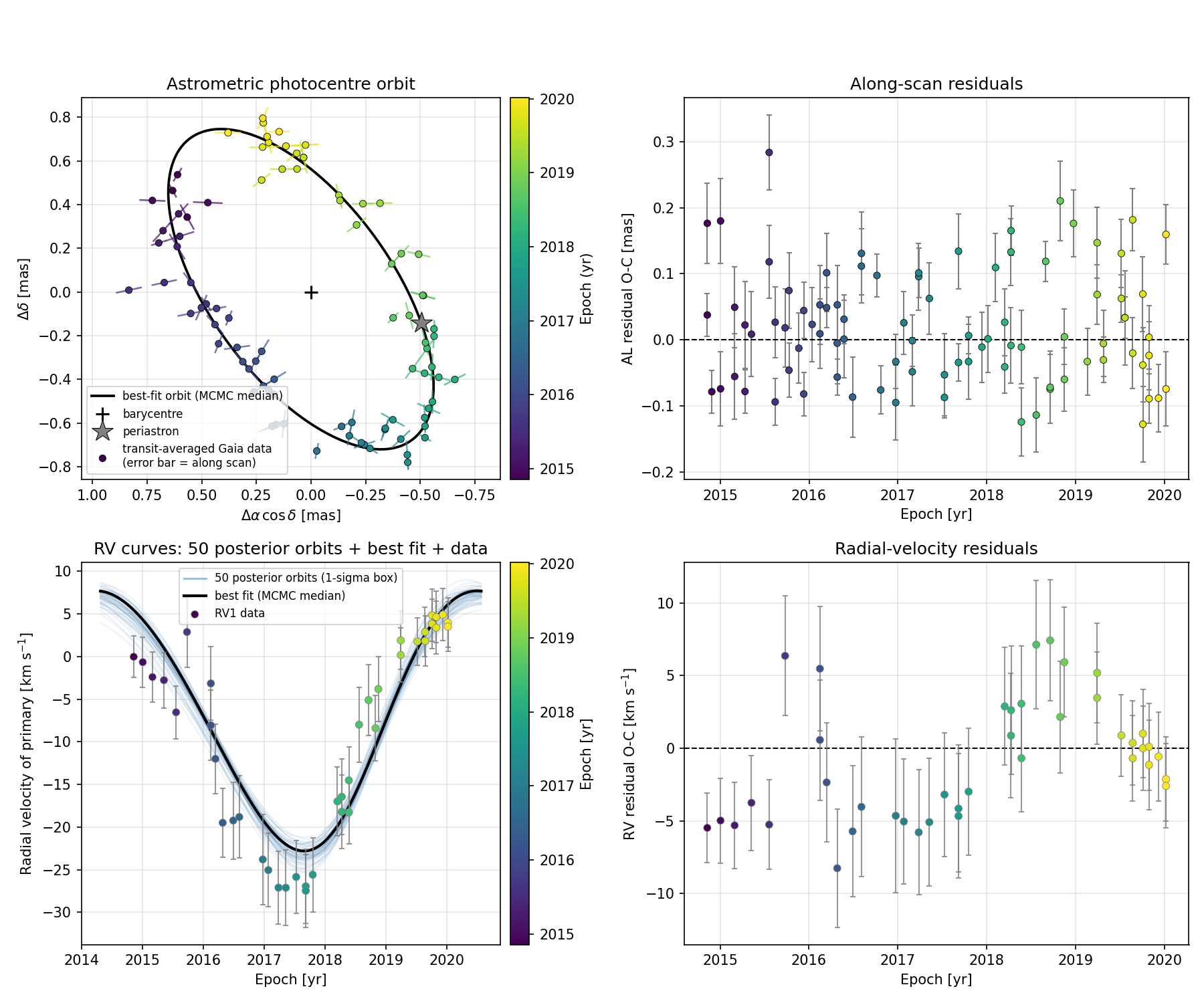}
    \caption{Astrometric orbit and RV curve fits of the \textsl{Gaia} DR4 of HR~Car, computed with the $6.72_{-0.14}^{+0.10}$~yr orbital period.}
    \label{fig:HRCar}
\end{figure}

We have retrieved the epoch spectroscopic and astrometric data, and fitted them together. The RVs were determined using a cross-correlation function based on the method developed by \citet{zucker2003}, over the full wavelength range of the RVS spectra. We use the first spectrum of the time series as template, so in the relative frame. The combined fit is shown in Fig.~\ref{fig:HRCar}. The errors were computed using MCMC. Our independent fit yields a period of $2,454_{-50}^{+36}$ days (i.e., $6.72_{-0.14}^{+0.10}$~yr), an eccentricity of $e=0.19 \pm 0.02$, and an inclination of $i = 61 \pm 2$~deg. The RV semi-amplitude of the primary is $K_1 = 13.1 \pm 0.4$~km~s$^{-1}$, providing a binary mass function $f(M) = 0.54 \pm 0.06~M_{\odot}$. However, the available observations and the long orbital time scale (longer than the 66 months cover by the DR4) may limit the uniqueness of the solution.

The availability of \textsl{Gaia} epoch astrometry and spectroscopy offers an opportunity to improve the orbital solution beyond the catalogue parameters. This example demonstrates that some NSS astrometric solutions might be incorrect and that additional observations and/or further analysis are required. More broadly, it illustrates that NSS astrometric solutions should not be regarded as definitive without further scrutiny and independent validation. In the present work, the epoch RVs are independently extracted through cross-correlation and combined with the astrometric information. This approach is particularly valuable for HR~Car because the long orbital period is comparable to the timescale over which \textsl{Gaia} has accumulated observations. Additional considerations for this object are detailed in Appendix~\ref{App:HRCar}. 

\subsubsection{The Wolf-Rayet binaries detected in \textsl{Gaia}~DR4}
Two WR stars are reported by the DR4 as spectroscopic binaries with one component visible. The first one is WR~153 (\textsl{Gaia}~DR4~2006219978921880192) and the other is Hen~3-759 (\textsl{Gaia}~DR4~6057485951491749248). WR~153 is a quadruple system \citep{Demers2002}, consisting of a close WN6o$+$O3–6 pair and a second B0~I$+$B1~V–III pair. The WR+O binary has a well-established orbital period of 6.6887~d and a nearly circular orbit, while the second pair has a period of about 3.47 d. More recently, \citet{akos2025} modelled 2015–2020 photometry together with RVs and obtained $P = 6.6888$~d, confirming the eclipsing nature, although their derived inclination differs from earlier estimates. \textsl{Gaia} however provides us with a different spectroscopic orbital period of 8.8 days, and an eccentricity of 0.05. The spectroscopic orbital pipeline is however not intended to treat multiple stars with more than 3 objects. In any case, a large amplitude is detected by the pipeline and the time series merits further scrutiny. An alternative detailed analysis is given in Appendix~\ref{App:WR153} where we naturally find the 3.47-d period corresponding to the B-type binary. This is not surprising since the WN and the O components of the A pair should be less easily detectable in the RVS domain compared to the B supergiant.

Hen 3-759 is a particularly interesting object because it was originally catalogued as a Wolf–Rayet star by \citet{roberts62}, but subsequent spectroscopy \citep{crowther09} demonstrated that this classification was incorrect, and provide the star a classification of O2I(f). Up to now, there is no convincing published orbital period or established binary solution for Hen 3-759. On the other side, \textsl{Gaia} detects a spectroscopic orbit with a period of 2.5 days and a 0.39 eccentricity, which is high for such a tight system.

In addition, two WRs are classified eclipsing binaries: WR20a, and Gaia~DR4~5334907594276987904. While nothing is known about the latter from the literature, WR~20a is a massive WR binary with a short-period ($P_{\rm orb}=3.686$~d) eclipsing system composed of two hydrogen-rich WN6ha stars. Its components have dynamical masses of approximately (83) and ($82,M_\odot$), making it an important benchmark for studies of the evolution of very massive stars \citep{Rauw2004, Bonanos2004, Rauw2005}. The orbital period of $P_{\rm orb}=3.6848$~d for WR~20a found by NSS is in agreement with that of the literature, as well as the inclination of the system $i=74.8 \pm 0.6^{\circ}$. 

Finally, WR~70 (\textsl{Gaia}~DR4~5882096598319863936) was classified as WC9$+$OB star with an orbital period that remains poorly constrained. RV variations suggest a time scale of roughly 1200 days \citep{niemela95} while an approximately 1030-day periodicity was also detected in the infrared dust emission, although the variations are not strictly periodic \citep{williams2013}. \textsl{Gaia} found an astrometric period of $998 \pm 37$ days, an eccentricity of $0.21 \pm 0.22$, and an inclination of $84 \pm 8$~deg. 

\subsubsection{The magnetic star HD~191612}
\label{HD191612}
\begin{figure}[htbp]
    \centering
    \includegraphics[width=0.9\linewidth]{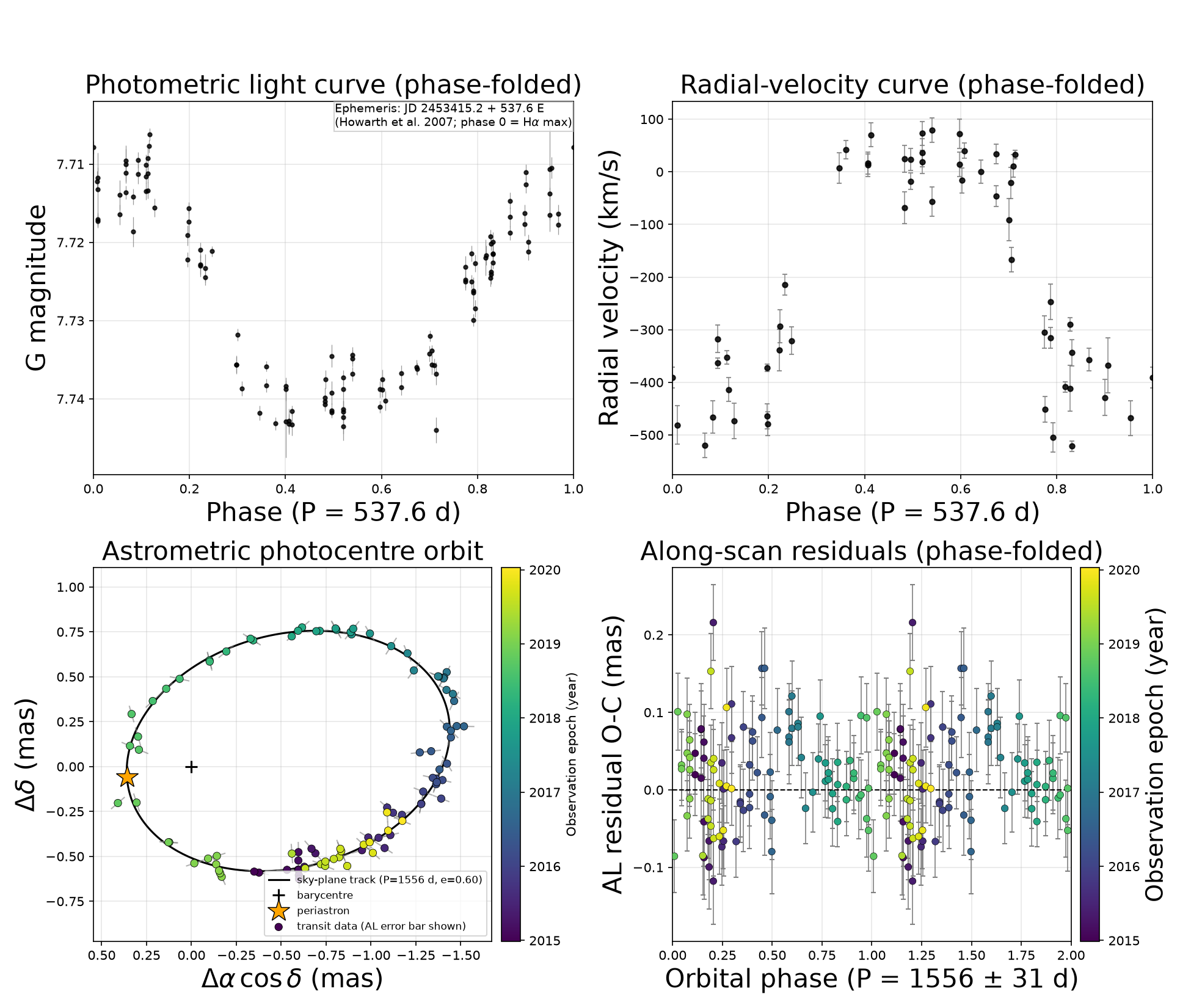}
    \caption{The magnetic star HD~191612 (\textsl{Gaia}~DR4~2059130368252069888) with in the top left panel, the $G$-band light curve phase-folded with a period of 537.6~days; top right panel, the RVs phase-folded with a period of 537.6~days; the bottom left panel, the astrometric orbit phase-folded with the \textsl{Gaia}~DR4 period of $1556 \pm 31$~days; and in the bottom right panel, the residuals of the astrometric fit.}
    \label{fig:HD191612}
\end{figure}

HD~191612 (\textsl{Gaia}~DR4~2059130368252069888) is a massive Galactic Of?p star, considered as a prototypical example of a magnetic O star \citep{wade2011}. Spectro-polarimetric observations revealed an organized, approximately dipolar magnetic field with a polar strength of about $2.45 \pm 0.40$~kG, inclined relative to the rotation axis. The magnetic field, H$\alpha$ emission, photometry and UV wind diagnostics vary coherently over the same period, providing strong evidence for an oblique magnetic rotator in which the magnetic field channels the stellar wind into a dynamical magnetosphere. The star is remarkably slow-rotating for an O star, exhibiting strong, recurrent spectroscopic and photometric variability with a period of 537.6~d, that was interpreted as its rotation period. The $G$ photometry (Fig.\,\ref{fig:HD191612}) presents a peak-to-peak variation of $\sim$0.03\,mag in good agreement with HIPPARCOS photometry. The period used for the plot is $P \, = \, 537.6$\,d. Phase zero corresponds to HJD~$=$~2,453,415.2, the same as reported by \citet{Howarth2007}. Although \textsl{Gaia} also recovers this period in the RV time series (Fig.\,\ref{fig:HD191612}), particular caution is required when interpreting the amplitude of the associated RV variations. 

The reported peak-to-peak variations of approximately 450--500~km~s$^{-1}$ are physically incompatible with the expected rotational modulation of such a slowly rotating star and would lead to implausibly large masses if interpreted as orbital motion. The reliability of the \textsl{Gaia} epoch RVs is therefore highly questionable for this star. A likely explanation is a mismatch between the observed spectrum and the adopted spectral template. Although this source is astrophysically classified as an O-type star, \texttt{ReDetermineApHotStars} assigned it a template with $T_{\rm eff} =$~6,500~K and a very low metallicity. The template temperature is therefore substantially lower than the astrophysical temperature expected for the source. Since the RV hot-template validity criterion is based on \texttt{rv\_template\_teff} rather than on the astrophysical temperature, this source was not flagged by the 14,500~K threshold (subsection~\ref{subsec:RV_BSG}). The absence of this flag should not be interpreted as evidence that the RVs are physically reliable. The strong apparent RV variations may instead be associated with the mismatch between the observed spectrum and the absorption-line template, potentially compounded by the emission-line behaviour described below. However, the interpretation here of the RV curve could be different. The strongly negative RVs correspond to the maximum brightness of the star whereas RVs close to zero correspond to the minimum brightness (quiescence). When this star is at its maximum brightness, it is known to exhibit marked emissions, particularly for the \ion{He}{i} and \ion{H}{i} lines. The latter emission-lines are usually in the red wings of the apparent absorption lines
\citep[see e.g.\ figure 2 of][]{Howarth2007}. According to these authors (see their footnote nr.6), the Paschen lines in the RVS domain are also exhibiting the phenomenon. The fact that RVs are measured with the same template for all epoch spectra, template that is further only exhibiting absorption lines, could easily explain the negatively shifted RVs as being generated by the effect of the presence of the emission lines. In DR4, this object did not enter the final {\tt{SB1}} class and thus has been duly considered as a fake
{\tt{SB1}}. Moreover, \textsl{Gaia}~DR4 also allows the detection of an orbital period of $1556 \pm 31$~days for HD~191612 in agreement with the proposed $\sim 1542$~d orbital period by \citet{wade2011}, making it an interesting system in which to disentangle rotation, magnetism and binarity (Fig.~\ref{fig:HD191612}).

\section{Discussion}
\label{sec:discussion}
\subsection{\textsl{Gaia} DR4 as a census of massive and intermediate-mass star multiplicity}

The \textsl{Gaia} DR4 data provide a substantial step forward in the characterisation of multiplicity among massive and intermediate-mass stars. The homogeneous Galactic sample assembled in this work contains nearly 7.27 million sources, including more than 1.63 million O-, B-, and A-type stars with robust RV measurements. The combination of RV, astrometric, photometric, and orbital information provides complementary ways of identifying multiple systems over a much larger sample than can be achieved through individual spectroscopic monitoring campaigns.

The large RV amplitudes observed among a significant fraction of the OBA population provide direct evidence for a substantial population of binary candidates. Amplitudes exceeding $100$ km s$^{-1}$ are found over a broad range of stellar masses and effective temperatures, with the most prominent high-amplitude population occurring below approximately $20\,M_\odot$. However, the robust peak-to-peak amplitude alone cannot provide a binary fraction, as intrinsic stellar variability, pulsations, wind variability, line-profile variations, and the sampling of the \textsl{Gaia} time series can all contribute to the measured RV scatter. The observed distributions should therefore be regarded as the combined outcome of the intrinsic binary population, the \textsl{Gaia} observing window, measurement uncertainties, and the NSS processing. A quantitative binary fraction will require the individual epoch measurements and a forward modelling of the detection efficiency.

\subsection{Complementarity of the \textsl{Gaia} NSS detection channels}

One of the main advantages of the NSS catalogue is that multiplicity is detected through several observational channels. Astrometric solutions represent the dominant class in our sample, while spectroscopic and eclipsing solutions provide complementary information. AstroSpectro solutions are comparatively rare but particularly valuable, as they combine the orbital motion measured on the sky with the radial motion along the line of sight. These solution types do not represent separate physical populations, but preferentially probe different regions of the same underlying binary population. Eclipsing systems favour high orbital inclinations and generally short periods, spectroscopic solutions require measurable RV variations over the \textsl{Gaia} observing baseline, while astrometric solutions extend the sensitivity towards wider systems through the motion of the photocentre.

The dominance of astrometric solutions therefore highlights the importance of \textsl{Gaia} for extending multiplicity studies beyond the short-period regime traditionally accessible to spectroscopic or photometric surveys. The sensitivity of the different detection channels also depends on stellar properties, particularly stellar radius, luminosity ratio, and intrinsic variability. This is especially relevant for evolved stars, whose extended and variable atmospheres can make the spectroscopic characterisation of orbital motion more challenging.

\subsection{Orbital distributions and binary evolution}

The orbital-period distributions (Fig.~\ref{fig:periodeccentricity}) provide empirical insight into the evolutionary pathways of massive and intermediate-mass binaries. The O-, B-, and A-type populations are predominantly characterised by intermediate orbital periods, whereas RSG candidates show a comparatively larger contribution at longer periods. This difference may partly reflect the evolutionary expansion of massive stars: close binaries may undergo tidal evolution and mass transfer during the main sequence, while wider systems can remain detached until later evolutionary stages. The period--eccentricity distribution provides a complementary perspective, with tidal circularisation expected to be most efficient in short-period systems. Systems near or apparently below the adopted Roche-lobe-filling limits are particularly noteworthy. Very short periods among O-type stars may indicate compact stripped objects or hot subdwarfs rather than ordinary massive main-sequence stars, while periods below approximately ten days are difficult to reconcile with the large radii expected for genuine RSGs. These systems therefore require independent validation of their spectral classifications and orbital parameters before being considered part of the intrinsic short-period binary population.

An additional perspective is provided by the relation between orbital period and primary RV semi-amplitude ($K_1$; Fig.~\ref{fig:PvsK1}). For SB1 systems, these quantities define the spectroscopic mass function,
\begin{equation}
f(M) =
\frac{P_{\rm orb}K_1^3}{2\pi G}(1-e^2)^{3/2}
=
\frac{M_2^3\sin^3 i}{(M_1+M_2)^2},
\end{equation}
which depends on the component masses and orbital inclination. The diagonal lines in Fig.~\ref{fig:PvsK1} represent constant mass-function values for circular orbits, for which $K_1\propto P_{\rm orb}^{-1/3}$. The observed dispersion consequently reflects differences in companion masses, mass ratios, orbital inclinations, and eccentricities; a low $K_1$ does not necessarily imply a low-mass companion.

The O-type population extends towards relatively short periods and large semi-amplitudes, consistent with close massive binaries that may undergo substantial tidal interaction and subsequent mass transfer. Depending on their initial mass ratios and orbital separations, these systems may evolve through mass transfer, mass-ratio reversal, the formation of stripped helium stars, or mergers. The B- and A-type populations span broader ranges of periods and semi-amplitudes, potentially reflecting a mixture of relatively unevolved binaries and systems that have already experienced binary interaction. Mass transfer may, in particular, produce rejuvenated mass gainers and rapidly rotating stars, providing a possible evolutionary connection with Be stars. However, the small number of Be SB1 systems does not permit a meaningful statistical assessment. The three WR + LBV systems also occupy relatively short periods and exhibit substantial semi-amplitudes, although their small number prevents population-level conclusions.

The comparison between O-type stars and RSG candidates is particularly interesting from an evolutionary perspective. RSG candidates are predominantly concentrated towards longer periods and comparatively moderate or low semi-amplitudes, although a more dispersed population is also present at shorter periods. As massive stars evolve away from the main sequence, their radii increase substantially, reducing the range of orbital separations for which binaries can remain detached. Initially detached systems may consequently undergo Roche-lobe overflow during post-main-sequence expansion, potentially leading to envelope stripping, a common-envelope phase, or a merger. The observed distribution may therefore reflect the evolutionary transformation or removal of close binaries before or during the RSG phase. Nevertheless, the large convective envelopes and atmospheric variability of RSGs can complicate the identification of orbital RV variations. The differences between O-type stars and RSG candidates should therefore be interpreted as the possible combined outcome of binary evolution and observational selection, rather than as direct evidence for the intrinsic absence of close RSG binaries.

The availability of primary masses for a large fraction of the NSS population further enhances its scientific potential. Combining masses, orbital periods, eccentricities, and RV information enables comparisons with binary-population-synthesis predictions, providing constraints on tidal circularisation, mass-ratio distributions, Roche-lobe overflow, and binary-interaction channels. Together, the period--eccentricity and period--semi-amplitude distributions offer an observational basis for investigating the evolution of systems with primary masses above $8\,M_\odot$, including pathways towards stripped stars, rapidly rotating mass gainers, mergers, and compact-object binary progenitors.
```

\section{Conclusions}
\label{sec:conclusion}

Using \textsl{Gaia}~DR4, we have assembled a homogeneous, multi-technique catalogue of nearly 7.27 million massive and intermediate-mass star candidates across the Milky Way, including O-, B-, and A-type stars, Be stars, WR stars, LBV candidates, and RSG candidates. The sample contains 1.63 million OBA stars with robust RV amplitudes and 300,099 NSS orbital-solution entries. We also identify 3,735 candidate hierarchical triple or higher-order systems. These results demonstrate the potential of \textsl{Gaia}~DR4 to investigate stellar multiplicity across a broad range of orbital regimes and evolutionary stages.

The current data products nevertheless have important limitations. In particular, the reliability of RV measurements for astrophysically hot stars cannot be assessed from the RV template-temperature validity criterion alone, as template mismatch, the limited $G_{\rm RVS}$ wavelength range, and emission-line features may affect individual measurements. The observed numbers and proportions of orbital solutions must therefore be interpreted in the context of the relevant selection effects and detection efficiencies, rather than as direct measures of intrinsic multiplicity fractions. Further validation is needed before the catalogue can be considered a complete census. Nevertheless, its scale, homogeneity, and multi-technique sensitivity provide an important empirical basis for future studies of binary evolution and population synthesis among massive and intermediate-mass stars.

\begin{acknowledgements}
This work presents results from the European Space Agency (ESA) space mission {\it Gaia}. {\it Gaia} data are processed by the {\it Gaia} Data Processing and Analysis Consortium (DPAC), funded by national institutions participating in the {\it Gaia} Multilateral Agreement (MLA). Information on the mission, archive, and data acknowledgements is available at \url{https://www.cosmos.esa.int/gaia}, \url{https://archives.esac.esa.int/gaia}, and \url{https://gea.esac.esa.int/archive/documentation/GDR4/Miscellaneous/sec_acknowl}. The detailed list of mission and data-processing acknowledgements is provided in \citet{DR4-DPACP-297}; guidance on acknowledging {\it Gaia} data is available at \url{https://www.cosmos.esa.int/web/gaia-users/credits}.

The {\it Gaia} mission and data processing have received financial support from the Belgian Federal Science Policy Office (BELSPO) through the ESA PRODEX Programme under contract numbers 4000150963, 4000150965, 4000150989, and 4000151081. EG acknowledges the Fonds de la Recherche Scientifique (FNRS). A.L. acknowledges partial funding from BELSPO through the Policy for Science Programme, contract No. P4S/251/\textsl{Gaia}-BRASS. K.D. is supported by the FRS-F.N.R.S. (Belgium) Projet de Recherches grant T.0115.23 and an Action de Recherche Concertée from the Université Libre de Bruxelles.
\end{acknowledgements}

\bibliographystyle{aa}
\bibliography{RLOF}

\clearpage
\onecolumn
\section*{Full author list and affiliations}

\begingroup
   \small
  \def\author#1{\noindent #1\par\vspace{1.2em}}
  
  \newcounter{fullinst}
  \def\institute#1{%
    \setcounter{fullinst}{0}%
    \def\and{\par\refstepcounter{fullinst}\noindent$^{\arabic{fullinst}}$~}%
    \refstepcounter{fullinst}\noindent$^{\arabic{fullinst}}$~#1\par
  }
  
  \def\and{, }
  \def\inst#1{$^{#1}$}
  
  \author{
{\it Gaia} Collaboration
\and L.~Mahy\orcit{0000-0003-0688-7987}\inst{\ref{inst:0001}}
\and E.~Gosset\inst{\ref{inst:0002}}
\and A.~Lobel\orcit{0000-0001-5030-019X}\inst{\ref{inst:0001}}
\and K.~Dsilva\orcit{0000-0002-1476-9772}\inst{\ref{inst:0004},\ref{inst:0005}}
\and Y.~Damerdji\orcit{0000-0002-3107-4024}\inst{\ref{inst:0006},\ref{inst:0002},\ref{inst:0008}}
\and Y.~Fr\'{e}mat\orcit{0000-0002-4645-6017}\inst{\ref{inst:0001}}
\and L.~Delchambre\orcit{0000-0003-2559-408X}\inst{\ref{inst:0002}}
\and B.~Holl\orcit{0000-0001-6220-3266}\inst{\ref{inst:0011},\ref{inst:0012}}
\and T.~Mazeh\orcit{0000-0002-3569-3391}\inst{\ref{inst:0013}}
\and A.G.A.~Brown\orcit{0000-0002-7419-9679}\inst{\ref{inst:0014}}
\and A.~Vallenari\orcit{0000-0003-0014-519X}\inst{\ref{inst:0015}}
\and J.~Sahlmann\orcit{0000-0001-9525-3673}\inst{\ref{inst:0016}}
\and J.H.J.~de Bruijne\orcit{0000-0001-6459-8599}\inst{\ref{inst:0017}}
\and T.~Prusti\orcit{0000-0003-3120-7867}\inst{\ref{inst:0018},\ref{inst:0017}}
\and F.~Arenou\orcit{0000-0003-2837-3899}\inst{\ref{inst:0020},\ref{inst:0021}}
\and C.~Babusiaux\orcit{0000-0002-7631-348X}\inst{\ref{inst:0022}}
\and J.~Bakker\inst{\ref{inst:0016}}
\and A.~Barbier\orcit{0009-0004-0983-931X}\inst{\ref{inst:0024}}
\and M.~Biermann\orcit{0000-0002-5791-9056}\inst{\ref{inst:0025}}
\and O.L.~Creevey\orcit{0000-0003-1853-6631}\inst{\ref{inst:0026}}
\and C.~Ducourant\orcit{0000-0003-4843-8979}\inst{\ref{inst:0027}}
\and D.W.~Evans\orcit{0000-0002-6685-5998}\inst{\ref{inst:0028}}
\and L.~Eyer\orcit{0000-0002-0182-8040}\inst{\ref{inst:0011}}
\and C.~Jordi\orcit{0000-0001-5495-9602}\inst{\ref{inst:0030},\ref{inst:0031},\ref{inst:0032}}
\and S.A.~Klioner\orcit{0000-0003-4682-7831}\inst{\ref{inst:0033}}
\and U.~Lammers\orcit{0000-0001-8309-3801}\inst{\ref{inst:0016}}
\and L.~Lindegren\orcit{0000-0002-5443-3026}\inst{\ref{inst:0035}}
\and X.~Luri\orcit{0000-0001-5428-9397}\inst{\ref{inst:0030},\ref{inst:0037},\ref{inst:0031}}
\and F.~Mignard\orcit{0000-0002-9525-6505}\inst{\ref{inst:0026}}
\and S.~Randich\orcit{0000-0003-2438-0899}\inst{\ref{inst:0040}}
\and P.~Sartoretti\orcit{0000-0002-6574-7565}\inst{\ref{inst:0020},\ref{inst:0021}}
\and R.~Smiljanic\orcit{0000-0003-0942-7855}\inst{\ref{inst:0043}}
\and P.~Tanga\orcit{0000-0002-2718-997X}\inst{\ref{inst:0026},\ref{inst:0040}}
\and D.~Teyssier\orcit{0000-0002-6261-5292}\inst{\ref{inst:0016},\ref{inst:0047}}
\and N.A.~Walton\orcit{0000-0003-3983-8778}\inst{\ref{inst:0028}}
\and C.~Aerts\orcit{0000-0003-1822-7126}\inst{\ref{inst:0049},\ref{inst:0050},\ref{inst:0051}}
\and C.A.L.~Bailer-Jones\inst{\ref{inst:0051}}
\and U.~Bastian\orcit{0000-0002-8667-1715}\inst{\ref{inst:0025}}
\and M.~Cropper\orcit{0000-0003-4571-9468}\inst{\ref{inst:0054}}
\and R.~Drimmel\orcit{0000-0002-1777-5502}\inst{\ref{inst:0055}}
\and A.~Hutton\inst{\ref{inst:0016}}
\and F.~Jansen\inst{\ref{inst:0057}}
\and D.~Katz\orcit{0000-0001-7986-3164}\inst{\ref{inst:0021}}
\and M.G.~Lattanzi\orcit{0000-0003-0429-7748}\inst{\ref{inst:0055},\ref{inst:0060}}
\and C.~Nicolas\inst{\ref{inst:0024}}
\and C.~Soubiran\orcit{0000-0003-3304-8134}\inst{\ref{inst:0027}}
\and F.~Th\'{e}venin\orcit{0000-0002-5032-2476}\inst{\ref{inst:0026}}
\and F.~van Leeuwen\orcit{0000-0003-1781-4441}\inst{\ref{inst:0028}}
\and R.~Andrae\orcit{0000-0001-8006-6365}\inst{\ref{inst:0051},\ref{inst:0066}}
\and M.~Audard\orcit{0000-0003-4721-034X}\inst{\ref{inst:0011}}
\and R.~Blomme\orcit{0000-0002-2526-346X}\inst{\ref{inst:0001}}
\and J.~Casta\~{n}eda\orcit{0000-0001-7820-946X}\inst{\ref{inst:0069},\ref{inst:0030},\ref{inst:0031}}
\and F.~De Angeli\orcit{0000-0003-1879-0488}\inst{\ref{inst:0028}}
\and C.~Fabricius\orcit{0000-0003-2639-1372}\inst{\ref{inst:0031},\ref{inst:0030},\ref{inst:0037}}
\and M.~Fouesneau\orcit{0000-0001-9256-5516}\inst{\ref{inst:0051}}
\and L.~Galluccio\orcit{0000-0002-8541-0476}\inst{\ref{inst:0026},\ref{inst:0078}}
\and A.~Guerrier\orcit{0009-0009-8218-5670}\inst{\ref{inst:0024}}
\and U.~Heiter\orcit{0000-0001-6825-1066}\inst{\ref{inst:0080}}
\and E.~Masana\orcit{0000-0002-4819-329X}\inst{\ref{inst:0031},\ref{inst:0030},\ref{inst:0037}}
\and R.~Messineo\inst{\ref{inst:0084}}
\and K.~Nienartowicz\orcit{0000-0001-5415-0547}\inst{\ref{inst:0085},\ref{inst:0012}}
\and F.~Pailler\orcit{0000-0002-4834-481X}\inst{\ref{inst:0024}}
\and P.~Panuzzo\orcit{0000-0002-0016-8271}\inst{\ref{inst:0020},\ref{inst:0021}}
\and W.~Roux\orcit{0000-0002-7816-1950}\inst{\ref{inst:0024}}
\and G.M.~Seabroke\orcit{0000-0003-4072-9536}\inst{\ref{inst:0054}}
\and R.~Sordo\orcit{0000-0003-4979-0659}\inst{\ref{inst:0015}}
\and G.~Gracia-Abril\orcit{0009-0002-3537-2982}\inst{\ref{inst:0093},\ref{inst:0025}}
\and A.~Mora\inst{\ref{inst:0047}}
\and J.~Portell\orcit{0000-0002-8886-8925}\inst{\ref{inst:0069},\ref{inst:0030},\ref{inst:0031}}
\and M.~Altmann\orcit{0000-0002-0530-0913}\inst{\ref{inst:0025},\ref{inst:0100}}
\and K.~Benson\inst{\ref{inst:0054}}
\and J.~Berthier\orcit{0000-0003-1846-6485}\inst{\ref{inst:0100}}
\and P.W.~Burgess\orcit{0009-0002-6668-4559}\inst{\ref{inst:0028}}
\and D.~Busonero\orcit{0000-0002-3903-7076}\inst{\ref{inst:0055}}
\and G.~Busso\orcit{0000-0003-0937-9849}\inst{\ref{inst:0028}}
\and H.~C\'{a}novas\orcit{0000-0001-7668-8022}\inst{\ref{inst:0047}}
\and J.M.~Carrasco\orcit{0000-0002-3029-5853}\inst{\ref{inst:0037},\ref{inst:0030},\ref{inst:0031}}
\and B.~Carry\orcit{0000-0001-5242-3089}\inst{\ref{inst:0026}}
\and A.~Cellino\orcit{0000-0002-6645-334X}\inst{\ref{inst:0055}}
\and N.~Cheek\inst{\ref{inst:0112}}
\and G.~Clementini\orcit{0000-0001-9206-9723}\inst{\ref{inst:0113}}
\and M.~Davidson\orcit{0000-0001-9271-4411}\inst{\ref{inst:0114}}
\and P.~de Teodoro\inst{\ref{inst:0016}}
\and A.~Dell'Oro\orcit{0000-0003-1561-9685}\inst{\ref{inst:0040}}
\and E.~Fraile Garcia\orcit{0000-0001-7742-9663}\inst{\ref{inst:0117}}
\and D.~Garabato\orcit{0000-0002-7133-6623}\inst{\ref{inst:0118},\ref{inst:0119}}
\and P.~Garc\'{i}a-Lario\orcit{0000-0003-4039-8212}\inst{\ref{inst:0016}}
\and N.~Garralda Torres\inst{\ref{inst:0121}}
\and P.~Gavras\orcit{0000-0002-4383-4836}\inst{\ref{inst:0117}}
\and R.~Haigron\inst{\ref{inst:0020},\ref{inst:0021}}
\and N.C.~Hambly\orcit{0000-0002-9901-9064}\inst{\ref{inst:0114}}
\and D.L.~Harrison\orcit{0000-0001-8687-6588}\inst{\ref{inst:0028}}
\and D.~Hatzidimitriou\orcit{0000-0002-5415-0464}\inst{\ref{inst:0127}}
\and J.~Hern\'{a}ndez\orcit{0000-0002-0361-4994}\inst{\ref{inst:0016}}
\and S.T.~Hodgkin\orcit{0000-0002-5470-3962}\inst{\ref{inst:0028}}
\and S.~Jamal\orcit{0000-0002-3929-6668}\inst{\ref{inst:0051}}
\and G.~Jevardat de Fombelle\orcit{0000-0001-6166-8221}\inst{\ref{inst:0011}}
\and S.~Jordan\orcit{0000-0001-6316-6831}\inst{\ref{inst:0025}}
\and A.~Krone-Martins\orcit{0000-0002-2308-6623}\inst{\ref{inst:0133},\ref{inst:0134}}
\and A.C.~Lanzafame\orcit{0000-0002-2697-3607}\inst{\ref{inst:0135},\ref{inst:0136}}
\and W.~L\"{o}ffler\orcit{0009-0003-1319-5601}\inst{\ref{inst:0025}}
\and A.~Lorca\orcit{0000-0002-7985-250X}\inst{\ref{inst:0138}}
\and O.~Marchal\orcit{0000-0001-7461-8928}\inst{\ref{inst:0139}}
\and P.M.~Marrese\orcit{0000-0002-8162-3810}\inst{\ref{inst:0078},\ref{inst:0141}}
\and A.~Moitinho\orcit{0000-0003-0822-5995}\inst{\ref{inst:0142},\ref{inst:0143}}
\and P.~Montegriffo\orcit{0000-0001-5013-5948}\inst{\ref{inst:0113}}
\and K.~Muinonen\orcit{0000-0001-8058-2642}\inst{\ref{inst:0145},\ref{inst:0146}}
\and M.~Nu\~{n}ez Campos\inst{\ref{inst:0138}}
\and I.~Oreshina-Slezak\inst{\ref{inst:0026}}
\and P.~Osborne\orcit{0000-0003-4482-3538}\inst{\ref{inst:0028}}
\and E.~Pancino\orcit{0000-0003-0788-5879}\inst{\ref{inst:0040}}
\and T.~Pauwels\inst{\ref{inst:0001}}
\and A.~Recio-Blanco\orcit{0000-0002-6550-7377}\inst{\ref{inst:0026}}
\and M.~Riello\orcit{0000-0002-3134-0935}\inst{\ref{inst:0028}}
\and A.C.~Robin\orcit{0000-0001-8654-9499}\inst{\ref{inst:0154}}
\and T.~Roegiers\orcit{0000-0002-1231-4440}\inst{\ref{inst:0155}}
\and L.M.~Sarro\orcit{0000-0002-5622-5191}\inst{\ref{inst:0156}}
\and C.~Siopis\orcit{0000-0002-6267-2924}\inst{\ref{inst:0004},\ref{inst:0005}}
\and M.~Smith\inst{\ref{inst:0054}}
\and A.~Sozzetti\orcit{0000-0002-7504-365X}\inst{\ref{inst:0055}}
\and E.~Utrilla\inst{\ref{inst:0161}}
\and K.~Weingrill\orcit{0000-0002-8163-2493}\inst{\ref{inst:0162}}
\and H.~Zhao\orcit{0000-0003-2645-6869}\inst{\ref{inst:0163}}
\and U.~Abbas\orcit{0000-0002-5076-766X}\inst{\ref{inst:0055}}
\and P.~\'{A}brah\'{a}m\orcit{0000-0001-6015-646X}\inst{\ref{inst:0165},\ref{inst:0166}}
\and A.~Abreu Aramburu\orcit{0000-0003-3959-0856}\inst{\ref{inst:0167}}
\and S.~Ahmed\orcit{0000-0001-8304-5586}\inst{\ref{inst:0028}}
\and V.S.~Akhmetov\orcit{0000-0001-8824-9385}\inst{\ref{inst:0055},\ref{inst:0170},\ref{inst:0171}}
\and B.~Alessi\orcit{0000-0003-3900-0254}\inst{\ref{inst:0142}}
\and D.~Almeida\orcit{0009-0007-7230-1434}\inst{\ref{inst:0142},\ref{inst:0143},\ref{inst:0175}}
\and G.~Altavilla\orcit{0000-0002-9934-1352}\inst{\ref{inst:0078},\ref{inst:0141}}
\and M.A.~\'{A}lvarez\orcit{0000-0002-6786-2620}\inst{\ref{inst:0118},\ref{inst:0119}}
\and R.I.~Anderson\orcit{0000-0001-8089-4419}\inst{\ref{inst:0180}}
\and E.~Anglada Varela\orcit{0000-0001-7563-0689}\inst{\ref{inst:0138}}
\and T.~Antoja\orcit{0000-0003-2595-5148}\inst{\ref{inst:0030},\ref{inst:0037},\ref{inst:0031}}
\and S.~Baig\orcit{0009-0004-8992-680X}\inst{\ref{inst:0185}}
\and D.~Baines\orcit{0000-0002-6923-3756}\inst{\ref{inst:0016}}
\and S.G.~Baker\orcit{0000-0002-6436-1257}\inst{\ref{inst:0054}}
\and L.~Balaguer-N\'{u}\~{n}ez\orcit{0000-0001-9789-7069}\inst{\ref{inst:0031},\ref{inst:0030},\ref{inst:0037}}
\and Z.~Balog\orcit{0000-0003-1748-2926}\inst{\ref{inst:0025}}
\and C.~Barache\inst{\ref{inst:0100}}
\and A.~Barbieri\orcit{0009-0004-8303-0076}\inst{\ref{inst:0193},\ref{inst:0015},\ref{inst:0011}}
\and M.A.~Barstow\orcit{0000-0002-7116-3259}\inst{\ref{inst:0196}}
\and S.~Bartolom\'{e}\orcit{0000-0002-6290-6030}\inst{\ref{inst:0069},\ref{inst:0030},\ref{inst:0031}}
\and D.~Bashi\orcit{0000-0002-9035-2645}\inst{\ref{inst:0200},\ref{inst:0201},\ref{inst:0028}}
\and J.-L.~Bassilana\inst{\ref{inst:0203}}
\and N.~Baudeau\orcit{0009-0002-9116-3296}\inst{\ref{inst:0204}}
\and U.~Becciani\orcit{0000-0002-4389-8688}\inst{\ref{inst:0135}}
\and M.~Bellazzini\orcit{0000-0001-8200-810X}\inst{\ref{inst:0113}}
\and W.~Beordo\orcit{0000-0002-5094-1306}\inst{\ref{inst:0055},\ref{inst:0208}}
\and M.~Bernet\orcit{0000-0001-7503-1010}\inst{\ref{inst:0030},\ref{inst:0037},\ref{inst:0031}}
\and C.~Bertolotto\inst{\ref{inst:0084}}
\and S.~Bertone\orcit{0000-0001-9885-8440}\inst{\ref{inst:0055},\ref{inst:0214}}
\and L.~Bianchi\orcit{0000-0002-7999-4372}\inst{\ref{inst:0215}}
\and A.~Binnenfeld\orcit{0000-0002-9319-3838}\inst{\ref{inst:0216}}
\and J.~Bland-Hawthorn\orcit{0000-0001-7516-4016}\inst{\ref{inst:0217}}
\and T.~Boch\orcit{0000-0001-5818-2781}\inst{\ref{inst:0139}}
\and C.~Boeche\inst{\ref{inst:0015}}
\and F.~Boix Duran\orcit{0009-0000-6092-1256}\inst{\ref{inst:0031},\ref{inst:0030},\ref{inst:0037}}
\and A.~Bombrun\inst{\ref{inst:0223}}
\and D.~Bossini\orcit{0000-0002-9480-8400}\inst{\ref{inst:0193},\ref{inst:0015}}
\and S.~Bouquillon\inst{\ref{inst:0100}}
\and J.~Braine\orcit{0000-0003-1740-1284}\inst{\ref{inst:0027}}
\and L.~Bramante\inst{\ref{inst:0084}}
\and E.~Breedt\orcit{0000-0001-6180-3438}\inst{\ref{inst:0028}}
\and N.~Brouillet\orcit{0000-0002-3274-7024}\inst{\ref{inst:0027}}
\and B.~Bucciarelli\orcit{0000-0002-5303-0268}\inst{\ref{inst:0055},\ref{inst:0208}}
\and A.G.~Butkevich\orcit{0000-0002-4098-3588}\inst{\ref{inst:0055}}
\and R.~Buzzi\orcit{0000-0001-9389-5701}\inst{\ref{inst:0055}}
\and I.~Caballero\orcit{0000-0001-7675-7956}\inst{\ref{inst:0235}}
\and D.~Cabezas\inst{\ref{inst:0112}}
\and E.~Caffau\orcit{0000-0001-6011-6134}\inst{\ref{inst:0021}}
\and R.~Cancelliere\orcit{0000-0002-9120-3799}\inst{\ref{inst:0238}}
\and T.~Cantat-Gaudin\orcit{0000-0001-8726-2588}\inst{\ref{inst:0051}}
\and C.~Cantero Mitjans\orcit{0000-0003-2073-782X}\inst{\ref{inst:0011}}
\and D.~Capilla Guilarte\inst{\ref{inst:0028}}
\and R.~Carballo\orcit{0000-0001-7412-2498}\inst{\ref{inst:0242}}
\and M.I.~Carnerero\orcit{0000-0001-5843-5515}\inst{\ref{inst:0055}}
\and L.~Casamiquela\orcit{0000-0001-5238-8674}\inst{\ref{inst:0021}}
\and A.R.~Casey\orcit{0000-0003-0174-0564}\inst{\ref{inst:0245},\ref{inst:0246}}
\and M.~Castellani\orcit{0000-0002-7650-7428}\inst{\ref{inst:0078}}
\and A.~Castro-Ginard\orcit{0000-0002-9419-3725}\inst{\ref{inst:0037},\ref{inst:0030},\ref{inst:0031}}
\and V.~Cesare\orcit{0000-0003-1119-4237}\inst{\ref{inst:0251}}
\and S.~Chamarthi\inst{\ref{inst:0028}}
\and P.~Charlot\orcit{0000-0002-9142-716X}\inst{\ref{inst:0027}}
\and C.~Chaudet\orcit{0000-0003-2535-0202}\inst{\ref{inst:0012}}
\and L.~Chemin\orcit{0000-0002-3834-7937}\inst{\ref{inst:0255},\ref{inst:0139}}
\and A.~Chiavassa\orcit{0000-0003-3891-7554}\inst{\ref{inst:0026}}
\and N.~Chornay\orcit{0000-0002-8767-3907}\inst{\ref{inst:0012}}
\and D.~Chosson\orcit{0009-0009-2092-5514}\inst{\ref{inst:0020},\ref{inst:0021}}
\and M.~Chritin\inst{\ref{inst:0011}}
\and W.J.~Cooper\orcit{0000-0003-3501-8967}\inst{\ref{inst:0185},\ref{inst:0055}}
\and T.~Cornez\inst{\ref{inst:0203}}
\and A.~Couanon\inst{\ref{inst:0203}}
\and S.~Cowell\inst{\ref{inst:0028}}
\and N.~Cristi-Cambiaso\orcit{0009-0005-2053-1671}\inst{\ref{inst:0026},\ref{inst:0268}}
\and M.~Crosta\orcit{0000-0003-4369-3786}\inst{\ref{inst:0055},\ref{inst:0270}}
\and C.~Crowley\orcit{0000-0002-9391-9360}\inst{\ref{inst:0271}}
\and M.~Cruz Reyes\orcit{0000-0003-2443-173X}\inst{\ref{inst:0272}}
\and C.~Dafonte\orcit{0000-0003-4693-7555}\inst{\ref{inst:0118},\ref{inst:0119}}
\and M.~Dal Ponte\orcit{0000-0003-1056-2747}\inst{\ref{inst:0015}}
\and M.~David\orcit{0000-0002-4172-3112}\inst{\ref{inst:0276}}
\and P.~de Laverny\orcit{0000-0002-2817-4104}\inst{\ref{inst:0026}}
\and R.~De March\orcit{0000-0003-0567-842X}\inst{\ref{inst:0084}}
\and J.~De Ridder\orcit{0000-0001-6726-2863}\inst{\ref{inst:0049}}
\and G.~De Somma\orcit{0000-0002-5819-3461}\inst{\ref{inst:0280},\ref{inst:0281}}
\and R.~de Souza\orcit{0009-0007-7669-0254}\inst{\ref{inst:0282}}
\and A.~de Torres\inst{\ref{inst:0271}}
\and E.F.~del Peloso\inst{\ref{inst:0025}}
\and M.~Delbo\orcit{0000-0002-8963-2404}\inst{\ref{inst:0026}}
\and A.~Delgado\inst{\ref{inst:0117}}
\and J.-B.~Delisle\orcit{0000-0001-5844-9888}\inst{\ref{inst:0011}}
\and L.~Denglos\inst{\ref{inst:0024}}
\and T.E.~Dharmawardena\orcit{0000-0002-9583-5216}\inst{\ref{inst:0051},\ref{inst:0246},\ref{inst:0245}}
\and F.~Di Giacomo\orcit{0000-0002-9180-1019}\inst{\ref{inst:0015}}
\and C.~Diener\inst{\ref{inst:0028},\ref{inst:0294}}
\and E.~Distefano\orcit{0000-0002-2448-2513}\inst{\ref{inst:0135}}
\and C.~Dolding\orcit{0009-0003-7199-6108}\inst{\ref{inst:0054}}
\and I.~Dolgakov\orcit{0009-0009-8144-3789}\inst{\ref{inst:0033}}
\and K.~El-Badry\orcit{0000-0002-6871-1752}\inst{\ref{inst:0298},\ref{inst:0051}}
\and H.~Enke\orcit{0000-0002-2366-8316}\inst{\ref{inst:0162}}
\and J.J.~Escribano\inst{\ref{inst:0047}}
\and P.~Esquej\inst{\ref{inst:0117}}
\and M.~Fabrizio\orcit{0000-0001-5829-111X}\inst{\ref{inst:0078},\ref{inst:0141}}
\and S.~Faes\orcit{0009-0005-3013-7774}\inst{\ref{inst:0020}}
\and S.~Faigler\orcit{0000-0002-8368-5724}\inst{\ref{inst:0013}}
\and M.~Fatovi\'{c}\orcit{0000-0003-1911-4326}\inst{\ref{inst:0307},\ref{inst:0308},\ref{inst:0280}}
\and G.~Fedorets\orcit{0000-0002-8418-4809}\inst{\ref{inst:0310}}
\and A.~Fernandez Centeno\inst{\ref{inst:0112}}
\and J.~Fern\'{a}ndez-Hern\'{a}ndez\inst{\ref{inst:0117}}
\and P.~Fernique\orcit{0000-0002-3304-2923}\inst{\ref{inst:0139}}
\and A.~Fienga\orcit{0000-0002-4755-7637}\inst{\ref{inst:0314},\ref{inst:0315}}
\and F.~Figueras\orcit{0000-0002-3393-0007}\inst{\ref{inst:0030},\ref{inst:0037},\ref{inst:0031}}
\and L.~Filipello\orcit{0009-0004-1059-5316}\inst{\ref{inst:0055},\ref{inst:0208}}
\and C.~Fouron\inst{\ref{inst:0204}}
\and M.~Gai\orcit{0000-0001-9008-134X}\inst{\ref{inst:0055}}
\and N.~Gaillard\orcit{0009-0007-9914-4109}\inst{\ref{inst:0016},\ref{inst:0324}}
\and M.~Galinier\orcit{0000-0001-7920-0133}\inst{\ref{inst:0325}}
\and A.~Garcia-Serrano\orcit{0009-0001-7124-2766}\inst{\ref{inst:0031},\ref{inst:0030},\ref{inst:0037}}
\and A.~Garofalo\orcit{0000-0002-5907-0375}\inst{\ref{inst:0113}}
\and E.~Gerlach\orcit{0000-0002-9533-2168}\inst{\ref{inst:0033}}
\and R.~Geyer\orcit{0000-0001-6967-8707}\inst{\ref{inst:0033}}
\and P.~Giacobbe\orcit{0000-0001-7034-7024}\inst{\ref{inst:0055}}
\and G.~Gilmore\orcit{0000-0003-4632-0213}\inst{\ref{inst:0028},\ref{inst:0334}}
\and S.~Girona\orcit{0000-0002-1975-1918}\inst{\ref{inst:0335}}
\and G.~Giuffrida\orcit{0000-0002-8979-4614}\inst{\ref{inst:0078}}
\and A.~Gomboc\orcit{0000-0002-0908-914X}\inst{\ref{inst:0337}}
\and A.~Gomez\orcit{0000-0002-3796-3690}\inst{\ref{inst:0118}}
\and J.~Gonz\'{a}lez-N\'{u}\~{n}ez\orcit{0000-0001-5311-5555}\inst{\ref{inst:0112},\ref{inst:0340}}
\and M.~Granvik\orcit{0000-0002-5624-1888}\inst{\ref{inst:0145},\ref{inst:0342}}
\and V.~Gregori Barrera\inst{\ref{inst:0031},\ref{inst:0030},\ref{inst:0037}}
\and B.~Grieger\orcit{0000-0002-9420-4295}\inst{\ref{inst:0138}}
\and R.~Guerra\orcit{0000-0002-9850-8982}\inst{\ref{inst:0016}}
\and R.~Guti\'{e}rrez-S\'{a}nchez\orcit{0009-0003-1500-4733}\inst{\ref{inst:0348}}
\and S.~Harnqvist\orcit{0000-0002-6315-5531}\inst{\ref{inst:0114}}
\and M.~Haywood\orcit{0000-0003-0434-0400}\inst{\ref{inst:0021}}
\and A.~Helmi\orcit{0000-0003-3937-7641}\inst{\ref{inst:0351}}
\and S.L.~Hidalgo\orcit{0000-0002-0002-9298}\inst{\ref{inst:0352},\ref{inst:0353}}
\and T.~Hilger\orcit{0000-0003-1646-0063}\inst{\ref{inst:0033}}
\and D.~Hobbs\orcit{0000-0002-2696-1366}\inst{\ref{inst:0035}}
\and C.~Hottier\orcit{0000-0002-3498-3944}\inst{\ref{inst:0020}}
\and H.E.~Huckle\inst{\ref{inst:0054}}
\and P.~Huijse\orcit{0000-0003-3541-1697}\inst{\ref{inst:0049},\ref{inst:0359}}
\and J.~Hurtado Moreno\inst{\ref{inst:0069},\ref{inst:0030},\ref{inst:0031}}
\and M.~Illingworth\inst{\ref{inst:0114}}
\and \'{O}.~Jim\'{e}nez-Arranz\orcit{0000-0001-7434-5165}\inst{\ref{inst:0035}}
\and A.~Jorissen\orcit{0000-0002-1883-4578}\inst{\ref{inst:0004},\ref{inst:0005}}
\and J.~Juaristi Campillo\inst{\ref{inst:0025}}
\and T.~Juhasz\inst{\ref{inst:0165}}
\and Z.~Kaczmarek\orcit{0009-0007-4089-5012}\inst{\ref{inst:0025}}
\and I.N.~Kallimanis\orcit{0009-0003-9842-7087}\inst{\ref{inst:0015},\ref{inst:0193}}
\and P.~Kervella\orcit{0000-0003-0626-1749}\inst{\ref{inst:0021},\ref{inst:0373}}
\and S.~Khanna\orcit{0000-0002-2604-4277}\inst{\ref{inst:0055}}
\and G.~Kordopatis\orcit{0000-0002-9035-3920}\inst{\ref{inst:0026}}
\and A.J.~Korn\orcit{0000-0002-3881-6756}\inst{\ref{inst:0080}}
\and \'{A}.~K\'{o}sp\'{a}l\orcit{0000-0001-7157-6275}\inst{\ref{inst:0165}}
\and Z.~Kostrzewa-Rutkowska\inst{\ref{inst:0014},\ref{inst:0121}}
\and K.~Kruszy\'{n}ska\orcit{0000-0002-2729-5369}\inst{\ref{inst:0380},\ref{inst:0381}}
\and V.~Lainey\orcit{0000-0003-1618-4281}\inst{\ref{inst:0100}}
\and S.~Lambert\orcit{0000-0001-6759-5502}\inst{\ref{inst:0383}}
\and A.F.~Lanza\orcit{0000-0001-5928-7251}\inst{\ref{inst:0135}}
\and C. F. P.~Laporte\inst{\ref{inst:0021},\ref{inst:0386}}
\and A.~Latorre\inst{\ref{inst:0030}}
\and J.-F.~Le Campion\inst{\ref{inst:0027}}
\and Y.~Lebreton\orcit{0000-0002-4834-2144}\inst{\ref{inst:0021},\ref{inst:0390}}
\and T.~Lebzelter\orcit{0000-0002-0702-7551}\inst{\ref{inst:0166}}
\and S.~Leccia\orcit{0000-0001-5685-6930}\inst{\ref{inst:0280}}
\and N.~Leclerc\orcit{0009-0001-5569-6098}\inst{\ref{inst:0020},\ref{inst:0021}}
\and I.~Lecoeur-Taibi\orcit{0000-0003-0029-8575}\inst{\ref{inst:0012}}
\and G.~Lecoutre\inst{\ref{inst:0154}}
\and S.~Liao\orcit{0000-0002-9346-0211}\inst{\ref{inst:0060},\ref{inst:0055},\ref{inst:0399}}
\and L.~Liberato\orcit{0000-0003-3433-6269}\inst{\ref{inst:0026}}
\and E.~Licata\orcit{0000-0002-5203-0135}\inst{\ref{inst:0055}}
\and T.A.~Lister\orcit{0000-0002-3818-7769}\inst{\ref{inst:0380}}
\and Z.~Liu\orcit{0009-0004-6815-5794}\inst{\ref{inst:0100}}
\and J.~L\'{o}pez-Miralles\orcit{0000-0002-6187-2713}\inst{\ref{inst:0235}}
\and C.~Loup\inst{\ref{inst:0139}}
\and M.~Madar\'{a}sz\orcit{0009-0005-4037-5506}\inst{\ref{inst:0165},\ref{inst:0407}}
\and K.~Makan\orcit{0000-0003-3157-1191}\inst{\ref{inst:0162}}
\and H.~Manche\inst{\ref{inst:0100}}
\and R.~Manick\orcit{0000-0001-7633-7038}\inst{\ref{inst:0020}}
\and R.G.~Mann\orcit{0000-0002-0194-325X}\inst{\ref{inst:0114}}
\and M.~Manteiga\orcit{0000-0002-7711-5581}\inst{\ref{inst:0118},\ref{inst:0119}}
\and C.P.~Marcellino\orcit{0009-0004-1508-1218}\inst{\ref{inst:0135}}
\and J.M.~Marchant\orcit{0000-0002-3678-3145}\inst{\ref{inst:0415}}
\and M.~Marconi\orcit{0000-0002-1330-2927}\inst{\ref{inst:0280}}
\and D.~Mar\'{i}n Pina\orcit{0000-0001-6482-1842}\inst{\ref{inst:0030},\ref{inst:0031},\ref{inst:0419}}
\and S.~Marinoni\orcit{0000-0001-7990-6849}\inst{\ref{inst:0078},\ref{inst:0141}}
\and D.J.~Marshall\orcit{0000-0003-3956-3524}\inst{\ref{inst:0422}}
\and J.~Mart\'{i}n Lozano\orcit{0009-0001-2435-6680}\inst{\ref{inst:0112}}
\and L.~Martin Polo\inst{\ref{inst:0112}}
\and J.M.~Mart\'{i}n-Fleitas\orcit{0000-0002-8594-569X}\inst{\ref{inst:0138}}
\and G.~Marton\orcit{0000-0002-1326-1686}\inst{\ref{inst:0165}}
\and C.~Mas\inst{\ref{inst:0011}}
\and D.~Mascarenhas\orcit{0000-0003-1574-4304}\inst{\ref{inst:0203}}
\and A.~Masip\orcit{0000-0003-1419-0020}\inst{\ref{inst:0069},\ref{inst:0030},\ref{inst:0031}}
\and S.~Massalkhi\orcit{0000-0002-7387-9787}\inst{\ref{inst:0432}}
\and P.J.~McMillan\orcit{0000-0002-8861-2620}\inst{\ref{inst:0196}}
\and J.~Meichsner\orcit{0000-0002-9900-7864}\inst{\ref{inst:0033}}
\and J.~Merc\orcit{0000-0001-6355-2468}\inst{\ref{inst:0435},\ref{inst:0352}}
\and S.~Messina\orcit{0000-0002-2851-2468}\inst{\ref{inst:0135}}
\and Sz.~M\'{e}sz\'{a}ros\orcit{0000-0001-8237-5209}\inst{\ref{inst:0165},\ref{inst:0439}}
\and N.R.~Millar\inst{\ref{inst:0028}}
\and A.~Mints\orcit{0000-0002-8440-1455}\inst{\ref{inst:0162}}
\and D.~Mohamed\inst{\ref{inst:0442}}
\and A.~Mohandasan\orcit{0000-0001-5182-0330}\inst{\ref{inst:0154}}
\and D.~Molina\orcit{0000-0003-4814-0275}\inst{\ref{inst:0037},\ref{inst:0030},\ref{inst:0031}}
\and R.~Molinaro\orcit{0000-0003-3055-6002}\inst{\ref{inst:0280}}
\and L.~Moln\'{a}r\orcit{0000-0002-8159-1599}\inst{\ref{inst:0165},\ref{inst:0449}}
\and G.~Monari\orcit{0000-0002-6863-0661}\inst{\ref{inst:0139}}
\and M.~Mongui\'{o}\orcit{0000-0002-4519-6700}\inst{\ref{inst:0030},\ref{inst:0452}}
\and A.~Montero\inst{\ref{inst:0112}}
\and L.~Monti\orcit{0000-0002-2087-0535}\inst{\ref{inst:0113}}
\and S.~Moreira\orcit{0009-0008-5421-9979}\inst{\ref{inst:0142},\ref{inst:0143}}
\and D.~Morris\orcit{0000-0002-1952-6251}\inst{\ref{inst:0114}}
\and N.~Mowlavi\orcit{0000-0003-1578-6993}\inst{\ref{inst:0011}}
\and R.~Mudimadugula\inst{\ref{inst:0162}}
\and T.~Muraveva\orcit{0000-0002-0969-1915}\inst{\ref{inst:0113}}
\and C.~Murphy\inst{\ref{inst:0016}}
\and I.~Musella\orcit{0000-0001-5909-6615}\inst{\ref{inst:0280}}
\and Z.~Nagy\orcit{0000-0002-3632-1194}\inst{\ref{inst:0165}}
\and N.~Nardetto\orcit{0000-0002-7399-0231}\inst{\ref{inst:0026}}
\and C.~Navarrete\orcit{0000-0002-4777-9934}\inst{\ref{inst:0026},\ref{inst:0466}}
\and B.~O'Brien\orcit{0009-0004-2026-9952}\inst{\ref{inst:0114}}
\and A.~Ogden\inst{\ref{inst:0028}}
\and J.~Oliveira\inst{\ref{inst:0235}}
\and C.~Ordenovic\inst{\ref{inst:0026}}
\and O.~Orenstein\orcit{0009-0008-5052-6226}\inst{\ref{inst:0013},\ref{inst:0472}}
\and I.~Ortiz de Landaluce\orcit{0000-0003-4899-1184}\inst{\ref{inst:0047}}
\and C.~Pagani\orcit{0000-0001-5477-4720}\inst{\ref{inst:0196}}
\and I.~Pagano\orcit{0000-0001-9573-4928}\inst{\ref{inst:0135}}
\and J.~Palacios Calatayud\inst{\ref{inst:0112}}
\and L.~Palaversa\orcit{0000-0003-3710-0331}\inst{\ref{inst:0308}}
\and P.A.~Palicio\orcit{0000-0002-7432-8709}\inst{\ref{inst:0026},\ref{inst:0352},\ref{inst:0353}}
\and L.~Pallas-Quintela\orcit{0000-0001-9296-3100}\inst{\ref{inst:0118},\ref{inst:0119}}
\and M.~Pawlak\orcit{0000-0002-5632-9433}\inst{\ref{inst:0035}}
\and S.~Payne-Wardenaar\inst{\ref{inst:0025}}
\and S.~Pearson\inst{\ref{inst:0014}}
\and A.~Penttil\"{a}\orcit{0000-0001-7403-1721}\inst{\ref{inst:0145}}
\and X.~P\'{e}rez-Couto\orcit{0000-0001-5797-252X}\inst{\ref{inst:0118},\ref{inst:0119}}
\and S.~Perina\orcit{0000-0001-6189-3883}\inst{\ref{inst:0055}}
\and J.~Phillips\inst{\ref{inst:0028}}
\and M.~Pinamonti\orcit{0000-0002-4445-1845}\inst{\ref{inst:0055}}
\and F.-X.~Pineau\orcit{0000-0002-2335-4499}\inst{\ref{inst:0139}}
\and E.~Plachy\orcit{0000-0002-5481-3352}\inst{\ref{inst:0165}}
\and G.~Plum\inst{\ref{inst:0494}}
\and E.~Poggio\orcit{0000-0003-3793-8505}\inst{\ref{inst:0055}}
\and A.~Polidoro\inst{\ref{inst:0203}}
\and D.~Pourbaix$^\dagger$\orcit{0000-0002-3020-1837}\inst{\ref{inst:0004},\ref{inst:0498}}
\and A.~Pr\v{s}a\orcit{0000-0002-1913-0281}\inst{\ref{inst:0499}}
\and L.~Pulone\orcit{0000-0002-5285-998X}\inst{\ref{inst:0078}}
\and M.~Rainer\orcit{0000-0002-8786-2572}\inst{\ref{inst:0501}}
\and C.M.~Raiteri\orcit{0000-0003-1784-2784}\inst{\ref{inst:0055}}
\and P.~Ramos\orcit{0000-0002-5080-7027}\inst{\ref{inst:0503},\ref{inst:0030},\ref{inst:0031}}
\and M.~Ramos-Lerate\orcit{0009-0005-4677-8031}\inst{\ref{inst:0047}}
\and M.~Ratajczak\orcit{0000-0002-3218-2684}\inst{\ref{inst:0381}}
\and P.~Re Fiorentin\orcit{0000-0002-4995-0475}\inst{\ref{inst:0055}}
\and C.~Reyl\'{e}\orcit{0000-0003-2258-2403}\inst{\ref{inst:0154}}
\and L.~Rimoldini\orcit{0000-0002-0306-585X}\inst{\ref{inst:0012}}
\and C.~Rios Diaz\inst{\ref{inst:0117}}
\and V.~Ripepi\orcit{0000-0003-1801-426X}\inst{\ref{inst:0280}}
\and A.~Riva\orcit{0000-0002-6928-8589}\inst{\ref{inst:0055}}
\and H.-W.~Rix\orcit{0000-0003-4996-9069}\inst{\ref{inst:0051}}
\and G.~Rixon\orcit{0000-0003-4399-6568}\inst{\ref{inst:0028}}
\and N.~Robichon\orcit{0000-0003-4545-7517}\inst{\ref{inst:0021}}
\and C.~Robin\inst{\ref{inst:0203}}
\and M.~Romero-G\'{o}mez\orcit{0000-0003-3936-1025}\inst{\ref{inst:0030},\ref{inst:0037},\ref{inst:0031}}
\and N.~Rowell\orcit{0000-0003-3809-1895}\inst{\ref{inst:0114}}
\and D.~Ruz Mieres\orcit{0000-0002-9455-157X}\inst{\ref{inst:0028}}
\and K.A.~Rybicki\orcit{0000-0002-9326-9329}\inst{\ref{inst:0381}}
\and G.~Sadowski\orcit{0000-0002-3411-1003}\inst{\ref{inst:0004},\ref{inst:0005}}
\and A.~S\'{a}ez N\'{u}\~{n}ez\orcit{0009-0001-6078-0868}\inst{\ref{inst:0031},\ref{inst:0030},\ref{inst:0037}}
\and A.~Sagrist\`{a} Sell\'{e}s\orcit{0000-0001-6191-2028}\inst{\ref{inst:0025}}
\and L.~Sairam\orcit{0000-0001-8102-3033}\inst{\ref{inst:0028}}
\and J.~Saiz Santos\inst{\ref{inst:0117}}
\and V.~Sanchez Gimenez\orcit{0000-0003-1797-3557}\inst{\ref{inst:0031},\ref{inst:0030},\ref{inst:0037}}
\and N.~Sanna\orcit{0000-0001-9275-9492}\inst{\ref{inst:0040}}
\and T.~Santana-Ros\orcit{0000-0002-0143-9440}\inst{\ref{inst:0536},\ref{inst:0030}}
\and M.~Sarasso\orcit{0000-0001-5121-0727}\inst{\ref{inst:0055}}
\and M.~Sch\"{o}lch\orcit{0009-0001-3227-2145}\inst{\ref{inst:0030},\ref{inst:0037},\ref{inst:0031}}
\and M.~Schultheis\orcit{0000-0002-6590-1657}\inst{\ref{inst:0026}}
\and E.~Sciacca\orcit{0000-0002-5574-2787}\inst{\ref{inst:0135}}
\and D.~S\'{e}gransan\orcit{0000-0003-2355-8034}\inst{\ref{inst:0011}}
\and M.~Semczuk\orcit{0000-0002-8191-8918}\inst{\ref{inst:0030},\ref{inst:0037},\ref{inst:0031}}
\and E.~Serpell\orcit{0009-0005-2537-1793}\inst{\ref{inst:0548}}
\and S.~Shahaf\orcit{0000-0001-9298-8068}\inst{\ref{inst:0549}}
\and A.~Siebert\orcit{0000-0001-8059-2840}\inst{\ref{inst:0139},\ref{inst:0551}}
\and L.~Siltala\orcit{0000-0002-6938-794X}\inst{\ref{inst:0145},\ref{inst:0553}}
\and E.~Slezak\inst{\ref{inst:0026}}
\and R.L.~Smart\orcit{0000-0002-4424-4766}\inst{\ref{inst:0055},\ref{inst:0185}}
\and O.N.~Snaith\orcit{0000-0003-1414-1296}\inst{\ref{inst:0494},\ref{inst:0558},\ref{inst:0559}}
\and E.~Solano\orcit{0000-0003-1885-5130}\inst{\ref{inst:0348}}
\and T.~Soler-Terricabras\orcit{0009-0004-1989-9754}\inst{\ref{inst:0030},\ref{inst:0037},\ref{inst:0031}}
\and F.~Solitro\inst{\ref{inst:0084}}
\and D.~Souami\orcit{0000-0003-4058-0815}\inst{\ref{inst:0021},\ref{inst:0566}}
\and F.~Spoto\orcit{0000-0001-7319-5847}\inst{\ref{inst:0567}}
\and L.A.~Squillante\orcit{0009-0007-6460-9279}\inst{\ref{inst:0084}}
\and I.A.~Steele\orcit{0000-0001-8397-5759}\inst{\ref{inst:0415}}
\and H.~Steidelm\"{u}ller\inst{\ref{inst:0033}}
\and M.~Stuhlinger\inst{\ref{inst:0112}}
\and L.~Szabados\orcit{0000-0002-2046-4131}\inst{\ref{inst:0165}}
\and M.~Szil\'{a}gyi\orcit{0000-0002-3648-433X}\inst{\ref{inst:0165}}
\and F.~Taris\inst{\ref{inst:0100}}
\and M.B.~Taylor\orcit{0000-0002-4209-1479}\inst{\ref{inst:0575}}
\and R.~Teixeira\orcit{0000-0002-6806-6626}\inst{\ref{inst:0282}}
\and T.~Tepper-Garcia\orcit{0000-0002-1081-883X}\inst{\ref{inst:0217}}
\and W.~Thuillot\orcit{0000-0002-5203-6932}\inst{\ref{inst:0100}}
\and L.~Tolomei\orcit{0000-0002-3541-3230}\inst{\ref{inst:0084}}
\and N.~Tonello\orcit{0000-0003-0550-1667}\inst{\ref{inst:0335}}
\and F.~Torra\orcit{0000-0002-8429-299X}\inst{\ref{inst:0117},\ref{inst:0030},\ref{inst:0031}}
\and G.~Torralba Elipe\orcit{0000-0001-8738-194X}\inst{\ref{inst:0118},\ref{inst:0585},\ref{inst:0119}}
\and M.~Trabucchi\orcit{0000-0002-1429-2388}\inst{\ref{inst:0193},\ref{inst:0015},\ref{inst:0011}}
\and E.~Trentin\orcit{0000-0002-3899-566X}\inst{\ref{inst:0280}}
\and M.~Tsantaki\orcit{0000-0002-0552-2313}\inst{\ref{inst:0040}}
\and C.~Turon\orcit{0000-0003-1236-5157}\inst{\ref{inst:0021}}
\and A.~Ulla\orcit{0000-0001-6424-5005}\inst{\ref{inst:0593},\ref{inst:0594}}
\and N.~Unger\orcit{0000-0003-3993-7127}\inst{\ref{inst:0011}}
\and M.~van Leeuwen\orcit{0000-0001-9698-2392}\inst{\ref{inst:0028}}
\and O.~Vanel\orcit{0000-0002-7898-0454}\inst{\ref{inst:0020},\ref{inst:0021}}
\and A.~Vecchiato\orcit{0000-0003-1399-5556}\inst{\ref{inst:0055}}
\and M.~Dirk\orcit{0009-0000-5181-7924}\inst{\ref{inst:0600},\ref{inst:0055}}
\and D.~Vicente\orcit{0000-0002-1584-1182}\inst{\ref{inst:0335}}
\and E.~Villar\orcit{0009-0004-9526-4224}\inst{\ref{inst:0121},\ref{inst:0030},\ref{inst:0031}}
\and S.~Voutsinas\inst{\ref{inst:0114}}
\and M.~Weiler\inst{\ref{inst:0031},\ref{inst:0030},\ref{inst:0037}}
\and M.~Wicker\orcit{0009-0006-7642-0943}\inst{\ref{inst:0381}}
\and \L{}.~Wyrzykowski\orcit{0000-0002-9658-6151}\inst{\ref{inst:0381},\ref{inst:0612}}
\and A.~Yoldas\inst{\ref{inst:0028}}
\and J.~Zorec\orcit{0000-0003-1257-6915}\inst{\ref{inst:0614}}
\and S.~Zucker\orcit{0000-0003-3173-3138}\inst{\ref{inst:0615},\ref{inst:0013}}
\and A.~\v{Z}upi\'{c}\orcit{0009-0002-0811-2931}\inst{\ref{inst:0118},\ref{inst:0119}}
}
\institute{
\and Royal Observatory of Belgium, Ringlaan 3, 1180 Brussels, Belgium\label{inst:0001}
\and Institut d'Astrophysique et de G\'{e}ophysique, Universit\'{e} de Li\`{e}ge, 19c, All\'{e}e du 6 Ao\^{u}t, B-4000 Li\`{e}ge, Belgium\label{inst:0002}
\and Institut d'Astronomie et d'Astrophysique, Universit\'{e} Libre de Bruxelles CP 226, Avenue Franklin Roosevelt 50, 1050 Brussels, Belgium\label{inst:0004}
\and Brussels Laboratory of the Universe (BLU-ULB), Universit\'{e} libre de Bruxelles, Brussels, Belgium\label{inst:0005}
\and CRAAG - Centre de Recherche en Astronomie, Astrophysique et G\'{e}ophysique, Route de l'Observatoire Bp 63 Bouzareah 16340 Algiers, Algeria\label{inst:0006}
\and Research Center in Applied Mathematics, CRMA. Sidi Abdellah Scientific and Technological Hub, Algeria\label{inst:0008}
\and Department of Astronomy, University of Geneva, Chemin Pegasi 51, 1290 Versoix, Switzerland\label{inst:0011}
\and Department of Astronomy, University of Geneva, Chemin d'Ecogia 16, 1290 Versoix, Switzerland\label{inst:0012}
\and School of Physics and Astronomy, Tel Aviv University, Tel Aviv 6997801, Israel\label{inst:0013}
\and Leiden Observatory, Leiden University, Einsteinweg 55, 2333 CC Leiden, The Netherlands\label{inst:0014}
\and INAF - Osservatorio astronomico di Padova, Vicolo Osservatorio 5, 35122 Padova, Italy\label{inst:0015}
\and European Space Agency (ESA), European Space Astronomy Centre (ESAC), Camino bajo del Castillo, s/n, 28692 Villanueva de la Ca\~{n}ada, 28692 Madrid, Spain\label{inst:0016}
\and European Space Agency (ESA), European Space Research and Technology Centre (ESTEC), Keplerlaan 1, 2201AZ Noordwijk, The Netherlands\label{inst:0017}
\and Department of Theoretical Physics and Astrophysics, Faculty of Science, Masaryk University, Kotl\'{a}\v{r}sk\'{a} 2, 611 37 Brno, Czechia\label{inst:0018}
\and UNIDIA, Observatoire de Paris, Universit\'{e} PSL, CNRS, 5 Place Jules Janssen, 92190 Meudon, France\label{inst:0020}
\and LIRA, Observatoire de Paris, Universit\'{e} PSL, Sorbonne Universit\'{e}, Universit\'{e} Paris Cit\'{e}, CY Cergy Paris Universit\'{e}, CNRS, 5 Place Jules Janssen, 92190 Meudon, France\label{inst:0021}
\and Univ. Grenoble Alpes, CNRS, IPAG, 38000 Grenoble, France\label{inst:0022}
\and CNES Centre Spatial de Toulouse, 18 avenue Edouard Belin, 31401 Toulouse Cedex 9, France\label{inst:0024}
\and Astronomisches Rechen-Institut, Zentrum f\"{u}r Astronomie der Universit\"{a}t Heidelberg, M\"{o}nchhofstr. 12-14, 69120 Heidelberg, Germany\label{inst:0025}
\and Universit\'{e} C\^{o}te d'Azur, Observatoire de la C\^{o}te d'Azur, CNRS, Laboratoire Lagrange, Bd de l'Observatoire, CS 34229, 06304 Nice Cedex 4, France\label{inst:0026}
\and Laboratoire d'astrophysique de Bordeaux, Univ. Bordeaux, CNRS, B18N, all{\'e}e Geoffroy Saint-Hilaire, 33615 Pessac, France\label{inst:0027}
\and Institute of Astronomy, University of Cambridge, Madingley Road, Cambridge CB3 0HA, United Kingdom\label{inst:0028}
\and Institut de Ci\`{e}ncies del Cosmos (ICCUB), Universitat  de  Barcelona  (UB), Mart\'{i} i  Franqu\`{e}s  1, 08028 Barcelona, Spain\label{inst:0030}
\and Institut d'Estudis Espacials de Catalunya (IEEC), c. Esteve Terradas 1, 08860 Castelldefels (Barcelona), Spain\label{inst:0031}
\and Institut d'Estudis Catalans (IEC), c. del Carme 47, 08001 Barcelona, Spain\label{inst:0032}
\and Lohrmann Observatory, Technische Universit\"{a}t Dresden, Mommsenstra{\ss}e 13, 01062 Dresden, Germany\label{inst:0033}
\and Lund Observatory, Division of Astrophysics, Department of Physics, Lund University, Box 118, 22100 Lund, Sweden\label{inst:0035}
\and Departament de F\'{i}sica Qu\`{a}ntica i Astrof\'{i}sica (FQA), Universitat de Barcelona (UB), c. Mart\'{i} i Franqu\`{e}s 1, 08028 Barcelona, Spain\label{inst:0037}
\and INAF - Osservatorio Astrofisico di Arcetri, Largo Enrico Fermi 5, 50125 Firenze, Italy\label{inst:0040}
\and Nicolaus Copernicus Astronomical Center, Polish Academy of Sciences, ul. Bartycka 18, 00-716 Warsaw, Poland\label{inst:0043}
\and Telespazio UK S.L. for European Space Agency (ESA), European Space Astronomy Centre (ESAC), Camino bajo del Castillo, s/n, 28692 Villanueva de la Ca\~{n}ada, 28692 Madrid, Spain\label{inst:0047}
\and Institute of Astronomy, KU Leuven, Celestijnenlaan 200D, 3001 Leuven, Belgium\label{inst:0049}
\and Department of Astrophysics/IMAPP, Radboud University, P.O.Box 9010, 6500 GL Nijmegen, The Netherlands\label{inst:0050}
\and Max Planck Institute for Astronomy, K\"{o}nigstuhl 17, 69117 Heidelberg, Germany\label{inst:0051}
\and Mullard Space Science Laboratory, University College London, Holmbury St Mary, Dorking, Surrey RH5 6NT, United Kingdom\label{inst:0054}
\and INAF - Osservatorio Astrofisico di Torino, via Osservatorio 20, 10025 Pino Torinese (TO), Italy\label{inst:0055}
\and European Space Agency (ESA, retired), European Space Research and Technology Centre (ESTEC), Keplerlaan 1, 2201AZ Noordwijk, The Netherlands\label{inst:0057}
\and Shanghai Astronomical Observatory, Chinese Academy of Sciences, 80 Nandan Road, Shanghai 200030, People's Republic of China\label{inst:0060}
\and Deutsches Zentrum f\"{u}r Astrophysik, Postplatz 1, 02826 G\"{o}rlitz, Germany\label{inst:0066}
\and DAPCOM Data Services, Vilabella, 5-7, 08500 Vic, Barcelona, Spain\label{inst:0069}
\and INAF - Osservatorio Astronomico di Roma, Via Frascati 33, 00078 Monte Porzio Catone (Roma), Italy\label{inst:0078}
\and Observational Astrophysics, Division of Astronomy and Space Physics, Department of Physics and Astronomy, Uppsala University, Box 524, 751 20 Uppsala, Sweden\label{inst:0080}
\and ALTEC S.p.a, Corso Marche, 79,10146 Torino, Italy\label{inst:0084}
\and Sednai S\`{a}rl, Geneva, Switzerland\label{inst:0085}
\and Gaia DPAC Project Office, ESAC, Camino bajo del Castillo, s/n, Urbanizaci\'{o}n Villafranca del Castillo, Villanueva de la Ca\~{n}ada, 28692 Madrid, Spain\label{inst:0093}
\and LTE, Observatoire de Paris, Universit\'{e} PSL, Sorbonne Universit\'{e}, Universit\'{e} de Lille, LNE, CNRS, 61 avenue de l'Observatoire, Paris, 75014, France\label{inst:0100}
\and Serco Gesti\'{o}n de Negocios for European Space Agency (ESA), European Space Astronomy Centre (ESAC), Camino bajo del Castillo, s/n, 28692 Villanueva de la Ca\~{n}ada, 28692 Madrid, Spain\label{inst:0112}
\and INAF - Osservatorio di Astrofisica e Scienza dello Spazio di Bologna, via Piero Gobetti 93/3, 40129 Bologna, Italy\label{inst:0113}
\and Institute for Astronomy, University of Edinburgh, Royal Observatory, Blackford Hill, Edinburgh EH9 3HJ, United Kingdom\label{inst:0114}
\and Starion for European Space Agency (ESA), European Space Astronomy Centre (ESAC), Camino bajo del Castillo, s/n, 28692 Villanueva de la Ca\~{n}ada, 28692 Madrid, Spain\label{inst:0117}
\and Universidade da Coru\~{n}a (UDC), Department of Computer Science and Information Technologies, Campus de Elvi\~{n}a s/n, 15071, A Coru\~{n}a, Galicia, Spain\label{inst:0118}
\and CIGUS CITIC, Centre for Information and Communications Technologies Research, Universidade da Coru\~{n}a, Campus de Elvi\~{n}a s/n, 15071 A Coru\~{n}a, Galicia, Spain\label{inst:0119}
\and ATG Europe for European Space Agency (ESA), European Space Astronomy Centre (ESAC), Camino bajo del Castillo, s/n, 28692 Villanueva de la Ca\~{n}ada, 28692 Madrid, Spain\label{inst:0121}
\and Department of Physics, Section of Astrophysics, Astronomy and Mechanics, National and Kapodistrian University of Athens, University Campus Zografos, GR 15784, Athens, Greece\label{inst:0127}
\and Donald Bren School of Information and Computer Sciences, University of California, Irvine, CA 92697, USA\label{inst:0133}
\and Instituto de Astrof\'{i}sica e Ci\^{e}ncias do Espa\c{c}o, Faculdade de Ci\^{e}ncias, Universidade de Lisboa, Campo Grande, 1749-016 Lisboa, Portugal\label{inst:0134}
\and INAF - Osservatorio Astrofisico di Catania, via S. Sofia 78, 95123 Catania, Italy\label{inst:0135}
\and Dipartimento di Fisica e Astronomia "Ettore Majorana", Universit\`{a} di Catania, Via S. Sofia 64, 95123 Catania, Italy\label{inst:0136}
\and Aurora Technology for European Space Agency (ESA), European Space Astronomy Centre (ESAC), Camino bajo del Castillo, s/n, 28692 Villanueva de la Ca\~{n}ada, 28692 Madrid, Spain\label{inst:0138}
\and Universit\'{e} de Strasbourg, CNRS, Observatoire astronomique de Strasbourg, UMR 7550,  11 rue de l'Universit\'{e}, 67000 Strasbourg, France\label{inst:0139}
\and Space Science Data Center - ASI, Via del Politecnico SNC, 00133 Roma, Italy\label{inst:0141}
\and Universidade de Lisboa - Faculdade de Ci\^{e}ncias, Campo Grande, 1749-016 Lisboa, Portugal\label{inst:0142}
\and LIP, Laboratory for Instrumentation and Experimental Particle Physics, Av. Prof. Gama Pinto 2, Lisbon 1649-003, Portugal\label{inst:0143}
\and Department of Physics, University of Helsinki, P.O. Box 64, 00014 Helsinki, Finland\label{inst:0145}
\and Finnish Geospatial Research Institute FGI, Vuorimiehentie 5, 02150 Espoo, Finland\label{inst:0146}
\and Universit\'{e} Marie et Louis Pasteur, CNRS, Observatoire des Sciences de l’Univers THETA Franche-Comt\'{e} Bourgogne, Institut UTINAM, Observatoire de Besan\c{c}on, BP~1615, 25010 Besan\c{c}on Cedex, France\label{inst:0154}
\and HE Space Operations BV for European Space Agency (ESA), European Space Research and Technology Centre (ESTEC), Keplerlaan 1, 2201AZ Noordwijk, The Netherlands\label{inst:0155}
\and Dpto. de Inteligencia Artificial, UNED, c/ Juan del Rosal 16, 28040 Madrid, Spain\label{inst:0156}
\and Aurora Technology for European Space Agency (ESA), European Space Astronomy Centre (ESAC), Camino bajo del Castillo, s/n, 28692 Villanueva de la Ca\~{n}ada, 28692 Madrid, Spain\label{inst:0161}
\and Leibniz Institute for Astrophysics Potsdam (AIP), An der Sternwarte 16, 14482 Potsdam, Germany\label{inst:0162}
\and Institute of Astronomy and Physics, Inner Mongolia University, Hohhot 010021, People's Republic of China\label{inst:0163}
\and Konkoly Observatory, HUN-REN Research Centre for Astronomy and Earth Sciences, MTA Centre of Excellence, H-1121, Konkoly Thege Mikl\'os \'ut 15-17, Budapest, Hungary\label{inst:0165}
\and University of Vienna, Department of Astrophysics, T\"{u}rkenschanzstra{\ss}e 17, A1180 Vienna, Austria\label{inst:0166}
\and Universidad Complutense de Madrid, Av. Complutense, s/n, Moncloa - Aravaca, 28040 Madrid, Spain\label{inst:0167}
\and Main Astronomical Observatory, National  Academy of Sciences of Ukraine, 27 Akademika Zabolotnoho St, 03143 Kyiv, Ukraine\label{inst:0170}
\and Institute of Astronomy, V.N.Karazin Kharkiv National University, Svobody sq. 4, 61022, Kharkiv, Ukraine\label{inst:0171}
\and CENTRA - Centro de Astrof\'{i}sica e Gravita\c{c}\~{a}o, IST, Universidade de Lisboa, 1049-001 Lisboa, Portugal\label{inst:0175}
\and Institut f\"ur Astrophysik und Geophysik, Georg-August-Universit\"at G\"ottingen, Friedrich-Hund-Platz 1, 37077 G\"ottingen, Germany\label{inst:0180}
\and Centre for Astrophysics Research, University of Hertfordshire, College Lane, AL10 9AB, Hatfield, United Kingdom\label{inst:0185}
\and Department of Physics and Astronomy G. Galilei, University of Padova, Vicolo dell'Osservatorio 3, 35122, Padova, Italy\label{inst:0193}
\and School of Physics and Astronomy, University of Leicester, University Road, Leicester LE1 7RH, United Kingdom\label{inst:0196}
\and Astrophysics Group, Cavendish Laboratory, University of Cambridge, JJ Thomson Avenue, Cambridge CB3 0HE, United Kingdom\label{inst:0200}
\and Department of Physics, Bar-Ilan University, Ramat Gan 5290002, Israel\label{inst:0201}
\and Thales Services for CNES Centre Spatial de Toulouse, 18 avenue Edouard Belin, 31401 Toulouse Cedex 9, France\label{inst:0203}
\and Telespazio for CNES Centre Spatial de Toulouse, 18 avenue Edouard Belin, 31401 Toulouse Cedex 9, France\label{inst:0204}
\and University of Turin, Department of Physics, Via Pietro Giuria 1, 10125 Torino, Italy\label{inst:0208}
\and University of Maryland, College Park, MD, USA\label{inst:0214}
\and EURIX S.r.l., Corso Vittorio Emanuele II 61, 10128, Torino, Italy\label{inst:0215}
\and Institute of Physics, Ecole Polytechnique F\'ed\'erale de Lausanne (EPFL), Observatoire de Sauverny, 1290 Versoix, Switzerland\label{inst:0216}
\and Sydney Institute for Astronomy, School of Physics, University of Sydney, NSW 2006, Australia\label{inst:0217}
\and bombrunbecker GmbH, Bergstr. 6, 69120 Heidelberg, Germany\label{inst:0223}
\and SSC Space for European Space Agency (ESA), European Space Astronomy Centre (ESAC), Camino bajo del Castillo, s/n, 28692 Villanueva de la Ca\~{n}ada, 28692 Madrid, Spain\label{inst:0235}
\and University of Turin, Department of Computer Sciences, Corso Svizzera 185, 10149 Torino, Italy\label{inst:0238}
\and Dpto. de Matem\'{a}tica Aplicada y Ciencias de la Computaci\'{o}n, Univ. de Cantabria, ETS Ingenieros de Caminos, Canales y Puertos, Avda. de los Castros s/n, 39005 Santander, Spain\label{inst:0242}
\and Monash University, 10 College Walk, Monash University, Clayton, VIC 3800, Australia\label{inst:0245}
\and Center for Computational Astrophysics, Flatiron Institute, 162 Fifth Ave, New York, NY 10010, USA\label{inst:0246}
\and IRA, Medicina Radio Astronomical Station, INAF, Via Fiorentina 3513, 40059, Medicina (BO), Italy\label{inst:0251}
\and Universidad Andres Bello, Facultad de Ciencias Exactas, Departamento de Ciencias F\'{\i}sicas - Instituto de Astrof\'{\i}sica, Fernandez Concha 700, Las Condes, Santiago, Chile\label{inst:0255}
\and Centre d’Etudes et de Recherche de Grasse (CERGA), ACRI-ST, Avenue Nicolas Copernic, Grasse, 06130, Provence-Alpes-C\^{o}te-d’Azur, France\label{inst:0268}
\and University of Turin, Mathematical Department "G.Peano", Via Carlo Alberto 10, 10123 Torino, Italy\label{inst:0270}
\and HE Space Operations BV for European Space Agency (ESA), European Space Astronomy Centre (ESAC), Camino bajo del Castillo, s/n, 28692 Villanueva de la Ca\~{n}ada, 28692 Madrid, Spain\label{inst:0271}
\and Department of Physics and Astronomy, Johns Hopkins University, Baltimore, MD 21218, USA\label{inst:0272}
\and University of Antwerp, Onderzoeksgroep Toegepaste Wiskunde, Middelheimlaan 1, 2020 Antwerp, Belgium\label{inst:0276}
\and INAF - Osservatorio Astronomico di Capodimonte, Via Moiariello 16, 80131, Napoli, Italy\label{inst:0280}
\and Istituto Nazionale di Fisica Nucleare (INFN) -- Sezione di Napoli, Complesso Universitario di Monte Sant'Angelo, Edificio G, Via Cinthia, 80126 Napoli, Italy\label{inst:0281}
\and Instituto de Astronomia, Geof\`{i}sica e Ci\^{e}ncias Atmosf\'{e}ricas, Universidade de S\~{a}o Paulo, Rua do Mat\~{a}o, 1226, Cidade Universitaria, 05508-900 S\~{a}o Paulo, SP, Brazil\label{inst:0282}
\and State Secretariat for Education, Research and Innovation (SERI), Switzerland\label{inst:0294}
\and Department of Astronomy, California Institute of Technology, 1200 E. California Blvd., Pasadena, CA 91125, USA\label{inst:0298}
\and Dipartimento di Fisica "Ettore Pancini'', Universit\`{a} di Napoli Federico II, Via Cintia 80126, Naples, Italy\label{inst:0307}
\and Ru{\dj}er Bo\v{s}kovi\'{c} Institute, Bijeni\v{c}ka cesta 54, 10000 Zagreb, Croatia\label{inst:0308}
\and Finnish Centre for Astronomy with ESO, University of Turku, FI-20014 Turku, Finland\label{inst:0310}
\and Universit\'{e} C\^{o}te d'Azur, Observatoire de la C\^{o}te d'Azur, CNRS, Laboratoire G\'{e}oazur, Bd de l'Observatoire, CS 34229, 06304 Nice Cedex 4, France\label{inst:0314}
\and IMCCE, Observatoire de Paris, Universit\'{e} PSL, CNRS, Sorbonne Universit{\'e}, Univ. Lille, 77 av. Denfert-Rochereau, 75014 Paris, France\label{inst:0315}
\and Forest, Nature and Landscape Unit, KU Leuven, Celestijnenlaan 200E, 3001 Leuven-Heverlee, Belgium\label{inst:0324}
\and Istituto di Astrofisica e Planetologia Spaziali, Istituto Nazionale di Astrofisica, via del Fosso del Cavaliere, 100, Rome, Italy\label{inst:0325}
\and Institute of Astrophysics, FORTH, Crete, Greece\label{inst:0334}
\and Barcelona Supercomputing Center (BSC), Pla\c{c}a Eusebi G\"{u}ell 1-3, 08034-Barcelona, Spain\label{inst:0335}
\and Center for Astrophysics and Cosmology, University of Nova Gorica, Vipavska 13, 5000 Nova Gorica, Slovenia\label{inst:0337}
\and Escola de Enxe\~{n}ar\'{i}a de Telecomunicaci\'{o}n, Universidade de Vigo, Campus Lagoas-Marcosende, 36310 Vigo, Galicia, Spain\label{inst:0340}
\and Asteroid Engineering Laboratory, Lule\aa{} University of Technology, Box 848, 981 28 Kiruna, Sweden\label{inst:0342}
\and Departamento de Astrof\'{i}sica, Centro de Astrobiolog\'{i}a (CSIC-INTA), ESA-ESAC. Camino Bajo del Castillo s/n. 28692 Villanueva de la Ca\~{n}ada, Madrid, Spain\label{inst:0348}
\and Kapteyn Astronomical Institute, University of Groningen, Landleven 12, 9747 AD Groningen, The Netherlands\label{inst:0351}
\and IAC - Instituto de Astrofisica de Canarias, Via L\'{a}ctea s/n, 38200 La Laguna S.C., Tenerife, Spain\label{inst:0352}
\and Department of Astrophysics, University of La Laguna, Via L\'{a}ctea s/n, 38200 La Laguna S.C., Tenerife, Spain\label{inst:0353}
\and Millennium Institute of Astrophysics, Nuncio Monse\~{n}or Sotero Sanz 100, Of. 104, Providencia, Santiago, Chile\label{inst:0359}
\and French-Chilean Laboratory for Astronomy, IRL 3386, CNRS and U. de Chile, Casilla 36-D, Santiago, Chile\label{inst:0373}
\and Las Cumbres Observatory, 6740 Cortona Drive Suite 102, Goleta, CA 93117, USA\label{inst:0380}
\and Astronomical Observatory, University of Warsaw, Al. Ujazdowskie 4, 00-478 Warszawa, Poland\label{inst:0381}
\and SYRTE, Observatoire de Paris, Universit\'{e} PSL, CNRS, Sorbonne Universit\'{e}, LNE, 61 avenue de l'Observatoire 75014 Paris, France\label{inst:0383}
\and Kavli IPMU (WPI), UTIAS, The University of Tokyo, Kashiwa, Chiba 277-8583, Japan\label{inst:0386}
\and Universit\'{e} Rennes, CNRS, IPR (Institut de Physique de Rennes) - UMR 6251, 35000 Rennes, France\label{inst:0390}
\and University of Chinese Academy of Sciences, No.19(A) Yuquan Road, Shijingshan District, Beijing 100049, People's Republic of China\label{inst:0399}
\and Department of Experimental Physics, Institute of Physics, University of Szeged, D\'{o}m t\'{e}r 9, 6720 Szeged, Hungary\label{inst:0407}
\and Astrophysics Research Institute, Liverpool John Moores University, 146 Brownlow Hill, Liverpool L3 5RF, United Kingdom\label{inst:0415}
\and Institut f\"{u}r Theoretische Astrophysik, Zentrum f\"{u}r Astronomie der Universit\"{a}t Heidelberg, M\"{o}nchhofstr. 12-14, 69120 Heidelberg, Germany\label{inst:0419}
\and Institut de Recherche en Astrophysique et Plan\'{e}tologie (IRAP), CNRS, CNES, Universit\'{e} de Toulouse, France\label{inst:0422}
\and Quasar Science Resources, S.L. for European Space Agency (ESA), European Space Astronomy Centre (ESAC), Camino bajo del Castillo, s/n, 28692 Villanueva de la Ca\~{n}ada, 28692 Madrid, Spain\label{inst:0432}
\and Astronomical Institute, Faculty of Mathematics and Physics, Charles University, V Hole\v{s}ovi\v{c}k{\'a}ch 2, 180 00 Prague, Czech Republic\label{inst:0435}
\and ELTE E\"{o}tv\"{o}s Lor\'and University, Gothard Astrophysical Observatory, 9700, Szombathely, Szent Imre H. st. 112, Hungary\label{inst:0439}
\and SII for CNES Centre Spatial de Toulouse, 18 avenue Edouard Belin, 31401 Toulouse Cedex 9, France\label{inst:0442}
\and Institute of Physics and Astronomy, ELTE E\"{o}tv\"{o}s Lor\'and University, H-1117, P\'azm\'any P\'eter s\'et\'any 1A, Budapest, Hungary\label{inst:0449}
\and Dribia Data Research S.L., Pg. de Gr\`acia, 55, 3r 4a, 08007 Barcelona\label{inst:0452}
\and Departamento de F\'{i}sica, Universidad T\'{e}cnica Federico Santa Mar\'{i}a, Vicu\~{n}a Mackenna 3939, San Joaqu\'{i}n, Santiago de Chile, Chile\label{inst:0466}
\and Department of Computer Science and Applied Mathematics, Weizmann Institute of Science, Rehovot 7610001, Israel\label{inst:0472}
\and GEPI, Observatoire de Paris, Universit\'{e} PSL, CNRS, 5 Place Jules Janssen, 92190 Meudon, France\label{inst:0494}
\and F.R.S.-FNRS, Rue d'Egmont 5, 1000 Brussels, Belgium\label{inst:0498}
\and Villanova University, Department of Astrophysics and Planetary Science, 800 E Lancaster Avenue, Villanova PA 19085, USA\label{inst:0499}
\and INAF - Osservatorio Astronomico di Brera, via E. Bianchi, 46, 23807 Merate (LC), Italy\label{inst:0501}
\and National Astronomical Observatory of Japan, 2-21-1 Osawa, Mitaka, Tokyo 181-8588, Japan\label{inst:0503}
\and Departamento de F\'{\i}sica, Ingenier\'{\i}a de Sistemas y Teor\'{\i}a de la Se\~{n}al, Universidad de Alicante, Carr. San Vicente del Raspeig, s/n, 03690 San Vicente del Raspeig, Alicante, Spain\label{inst:0536}
\and Telespazio Germany for European Space Agency (ESA), European Space Operations Centre (ESOC), Robert-Bosch Strasse 5, 64293 Darmstadt, Germany\label{inst:0548}
\and Department of Particle Physics and Astrophysics, Weizmann Institute of Science, Rehovot 7610001, Israel\label{inst:0549}
\and Centre de Donn\'{e}es Astronomique de Strasbourg, Strasbourg, France\label{inst:0551}
\and Department of Systems Innovation, University of Tokyo, Tokyo, 113-8656, Japan\label{inst:0553}
\and Research Software Engineering, Newcastle University, Newcastle upon Tyne,  NE4 5TG, England, United Kingdom\label{inst:0558}
\and Astrophysics Group, Department of Physics and Astronomy, University of Exeter, Exeter EX4 4QL, United Kingdom\label{inst:0559}
\and naXys, Department of Mathematics, University of Namur, Rue de Bruxelles 61, 5000 Namur, Belgium\label{inst:0566}
\and Harvard-Smithsonian Center for Astrophysics, 60 Garden St., MS 15, Cambridge, MA 02138, USA\label{inst:0567}
\and H H Wills Physics Laboratory, University of Bristol, Tyndall Avenue, Bristol BS8 1TL, United Kingdom\label{inst:0575}
\and Escuela Superior de Ingenier\'{i}a y Tecnolog\'{i}a - Universidad Internacional de la Rioja, Spain\label{inst:0585}
\and Applied Physics Department, Universidade de Vigo, 36310 Vigo, Spain\label{inst:0593}
\and Centro de Investigaci\~{o}n Mari\~{n}a, Universidade de Vigo, CIM/GEOMA, 36310 Vigo, Galicia, Spain\label{inst:0594}
\and University of Hertfordshire, Hertfordshire, United Kingdom\label{inst:0600}
\and Astrophysics Division, National Centre for Nuclear Research, Pasteura 7, 02-093, Warsaw, Poland\label{inst:0612}
\and Sorbonne Universit\'{e}, CNRS, UMR7095, Institut d'Astrophysique de Paris, 98bis bd. Arago, 75014 Paris, France\label{inst:0614}
\and Department of Earth and Planetary Sciences, Tel Aviv University, Tel Aviv 6997801, Israel\label{inst:0615}
}
\vfill
\endgroup

\twocolumn
\begin{appendix}

\section{Glossary}
\label{sec:glossary}
\subsection{Data processing modules and coordination units}
 
\begin{description}
 
\item[ESP-HS]: Extended Stellar Parametrizer for Hot Stars. A \textsl{Gaia} processing
module that derives atmospheric parameters, in particular the effective
temperature \texttt{teff\_esphs}, for hot stars (OB-type stars and related
objects). 
 
\item[ESP-ELS]: Extended Stellar Parametrizer for Emission-Line Stars. Assignation of a class label to targets showing significant emission. The results of the module are discussed in \citet{DR4-DPACP-239}
 
\item[GSP-Phot]: General Stellar Parametrizer from Photometry. A Gaia
processing module that derives stellar parameters (effective temperature,
surface gravity, distance, extinction, mass) from the photometric and
parallax information. In this paper it provides the fallback
$T_{\rm eff}$ (\texttt{teff\_gspphot}), the distance used for the absolute
magnitudes, and the extinction and monochromatic-extinction quantities.
 
\item[CU8]: \textsl{Gaia} Coordination Unit 8, responsible for astrophysical parameter
processing. In this paper, CU8 provides an additional spectral classification
that is combined with the literature classifications.
 
\item[CU6]: Gaia Coordination Unit 6, responsible for spectroscopic processing and radial-velocity determination \citep[see][]{DR4-DPACP-240,DR4-DPACP-241}.
 
\item[RVS]: Radial Velocity Spectrometer. The \textsl{Gaia} instrument that records
spectra in a narrow wavelength range around the Ca\,\textsc{ii} triplet,
from which radial velocities are derived.
 
\item[GRVS]: The magnitude in the RVS passband, $G_{\rm RVS}$. It sets the
limit to which RVS radial velocities are measured \citep[see][]{DR4-DPACP-241}; the paper uses a
$G_{\rm RVS}$ threshold to interpret the validity of radial velocities.
 
\item[LIA]: Line Integral Analysis is an acronym used in the paper for an alternative orbital-solution pipeline \citep{DR4-DPACP-236}, which fits the individual spectroscopic cross-correlation functions with the period, eccentricity, and periastron time and position of the periastron held
fixed at the astrometric values.

\item[DPAC]: \textsl{Gaia} Data Processing and Analysis Consortium, which produces
the \textsl{Gaia} data releases.

\end{description}

\subsection{Gaia archive tables and columns}

\begin{description}

\item[all\_source\_astrometry]: \textsl{Gaia} archive table that collects the astrometric
and astrophysical-parameter information for each source. In this paper it
is the source of the effective temperatures (combining the complementary
parametrisation pipelines) and of the extinction quantities used to
construct the extinction-corrected colour--magnitude diagram.
 
\item[all\_source\_rvs]: \textsl{Gaia} archive table with the statistics of the radial
velocity time series of each RVS sources. The paper takes
\texttt{rv\_amplitude\_robust} from this table.
 
\item[rv\_amplitude\_robust]: Robust peak-to-peak amplitude of the radial
velocity time series, from \texttt{all\_source\_rvs}. It is a measure of
observed radial-velocity variability and is not, in general, equal to the
orbital semi-amplitude $K_1$ (the paper shows that $\texttt{rv\_amplitude\_robust}/2$
can differ from $K_1$).
 
\item[rv\_n\_good\_obs\_primary]: Number of good transits used in the best
orbital fit for the primary in RVS, as given in the orbital-solution tables.
 
\item[spectraltype\_espels]: Spectral type from the ESP-ELS module, stored as a
string (for example \texttt{O}, \texttt{B}, \texttt{A}). In this paper it is
used as the fallback classification when no literature classification
exists, and it is the classification used to select OBA stars in the
radial-velocity analysis.
 
\item[teff\_esphs]: Effective temperature from ESP-HS.
 
\item[teff\_gspphot]: Effective temperature from GSP-Phot.
 
\item[nss\_two\_body\_orbit]: \textsl{Gaia} archive table of two-body orbital solutions
for non-single stars (NSS): binaries with one or more orbital solutions per
source. Its \texttt{solution\_type} column classifies each solution.
 
\item[nss\_two\_body\_orbit\_supp]: Supplementary table to
\texttt{nss\_two\_body\_orbit}.
 
\item[nss\_multiple\_orbit]: \textsl{Gaia} archive table of orbital solutions for
hierarchical or higher-order systems, used in the paper to identify triple
and higher-order candidates.
 
\item[nss\_resolved\_pair]: \textsl{Gaia} archive table of solutions for resolved
pairs, in which the relative motion of two resolved components is described
by fixed, linear, accelerated, or jerk models \citep[see][]{DR4-DPACP-299}.
 
\item[nss\_resolved\_pair\_supp]: Supplementary table to
\texttt{nss\_resolved\_pair}.
 
\item[nss\_masses]: \textsl{Gaia} archive table of mass estimates for the primary (and
secondary) components of non-single stars, derived from the orbital
solutions combined with the astrophysical parameters. In this paper it
provides the primary masses $M_1$ used for the mass-dependent analyses.
 
\item[nss\_masses\_supp]: Supplementary table to \texttt{nss\_masses} with
additional mass estimates.
 
\item[solution\_type]: Column of the NSS tables giving the class of an orbital
solution. Values used in the paper include \texttt{Orbital} (astrometric
orbit), \texttt{SB1} and \texttt{SB2} (spectroscopic binaries with one or two
visible components), \texttt{EclipsingBinary} and \texttt{EclipsingSpectro\ldots}
(eclipsing solutions), \texttt{AstroSpectro\ldots} (combined astrometric
and spectroscopic solutions), \texttt{Pulsation}, and \texttt{VIMO}.
 
\item[rv\_invalid\_reason]: Column of the RV table giving the reason why a RV is flagged as invalid. The RV validity criteria are based on the effective temperature of the synthetic RV template (\texttt{rv\_template\_teff}), not the astrophysical effective temperature. Measurements are flagged as invalid for template temperatures above 14,500~K when $G_{\rm RVS} \leq 12$ mag, or above 8,500~K when $G_{\rm RVS} > 12$ mag \citep[see][]{DR4-DPACP-240}.
 
\item[ReDetermineApHotStars]: Radial-velocity processing flag indicating that
the atmospheric parameters of a hot star were redetermined by the dedicated
hot-star treatment, and that the radial-velocity template used may differ
from the stellar parameters. Even though the radial velocities for those stars are flagged as invalid, they might still be used for epoch to epoch radial velocity comparison.

\end{description}

\subsection*{Non-single-star (NSS) concepts}

\begin{description}

\item[NSS]: Non-Single Star. Gaia's designation for sources with orbital
solutions, that is, binaries and higher-order systems detected through
astrometry, spectroscopy, eclipses, or combinations of these.
 
\item[Astrometric orbit]: An orbit determined from the motion of the photocentre
on the sky (\texttt{Orbital} solution type).
 
\item[Spectroscopic orbit (SB1/SB2)]: An orbit determined from radial-velocity
variations, with one (\texttt{SB1}) or two (\texttt{SB2}) visible components.
 
\item[Eclipsing binary]: A binary detected from the photometric eclipses,
with an orbital period and eccentricity.
 
\item[Combined (\texttt{AstroSpectro}/\texttt{EclipsingSpectro}) solution]: A solution that jointly uses astrometric and spectroscopic information, or eclipsing and spectroscopic information, respectively.
 
\item[Hierarchical triple (or higher order) system]: A system with more than one
orbital period, in which an inner binary is orbited by an outer companion.
 
\item[Roche-lobe overflow]: Mass transfer from a star that fills its Roche
lobe. In the period--eccentricity diagram of the paper, the curves indicate
the periods below which the primary would fill its Roche lobe at periastron.

\end{description}

\section{Additional figures}

\begin{figure}[htbp]
\centering
\includegraphics[width=1\linewidth,trim={3 3 0 7},clip]{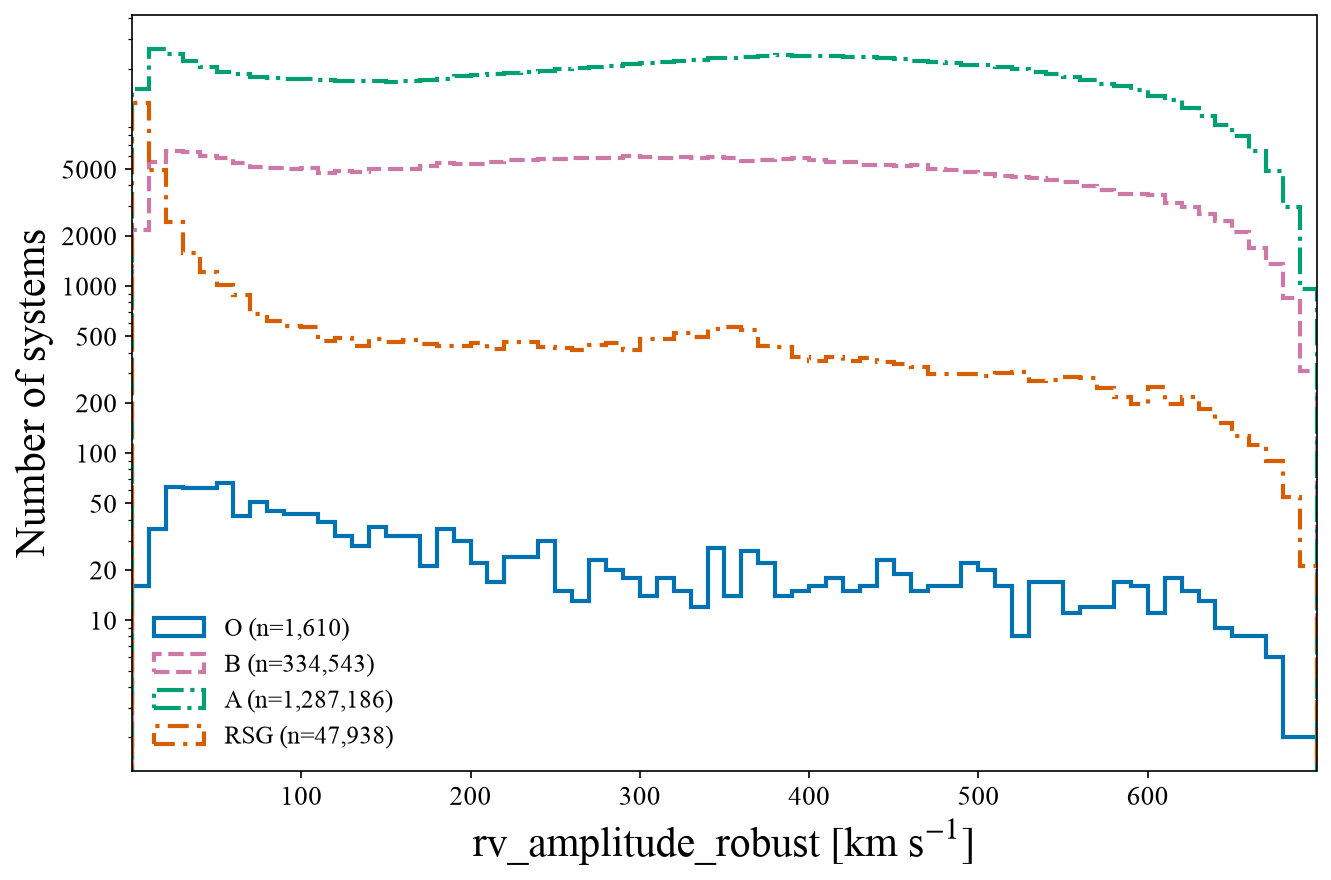}
\caption{Source-density histograms of robust RV amplitude for the A-, B-, and O-type stars and RSG candidates with $M_{1} \geq 1.4~M_{\odot}$.}
\label{fig.ajl3.png}
\end{figure}

\begin{figure*}[htbp]
    \centering
    \includegraphics[width=.9\linewidth]{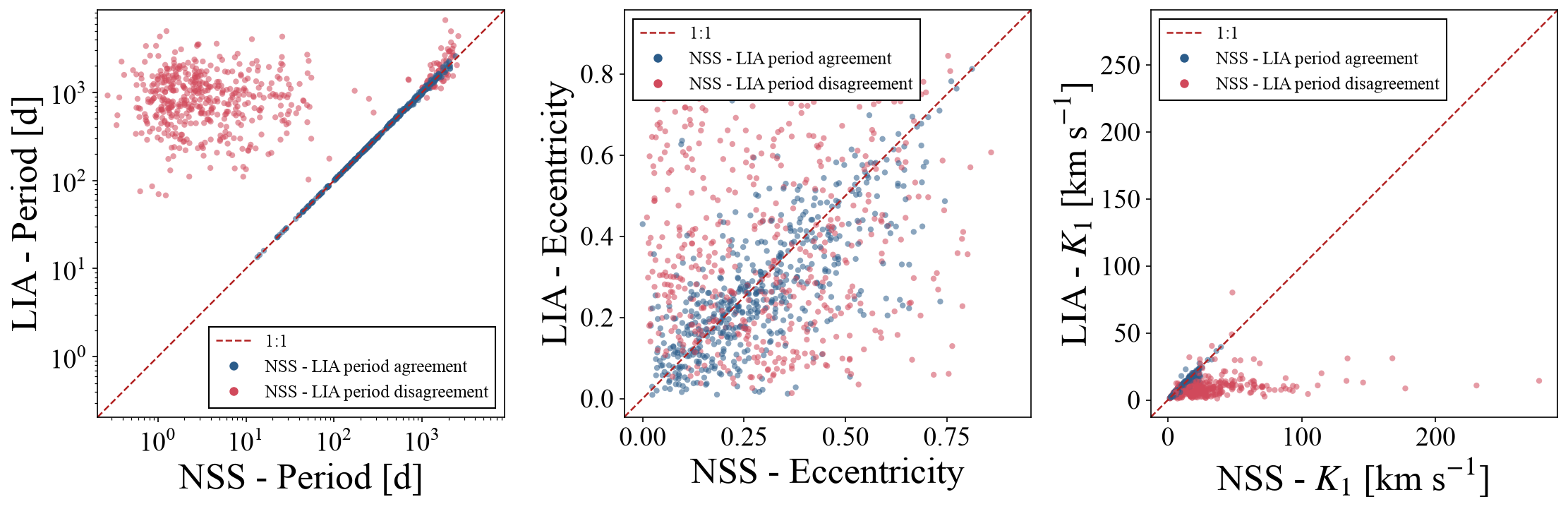}
    \caption{Comparison between the NSS orbital parameters and those provided by the LIA method.}
    \label{fig:NSSLIA}
\end{figure*}

\begin{figure*}[htbp]
    \centering
    \includegraphics[width=0.95\linewidth]{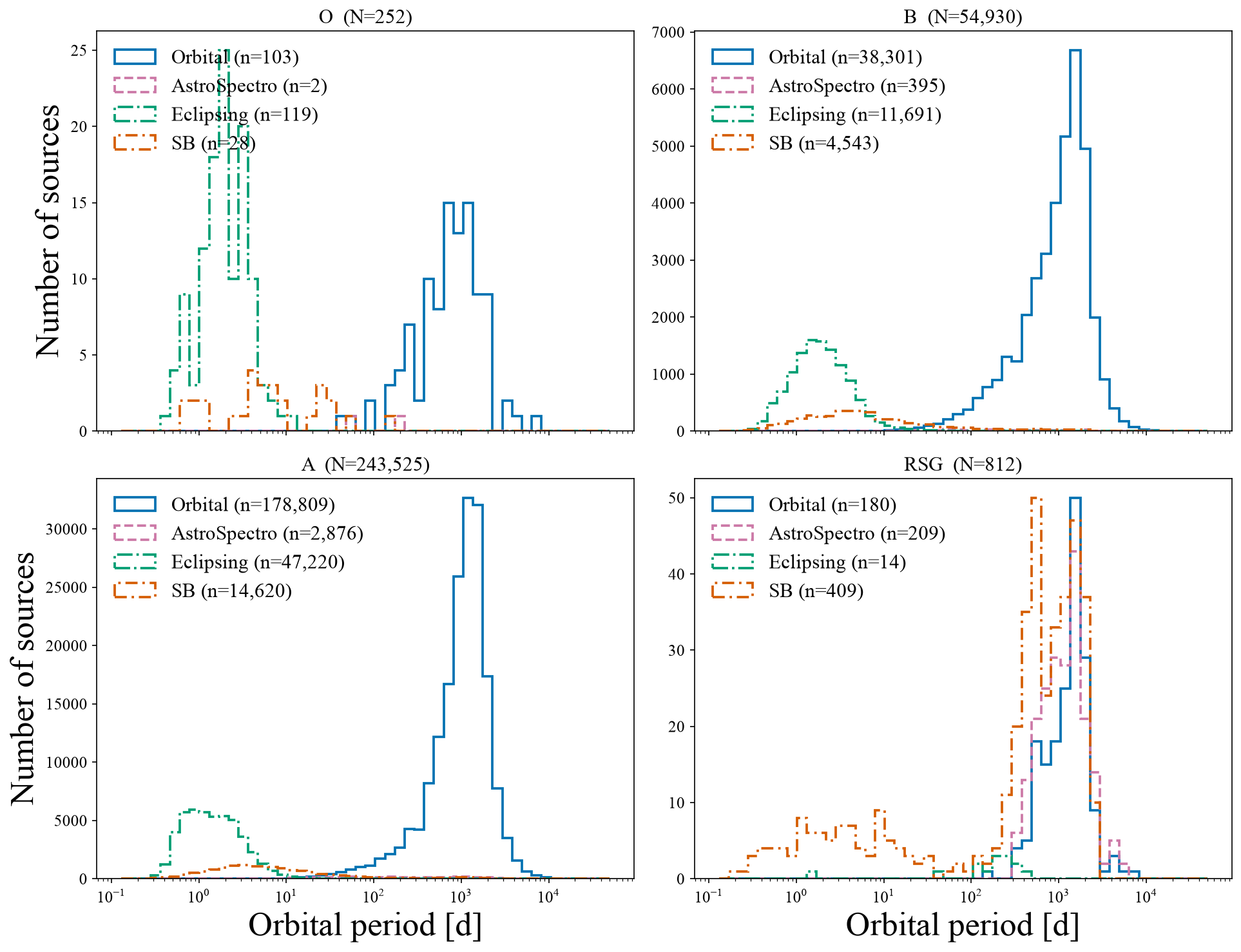}
    \caption{Distribution of orbital periods for the different spectral classes and \textsl{Gaia} NSS solution types for the O-, B-, A-type stars and the RSG candidates.}
    \label{fig:period2}
\end{figure*}

\begin{figure*}[htbp]
    \centering
    \includegraphics[width=0.95\linewidth]{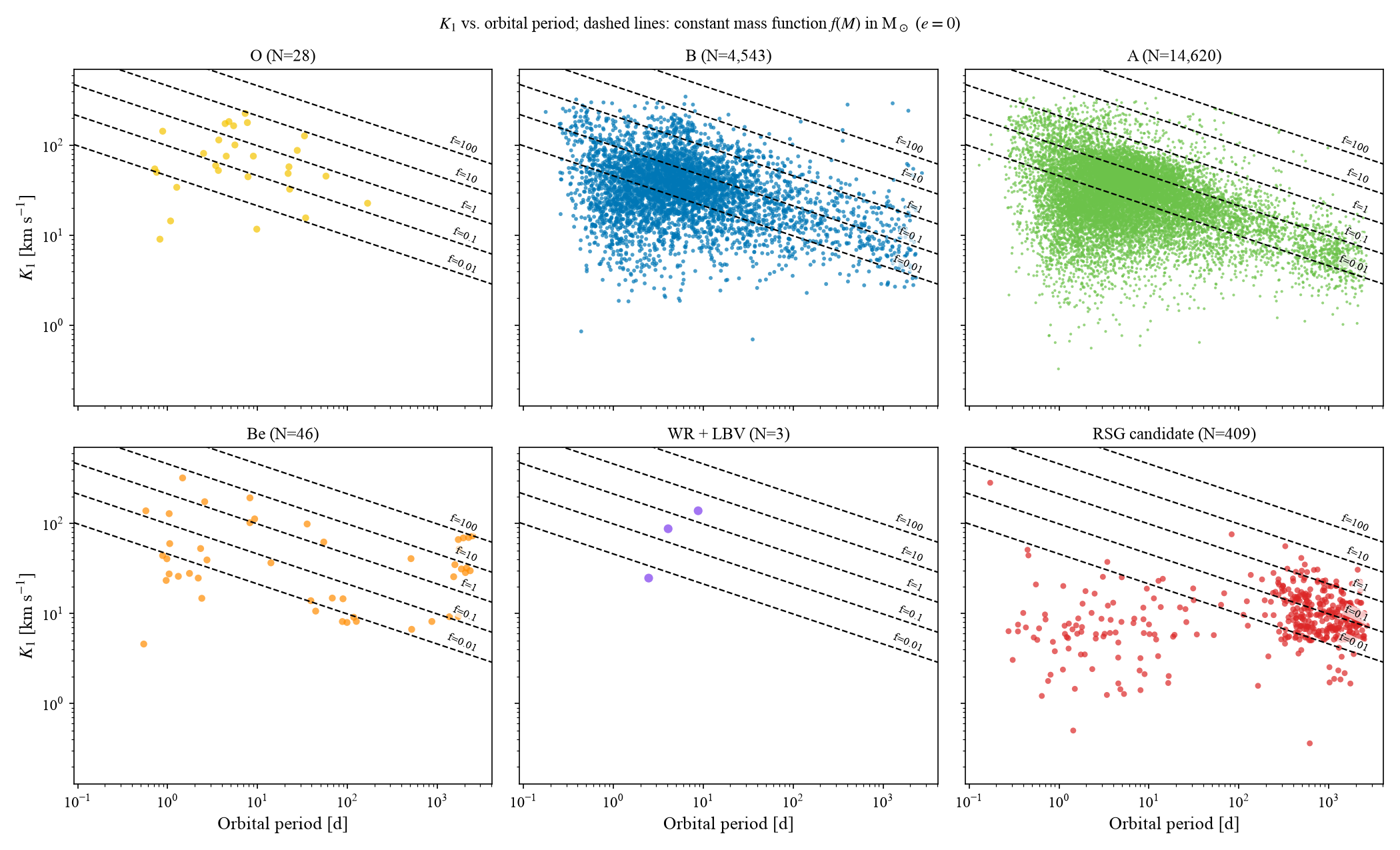}
    \caption{Primary RV semi-amplitude ($K_1$) as a function of orbital period for the different spectral populations. Dashed lines indicate constant spectroscopic mass-function values, assuming circular orbits ($e=0$). The number of systems in each subsample is indicated in the corresponding panel.}
    \label{fig:PvsK1}
\end{figure*}

\begin{figure*}[htbp]
    \centering
    \includegraphics[width=.47\linewidth]{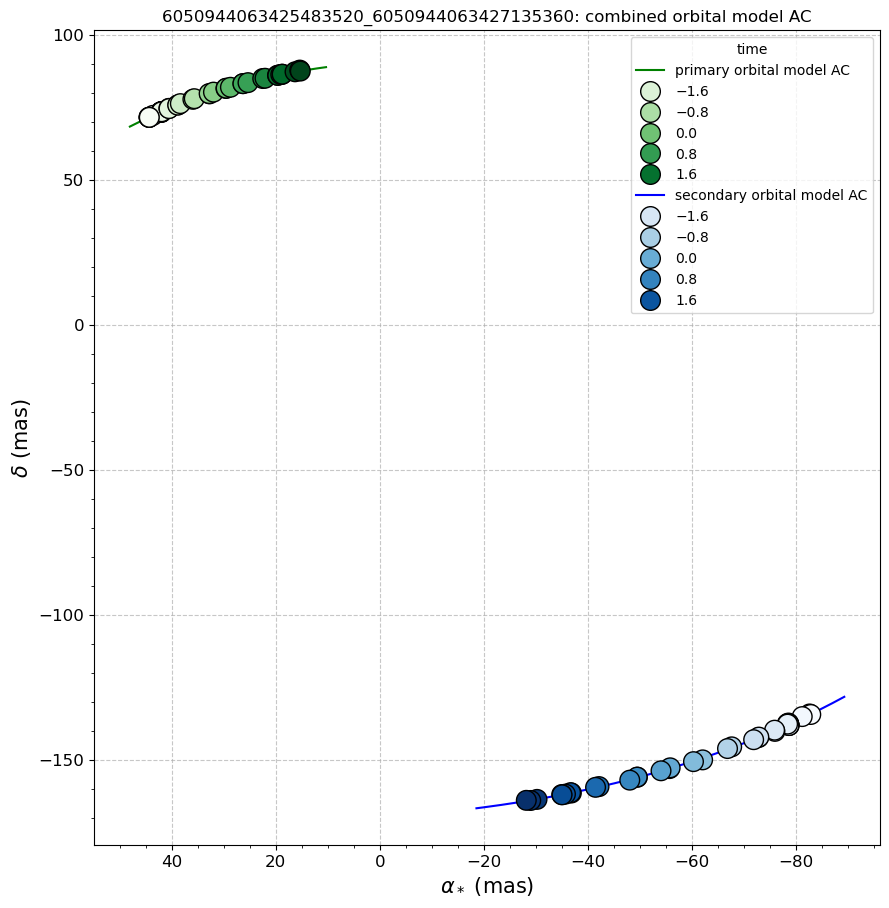}
    \includegraphics[width=.47\linewidth]{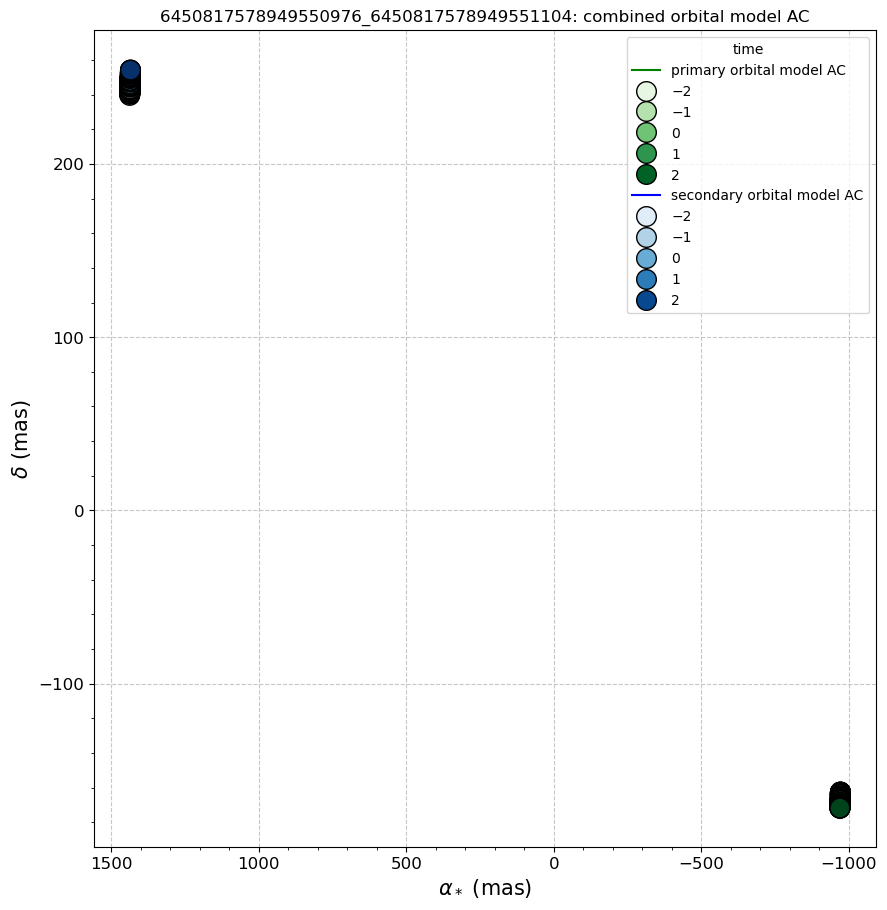}
    \includegraphics[width=.47\linewidth]{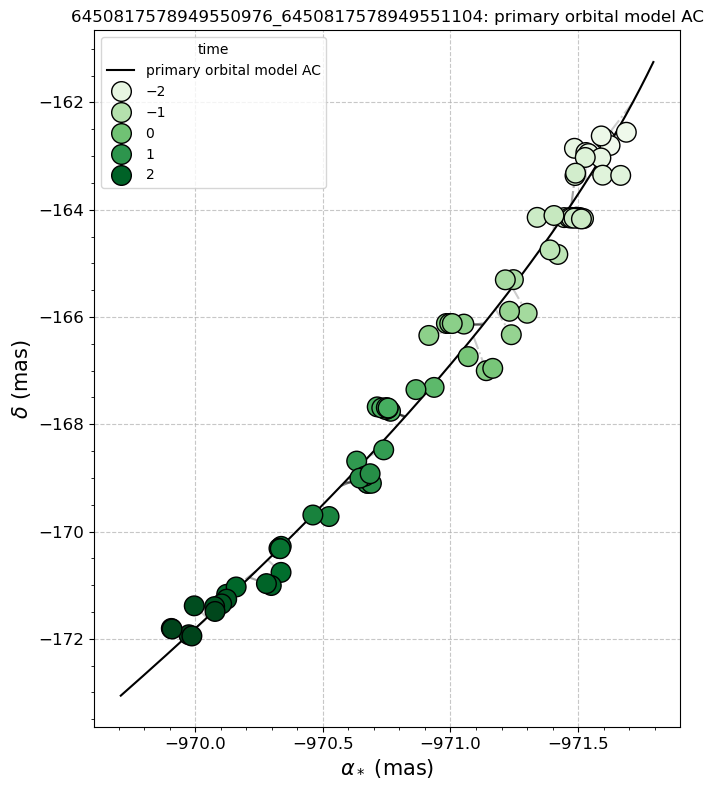}
    \includegraphics[width=.47\linewidth]{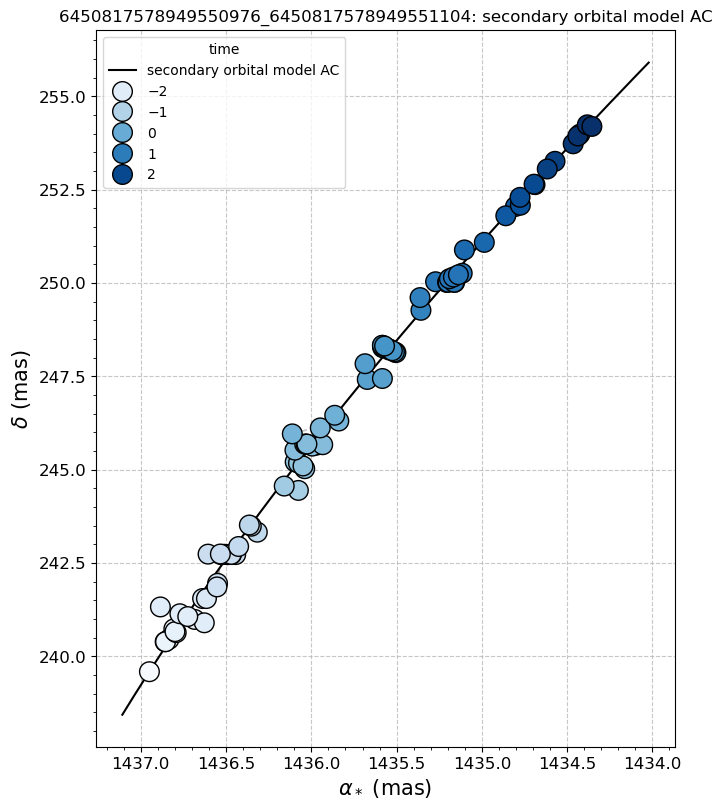}
    \caption{Top left: Resolved binary orbit of the \textsl{Gaia}~DR4~6050944063425483520 primary source. Top right: Unresolved binary orbit of the \textsl{Gaia}~DR4~6450817578949550976 primary source. Bottom left: zoom in on the orbital motion of the \textsl{Gaia}~DR4~6450817578949550976 primary source. Bottom right: zoom in on the orbital motion of the \textsl{Gaia}~DR4~6450817578949550976 secondary source. }
    \label{fig:Resolved}
\end{figure*}

\section{Future prospects for HR\,Car}
\label{App:HRCar}
The astrometric orbit as shown in Fig.\,\ref{fig:HRCar} represents the orbit of the photocentre around the centre of mass and gives $a_{\mathrm{ph}} = 0.8$~mas. 
One of the stars being photometrically variable, the photocentre could also move on the binary axis. Fortunately, {\textsl{Gaia}} is photometrically monitoring the object during the astrometric observations. During the DR4 observations, the object brightened by $\Delta G = 0.2$mag. The effect is not too harmful but should better be tentatively used for a correction, which is not applied for Fig.\,\ref{fig:HRCar}.

\begin{figure}[htbp]
    \centering
    \includegraphics[width=.9\linewidth,trim={0 0 255 0},clip]{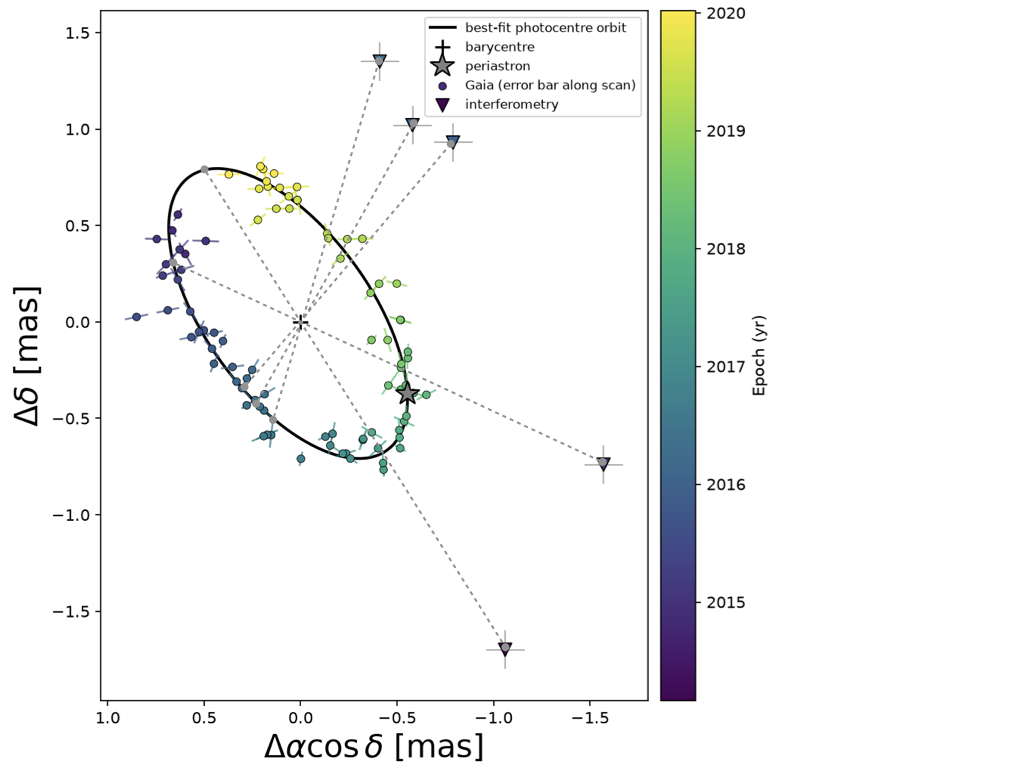}
    \caption{Comparison between the interferometric observations from \citet{boffin2016} with the \textsl{Gaia}~DR4 astrometric datapoints for the binary system HR~Car.}
    \label{fig:HRCarApp}
\end{figure}

The periastron is roughly situated at the West-South-West of the  centre of mass. This is also roughly the direction of the Long-Baseline Interferometry (LBI) first data points of \citet{boffin2016} which are giving  the position of the secondary with respect to the primary, which is also the direction of the centre of mass for the latter. 
According to the {\textsl{Gaia}} ephemerids, the first LBI observations were rather acquired in the neighbourhood of the apastron. We can thus deduce that the position of the secondary around the primary is in opposition of phase with the position of the photocentre. This means that the photocentre is located between the primary and the centre of mass. All this is illustrated in Fig.\,\ref{fig:HRCarApp}, where we show the photocentre orbit and the azimutal position of the LBI observations. In this Fig.\,\ref{fig:HRCarApp}, we projected the azimutal positions of the secondary (LBI) through the centre of mass, keeping the same proportion of the distances for all the observations. The few published LBI points follow rather well the orbit when projected on the photocentre orbit.

Fixing the orbital parameters to the values derived by {\textsl{Gaia}}, except of course for the semi-major axis, we can fit the LBI data (past and future) and thus derive the value of the total semi-major axis of the system. On the other hand, using the brightness ratio of the two components as determined from LBI we can derive the position of the photocentre on the binary axis with respect to the components. Since {\textsl{Gaia}} is giving the semi-major axis $a_{\mathrm{ph}}$ of the photocentre with respect to the centre of mass, we can predict the position of the centre of mass with respect to both components and thus the mass ratio for HR\,Car. This work and its detailed description are clearly beyond the scope of the present paper but clearly underline the interesting synergy between {\textsl{Gaia}} astrometry and LBI observations.

\section{WR~153}
\label{App:WR153}

\begin{figure}[htbp]
    \centering
    \includegraphics[width=.9\linewidth,trim={0 0 0 0},clip]{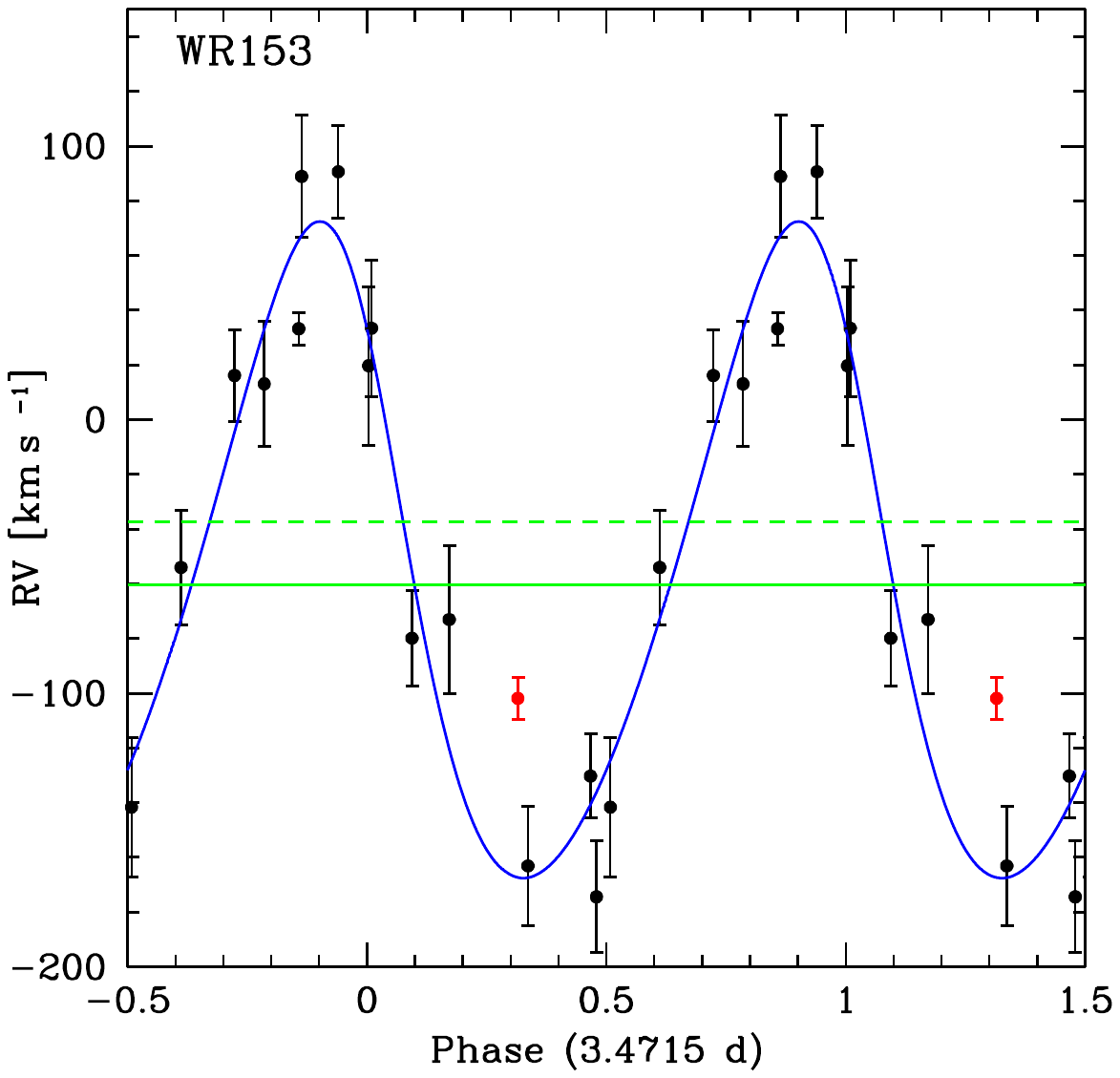}
    \caption{Phase diagram of the WR\,153 RVs folded with the period $P\,=\,3.4715$\,d. Phase zero is related to the periastron. The black dots and the error-bars correspond to the RVs from the {\textsl{Gaia}} DR4 catalogue. The blue curve represents the fitted orbital solution of Table~\ref{tab:WR153} and the green line the centre of mass-velocity (of the pair B).  The dashed green lines represents the mean RV of the time series. Also shown in red is the RV corresponding to the outlier transit which is not part of the fit.}
    \label{fig:WR153rApp}
\end{figure}

The time series of epoch RVs corresponding to WR\,153 is constituted (in DR4) of 16 data points (transits). The transit 16407597391049519 actually is a doublon (duplicated transit) and has been invalidated \citep[bit 15; see {\tt{rv\_invalid\_reason}} in Sect.\,5 of][]{DR4-DPACP-240}.
The surviving transit 16407597389214512 is thus kept. However, it is to be noticed that the uncertainty associated to this RV is at least about three times smaller than the other uncertainties of the time series. This looks like an anomaly and it could be wise to envisage to inflate it. The RV associated to transit 89824438050775207 has been flagged
as an outlier \citep[{\tt{rv\_outlier\_condition}}\,=\,0.7, {\tt{outlier\_status}}\,=\,9,][]{DR4-DPACP-243}. Therefore the time series to be analysed here contains 14 robust RV values. The DR4 solution proposes a period $P \, = \, 8.77$\,d but another marked peak is also present in the periodogram at $P \, = \, 3.47$\,d.  The use of an unweighted version of the periodogram rather favours the $P \, = \, 3.47$\,d period. Consequently, the behaviour of the period search could also depend on the inflation factor applied to the uncertainty of transit  16407597389214512. The ambiguity between these two period candidates is particularly strong. Therefore, we found appropriate to provide here the alternative orbital solution with the $P \, = \, 3.47$\,d period.
This is important because the latter period could be associated to the pair B of the quadruple system WR\,153. The fitted solution is illustrated in Fig.\,\ref{fig:WR153rApp} and the derived parameters are given in Table\,\ref{tab:WR153}. The semi-amplitude $K$ is strongly dependent on the adopted inflation factor; the solution provided in the Table corresponds to a somewhat arbitrary factor of $\equiv$3. The effect remains inside the error-bars. The average velocity for WR\,153 in DR4 catalogue is the centre of mass velocity of the $P \, = \, 8.77$\,d solution. It could alternatively be replaced by the corresponding parameter value of the $P \, = \, 3.47$\,d solution (from pair B).

\begin{table}
\caption{The alternative orbital solutions}\label{tab:WR153}
\begin{tabular}{lcc}
\hline
Parameter & Value & Uncertainty \\
\hline
$P$ [d] & 3.4715 & 0.0002 \\
e & 0.16 & 0.09 \\
$\omega$ [degree] & 227.9 & 41.8 \\
$T_0$ [d to ref epoch] & 3.08 & 0.37 \\
$K$ [km\,s$^{-1}$] & 120.1 & 12.9 \\
$\gamma$ [km\,s$^{-1}$] & -60.5 & 8.8 \\
\hline
\end{tabular}
\end{table}

\end{appendix}

\end{document}